\documentclass[a4paper,11pt]{article}
\pdfoutput=1
\usepackage{jheppub}

\usepackage{amssymb,amsmath,amsfonts,amsthm}
\usepackage{mathcomp}
\IfFileExists{ulem.sty}{\usepackage[normalem]{ulem}}{}
\usepackage[utf8x]{inputenc}
\usepackage{slashed}
\usepackage{graphicx}
\usepackage{tabularx}
\usepackage{here}
\usepackage{color}
\usepackage{csquotes} 
\usepackage{comment}
\usepackage{mathrsfs}
\usepackage{float}
\usepackage{ascmac}
\usepackage{multirow}
\usepackage{longtable}
\usepackage{bm}
\usepackage{booktabs}
\usepackage{makecell}
\usepackage{comment}

\usepackage[italicdiff]{physics}
\usepackage{mdframed}
\mdfdefinestyle{nnftmodule}{
  leftline=true, rightline=false, topline=false, bottomline=false,
  linewidth=0.5pt, linecolor=black,
  innerleftmargin=0.9em, innerrightmargin=0pt,
  innertopmargin=2pt, innerbottommargin=2pt,
  skipabove=0.7\baselineskip, skipbelow=0.3\baselineskip,
  needspace=3\baselineskip, nobreak=false
}
\newenvironment{mathmodule}[1]{%
  \begin{mdframed}[style=nnftmodule]%
  \normalfont\noindent\textbf{#1}\par\nobreak\smallskip
  \noindent\ignorespaces
}{%
  \end{mdframed}%
}

\newcounter{c1}
\newcounter{c}
\newcounter{c2}
\newcounter{c3}
\newcounter{c4}
\newcommand{\nn}{\nonumber}

\newcommand{\secref}[1]{Section~\ref{#1}}
\newcommand{\figref}[1]{Fig.~\ref{#1}}

\newcommand{\ri}{{\rm i}}

\newcommand{\VEV}[1]{\langle #1 \rangle}
\newcommand{\im}{{\rm Im}\,}
\newcommand{\re}{{\rm Re}\,}
\newcommand{\GNN}{G^{\mathrm{NN}}}

\newcommand{\Lval}{\mathcal{L}_{\mathrm{val}}}

\newcommand{\Lmean}{\mathcal{L}_{\mathrm{mean}}}
\newcommand{\Ebb}{\mathbb{E}}
\newcommand{\Pbb}{\mathbb{P}}
\newcommand{\GP}{\operatorname{GP}}
\newcommand{\Lip}{\operatorname{Lip}}

\theoremstyle{definition}

\newtheorem{theorem}{Theorem}[section]
\newtheorem{proposition}[theorem]{Proposition}
\newtheorem{corollary}[theorem]{Corollary}

\surroundwithmdframed[style=nnftmodule]{theorem}
\surroundwithmdframed[style=nnftmodule]{proposition}
\surroundwithmdframed[style=nnftmodule]{corollary}

\makeatletter
\newcommand*\rel@kern[1]{\kern#1\dimexpr\macc@kerna}
\newcommand*\widebar[1]{%
  \begingroup
  \def\mathaccent##1##2{%
    \rel@kern{0.8}%
    \overline{\rel@kern{-0.8}\macc@nucleus\rel@kern{0.2}}%
    \rel@kern{-0.2}%
  }%
  \macc@depth\@ne
  \let\math@bgroup\@empty \let\math@egroup\macc@set@skewchar
  \mathsurround\z@ \frozen@everymath{\mathgroup\macc@group\relax}%
  \macc@set@skewchar\relax
  \let\mathaccentV\macc@nested@a
  \macc@nested@a\relax111{#1}%
  \endgroup
}
\makeatother

\numberwithin{equation}{section}
\allowdisplaybreaks

\preprint{
\begin{minipage}{5cm}
\small
\flushright
KUNS-3144
\end{minipage}}

\title{
Learning of neural network field theory
}

\author[a]{Koji Hashimoto,}
\author[a]{Taiga Miyachi,}
\author[a]{Satsuki Nishimura,}
\author[a]{Tomohiro Shigemura,}
\author[a]{Norihiro Tanahashi,}
\author[a]{Jojiro Totsuka,}
\author[a,b]{Takuya Yoda,}
\author[a]{and Shiki Yoshikawa}
\affiliation[a]{
Department of Physics, Kyoto University, \\ Kitashirakawa-Oiwakecho, Sakyo-ku, Kyoto 606-8502, Japan
}
\affiliation[b]{
Center for Science Adventure and Collaborative Research Advancement (SACRA), \\ Graduate School of Science, Kyoto University, Kyoto 606-8502, Japan
}
\emailAdd{koji@scphys.kyoto-u.ac.jp}
\emailAdd{tmiyachi@gauge.scphys.kyoto-u.ac.jp}
\emailAdd{satsuki@gauge.scphys.kyoto-u.ac.jp}
\emailAdd{shigemura@gauge.scphys.kyoto-u.ac.jp}
\emailAdd{tanahashi@gauge.scphys.kyoto-u.ac.jp}
\emailAdd{georgeyo1227@gmail.com}
\emailAdd{yoda.takuya.8d@kyoto-u.ac.jp}
\emailAdd{t.yoda.gauge@gmail.com}
\emailAdd{yoshikawa.shiki@gauge.scphys.kyoto-u.ac.jp}

\abstract{
Neural Network Field Theory (NNFT) is a framework in which configurations of a Euclidean quantum field are identified with outputs of a random neural network. 
To numerically implement NNFT on a computer, it is essential to find proper weight distributions to reproduce a given field theory and to study finite width scaling of the neural network.
In this paper, taking the most popular example of the 2-point function of a single quantum harmonic oscillator, we explicitly study the learning of NNFT. 
We first study analytical properties that the network's parameter distributions should possess.
We then perform machine learning of the weight distributions for various kinds of network architecture, to find how arbitrary they can be and also to find ones efficient in numerical performance.
Our results show that selecting a square wave as the activation function in a multilayer network contributes to the accurate learning of the 2-point function.
Even for single-layer networks, activation functions other than the original cosine function are found to achieve a reasonable level of accuracy in the reproduction.
We also discuss various candidate activation functions for practical implementation in NNFT learning.
Our findings suggest that quantum field theories admit various different realizations through the NNFT scheme, guiding us to novel representations of physical systems.
}

\makeatletter
\gdef\@fpheader{}
\makeatother

\begin{document}

\maketitle

\section{Introduction}
\label{sec:intro}

Neural Network Field Theory (NNFT) is a framework for describing quantum field theories using random neural networks~\cite{Halverson:2020trp,Halverson:2021aot,Ferko:2026axm}. In the conventional Euclidean formulation, the correlation functions of a theory are determined by the action and the path integral measure; in NNFT, they are determined by the network architecture and the probability distribution of its parameters. Research on NNFT has addressed symmetries, effective actions, and renormalization group flows~\cite{Maiti:2021fpy,Demirtas:2023fir,Erbin:2021nnrg,Erbin:2022nnrg,Howard:2024brg,Howard:2026critical}. Closely related work employs field-theoretic methods to study neural networks themselves~\cite{Schoenholz:2017sft,Grosvenor:2021eol,Banta:2023eft,Howard:2024wilson,Jefferson:2026lgt}. NNFT constructions have been developed for conformal field theories and their dualities~\cite{Halverson:2024axc,Capuozzo:2025defect,Robinson:2025virasoro,Dogra:2026spin,Leutheusser:2026algebra,Capuozzo:2026duality}, fermions and supersymmetry~\cite{Huang:2025fw,Frank:2025zuk}, string and gauge theories~\cite{Frank:2026bui,Ageev:2026dbrane,Ferko:2026mda}, and holography~\cite{Ageev:2026ads}. Topological sectors and anomalies have also been studied~\cite{Ferko:2026topology,Ferko:2026compact,Ferko:2026kkm}. Applications include quantum-mechanical path integrals~\cite{Hashimoto:2024aga,Ferko:2025ogz} and interacting field theories~\cite{Sen:2025vva,Frank:2026phi4,Jejjala:2026ejp}, and the framework has been extended to transformer architectures~\cite{Ageev:2026transformer}. For broader perspectives and reviews, see Refs.~\cite{Gukov:2024rigor,Halverson:2024tasi,Halverson:2026pmb}.

\medskip

A free scalar field theory admits an explicit NNFT construction~\cite{Halverson:2021aot}. For a network with cosine activation, the distribution of the frequency parameters can be determined analytically from the Fourier representation of the propagator, closely analogous to random Fourier features~\cite{Rahimi:2007rff,LazaroGredilla:2010ssgp}. However, determining the required parameter distribution analytically may be significantly more challenging for other theories or architectures. Even if a neural network can approximate individual field configurations~\cite{Cybenko:1989,Hornik:1991,Leshno:1993}, it remains necessary to determine how to distribute its parameters so that the configurations occur with the correct statistical weights.

\medskip

In this paper, we investigate whether suitable NNFT parameter distributions can be learned directly from the correlation functions of the target theory without relying on an explicit analytic construction. Beyond numerically approximating correlation functions, we aim to use distribution learning across different architectures to discover alternative analytical representations of the same quantum theory. This is motivated by a familiar physics example: the instanton picture of a symmetric double-well potential, where a change of variables makes the tunneling events interpretable. Similarly, learning parameter distributions may reveal variables in which the dominant field configurations and their statistical weights are more easily identified.

\medskip

As a first step, we test whether learning can identify suitable parameter distributions for a theory with known correlation functions. We select the quantum harmonic oscillator as a benchmark.
Its analytic cosine construction provides a reference, and its exact propagator serves as a common learning target for different network architectures. Its Euclidean two-point function at zero temperature is
\begin{equation}
    G(t,s)=G(t-s)=\frac{1}{2}e^{-|t-s|},
    \label{eq:intro_target}
\end{equation}
in units with $\hbar=m=\omega=1$, where $m$ and $\omega$ denote the mass and angular frequency of the oscillator, respectively. Its Euclidean paths form a centered Gaussian process~\cite{Doob:1942}, so matching the two-point function suffices to characterize the entire hierarchy in the centered Gaussian limit.%
\footnote{
In the context apart from quantum field theories, learning weight distributions in Bayesian neural networks to reproduce a prescribed Gaussian process has been studied in Refs.~\cite{FlamShepherd2017Mapping,tran2022all,sendera2024revisiting}. These approaches employ divergence or distance measures between distributions over functions, whereas we directly fit the two-point function of the target quantum theory.
}

\medskip

We first show analytically that the oscillator admits alternative single-layer representations. By employing periodic activation functions with uniformly random phases, which yield stationary kernels~\cite{Meronen:2021per}, we construct a parameter distribution that exactly reproduces the oscillator propagator using a triangle-wave activation. The resulting network converges to the same Gaussian process as the cosine-based construction in the infinite-width limit.

\medskip

For finite-width networks with bounded parameters, however, we identify conditions under which the propagator cannot be exactly reproduced at short distances. More generally, the two-point function alone does not determine the higher-point functions of a non-Gaussian theory~\cite{Zhang:2026opt}, nor does it guarantee full reflection positivity, a condition for reconstructing a quantum theory~\cite{Osterwalder:1973dx,Osterwalder:1975tc,Harvey:2026iqd,Ferko:2026luj}. For a class of activation functions, we show that finite-width networks cannot reproduce the oscillator propagator while simultaneously preserving both stationarity and full reflection positivity.

\medskip

We then numerically investigate how well networks of finite width and depth, with bounded parameters, can approximate the oscillator propagator. In this context, the objects to be learned are the probability distributions of the network parameters themselves. Using the target two-point function as the training data, we optimize these distributions by minimizing the discrepancy between the NNFT and the target two-point functions. We subsequently compare the results across different activation functions, network widths, and depths. Our findings indicate that several periodic activation functions yield small mean relative errors on a finite time grid. The relative performance of these activation functions depends on the network depth, with the square wave performing particularly well in deeper networks. This numerical observation led us to develop a new analytical construction of a two-layer square-wave network with unbounded first-layer frequencies that reproduces the two-point function exactly at finite width over a continuous interval of time separations.

\medskip

Related work on learning parameter distributions includes Ref.~\cite{Kitagawa:2026fm}, where generative machine learning is employed to infer distributions of physical model parameters from prescribed observables. In our case, the distributions to be learned are those of neural network parameters that define the ensemble of field configurations in NNFT. While preparing this manuscript, we became aware of Ref.~\cite{Duboeuf:2026sdi}, which learns NNFT parameter distributions using Schwinger–Dyson identities derived from the target action. Our approach, developed independently, instead fits the target two-point function directly.

\medskip

This paper is organized as follows. 
\secref{sec:nnft_review} reviews the fundamentals of NNFT. \secref{sec:nnft} presents our analytical results on no-go theorems and trade-offs at finite width. \secref{sec:numerical} describes the learning procedure and numerical results, comparing the learned distributions with exact representations of the propagator, including alternative single-layer and multi-layer representations. Then, we conclude in \secref{sec:con}. Appendices \ref{app:proofs} and~\ref{app:detail} provide the proofs and details of the numerical method, respectively.
Appendix \ref{app:sec43ml} gives an explicit probability distribution for the first-layer frequencies.

\section{A brief review of neural network field theory}
\label{sec:nnft_review}

In this section, we review the basics of neural network field theory
(NNFT). NNFT provides a framework for describing Euclidean field theories
using neural networks~\cite{Halverson:2020trp,Halverson:2021aot,Demirtas:2023fir}.
For definiteness, we consider a real scalar field $x(t)$, where
$t\in\mathbb R^d$ denotes a point in Euclidean spacetime.
In Euclidean field theory, the expectation value of an observable
$\mathcal O[x]$ is defined by the path integral
\begin{equation}
  \VEV{\mathcal O}_S
  =\frac{1}{Z_S}\int\mathcal D x\,e^{-S[x]}\mathcal O[x],
  \qquad Z_S=\int\mathcal D x\,e^{-S[x]} .
  \label{eq:review_path}
\end{equation}
The action $S[x]$ and the path integral measure $\mathcal D x$
specify the Euclidean field theory. In NNFT, we represent the field
by the output $x_\theta(t)$ of a neural network whose parameters $\theta$
are drawn from a probability density $P(\theta)$. The network architecture
and $P(\theta)$ together specify the NNFT. The ensemble represents the
theory of Eq.~\eqref{eq:review_path} if the average over $\theta$ agrees
with the quantum expectation value for every observable $\mathcal O$,
\begin{equation}
  \VEV{\mathcal O}_S
  =\VEV{\mathcal O[x_\theta]}_P
  \equiv\int\mathrm{d}\theta\,P(\theta)\,\mathcal O[x_\theta] .
  \label{eq:review_measure}
\end{equation}
We write $x(t)\equiv x_\theta(t)$ below. For example, the $n$-point function
is defined by
\begin{equation}
  G^{(n)}_{\mathrm{NN}}(t_1,\dots,t_n)
    \equiv\VEV{x(t_1)\cdots x(t_n)}_P ,
  \qquad \GNN(t,s)\equiv G^{(2)}_{\mathrm{NN}}(t,s) .
  \label{eq:review_npoint}
\end{equation}

\medskip

To see how a Gaussian field theory arises, consider a network with
a single hidden layer ($D=1$) of width $N$,
\begin{equation}
  x(t)=\frac{1}{\sqrt{N}}\sum_{i=1}^N
  A^{(i)}\,f\!\left(B^{(i)}\cdot t+C^{(i)}\right) .
  \label{eq:review_arch}
\end{equation}
Here $f$ is the activation function and
$\theta=\{A^{(i)},B^{(i)},C^{(i)}\}_{i=1}^N$ denotes the network parameters.
Since $D=1$, we omit the layer index used in \secref{sec:nnft}.
We take the $N$ triples to be independent and identically distributed
(i.i.d.) with a common law independent of $N$.
To apply the central limit theorem, we assume that each summand
in Eq.~\eqref{eq:review_arch} has zero mean and finite variance. These conditions correspond to
$\VEV{x(t)}_P=0$ and $\VEV{x(t)^2}_P<\infty$, respectively, with a
regulator understood if necessary. By the multivariate central limit
theorem, $x(t_1),\dots,x(t_n)$ become jointly Gaussian at any finite set
of points as $N\to\infty$~\cite{Neal:1996,Williams:1996}.
In this limit, $x(t)$ is a Gaussian process, and we can write the
expectation value of a suitable observable as
\begin{equation}
  \begin{aligned}
    \lim_{N\to\infty}\VEV{\mathcal O[x]}_P
    &=\lim_{N\to\infty}\int\mathrm{d}\theta\,P(\theta)\,\mathcal O[x] \\
    &=\frac{1}{Z_0}\int\mathcal D x\,\mathcal O[x]\,
    \exp\!\left[-\frac{1}{2}\int\mathrm{d}^d t\,\mathrm{d}^d s\,
      x(t)K_0(t,s)x(s)\right] .
  \end{aligned}
  \label{eq:review_free}
\end{equation}
Here $Z_0$ is the free partition function and $K_0=(\GNN)^{-1}$ is the
inverse of the two-point function as an integral operator.
The network architecture and $P(\theta)$ determine $K_0$ through
\begin{equation}
  \GNN(t,s)
  =\VEV{x(t)x(s)}_P
  =\VEV{A^2 f(B\cdot t+C)f(B\cdot s+C)}_P ,
  \label{eq:review_cov}
\end{equation}
where $(A,B,C)$ denotes a single triple.
If $\GNN$ has zero modes, we restrict both the inverse and the path integral
to their orthogonal complement.
In the Gaussian theory~\eqref{eq:review_free}, Wick's theorem expresses
all $n$-point functions in terms of $\GNN$.

\medskip

As an example, consider the harmonic oscillator in $d=1$ with Euclidean
action $S_0[x]=\frac12\int\mathrm{d}t\,[\dot x(t)^2+x(t)^2]$.
Neither the architecture nor the parameter distribution is unique.
In the cosine construction~\cite{Halverson:2021aot}, we use the period-$1$
activation $f(z)=\cos(2\pi z)$, so that
\begin{equation}
  x(t)=\frac{1}{\sqrt{N}}\sum_{i=1}^N A^{(i)}
  \cos\!\left[2\pi\bigl(B^{(i)}t+C^{(i)}\bigr)\right] .
  \label{eq:review_cosine_network}
\end{equation}
We draw all parameters independently from the probability densities
\begin{equation}
  P_A(a)=\frac{e^{-a^2/2}}{\sqrt{2\pi}},\qquad
  P_B(b)=\frac{2}{1+(2\pi b)^2},\qquad
  P_C(c)=\mathbf 1_{[-1/2,1/2)}(c) .
  \label{eq:review_cosine_densities}
\end{equation}
Here the indicator function $\mathbf 1_{[-1/2,1/2)}(c)$ equals $1$ for
$-1/2\le c<1/2$ and $0$ otherwise. With this choice of $P_B$, the
angular frequency $\tilde B=2\pi B$ follows the standard Cauchy distribution. Using $\VEV{A^{(i)}A^{(j)}}_P=\delta_{ij}$
and averaging over the phases, we obtain for any $N$
\begin{equation}
  \GNN(t,s)
  =\frac12\int_{\mathbb R}\mathrm{d}b\,P_B(b)\cos\!\left[2\pi b(t-s)\right]
  =\frac12 e^{-|t-s|}=G(t,s) .
  \label{eq:review_oscillator}
\end{equation}
This is precisely the oscillator two-point function~\eqref{eq:intro_target}.
The symmetric choice $A=\pm1$ in \secref{sec:finiteN_fullrp} gives the same
two-point function since it also has $\VEV{A}_P=0$ and $\VEV{A^2}_P=1$.

\medskip

For the network~\eqref{eq:review_arch} with i.i.d.\ parameter triples, the
connected $n$-point functions scale as
\begin{equation}
  G_c^{(n)}(t_1,\dots,t_n)=O\!\left(N^{1-n/2}\right) .
  \label{eq:review_cumulants}
\end{equation}
Thus all connected correlators with $n>2$ vanish as $N\to\infty$.
The limiting process is Gaussian, so Wick's theorem determines all
correlators from $\GNN$. At finite width, nonzero higher
connected correlators indicate non-Gaussianity~\cite{Halverson:2021aot},
but need not imply interactions in the reconstructed quantum theory (see \secref{sec:nnft_finiteN}).
For deep networks, see Refs.~\cite{Lee:2017nngp,Matthews:2018nngp,Yang:2019tp,Hanin:2023gp}
on the Gaussian limit at fixed depth and Refs.~\cite{Dyer:2019feynman,Yaida:2019non,Zavatone-Veth:2021exact,Roberts:2021principles,Hanin:2022finite}
on finite-width corrections.

\medskip

To realize a prescribed interaction $S_{\rm int}$, one can reweight
the parameter density $P_0(\theta)$ of a free theory with action $S_0$,
\begin{equation}
  P(\theta)=
  \frac{e^{-S_{\rm int}[x]}}
       {\VEV{e^{-S_{\rm int}[x]}}_{P_0}}
       P_0(\theta) .
  \label{eq:review_interaction}
\end{equation}
Averaging with $P(\theta)$ then reproduces the correlation functions of
the theory with action $S=S_0+S_{\rm int}$~\cite{Demirtas:2023fir,Hashimoto:2024aga}.
The interaction generally couples the neurons, so they are no longer i.i.d.
The central limit theorem used above therefore does not apply, and
$x(t)$ can remain non-Gaussian as $N\to\infty$.

\medskip

In \secref{sec:nnft}, we return to $d=1$ and ask what we can infer about
the ensemble of Euclidean paths when a finite-width network reproduces
the harmonic oscillator propagator.

\section{\texorpdfstring{Neural network field theory with finite width}{Neural network field theory with finite N}}
\label{sec:nnft}

This section collects what can be said analytically about the network field
$x(t)$ and its two-point function in the setting of \secref{sec:numerical},
where parameter laws of bounded support are learned at finite width. Here and
below, the law of a parameter means its probability distribution. This section has
two roles:
\begin{itemize}
\item It provides the setting and the exact expressions used in
  \secref{sec:numerical}, and the reasons for some of its choices: the
  zero-mean conditions, the evaluation of the single-layer two-point function by
  deterministic quadrature instead of by sampling networks, and the choice of
  periodic, monotone and localized activations.
\item It states what holds for every parameter law that satisfies the stated
  conditions, however the law is found. Some of these statements explain or
  bound the numerical results. Other statements concern what a fit of the
  two-point function on a finite time grid does not determine: reflection
  positivity, the behavior at separations below the grid spacing and outside
  the time window, and the higher-point functions.
\end{itemize}
In this sense the section complements the numerical study.

Similar properties of neural network field theories have been studied
before. Symmetries of the field follow from symmetries of the parameter
laws~\cite{Maiti:2021fpy}. In particular, uniform phases make a cosine network
stationary at every finite width~\cite{Halverson:2021aot}, and they give
stationary kernels for other periodic activations as
well~\cite{Meronen:2021per}. Networks that satisfy reflection positivity in one
dimension were constructed in Ref.~\cite{Ferko:2025ogz}. At finite width, a
cosine network can reproduce the two-point function of a free theory exactly
and still violate reflection positivity~\cite{Harvey:2026iqd}. Generically,
networks of this kind violate reflection positivity or cluster
decomposition~\cite{Ferko:2026luj}. If only the output weights are random, a
finite-width network cannot reproduce such a two-point function
exactly~\cite{Ferko:2026luj}. The errors caused by a finite
width and by sampling were analyzed in Ref.~\cite{Zhang:2026opt}. Here we ask
what holds for the activations, the depths and the bounded parameters of
\secref{sec:numerical}. Where a statement below is already known or closely
related to an earlier result, we cite that result there.

\secref{sec:nnft_arch} defines the networks and gives
exact expressions for their correlation functions. \secref{sec:nnft_rp}
discusses stationarity and two-point reflection positivity, and
\secref{sec:nnft_halverson} how the activation and the depth shape the
two-point function. The main results are in \secref{sec:nnft_finiteN}: at
finite width, and with the bounded parameters of \secref{sec:numerical},
for most of the activation functions tested in \secref{sec:numerical}, the
oscillator propagator cannot be reproduced together with stationarity and
reflection positivity, and we describe the resulting trade-offs and how they
depend on the width. Proofs not given in the text are
collected in Appendix~\ref{app:proofs}.

\subsection{Architecture and correlation functions}
\label{sec:nnft_arch}

We consider a real scalar field $x(t)$ in one-dimensional Euclidean time,
defined by a multilayer perceptron (MLP) of width $N$ and depth $D$:
\begin{align}
    x_1^{(i)}(t) &= A_1^{(i)}\, f\!\left( B_1^{(i)}\, t + C_1^{(i)} \right),
    \qquad i = 1, \dots, N, \label{eq:arch_layer1} \\
    x_\ell^{(i)}(t) &= A_\ell^{(i)}\, f\!\left( \frac{1}{\sqrt{N}} \sum_{j=1}^{N} B_\ell^{(ij)}\, x_{\ell-1}^{(j)}(t) + C_\ell^{(i)} \right),
    \qquad \ell = 2, \dots, D, \label{eq:arch_layerL} \\
    x(t) &= \frac{1}{\sqrt{N}} \sum_{i=1}^{N} x_D^{(i)}(t). \label{eq:arch_out}
\end{align}
Each layer has $N$ units, also called neurons: $x_\ell^{(i)}(t)$ is the
output of unit $i$ of layer $\ell$.
The activation function $f$ is applied $D$ times. The parameters are the
amplitudes $A_\ell^{(i)}$, the input frequencies $B_1^{(i)}$, the couplings
$B_\ell^{(ij)}$ between consecutive layers ($\ell\ge2$) and the phases
$C_\ell^{(i)}$. The factors $1/\sqrt N$ keep the pre-activations and the field
of order one as $N\to\infty$.\footnote{Here we use the independence of the
parameters in Eq.~\eqref{eq:factorized_P} and the zero means of the couplings
$B_\ell$ ($\ell\ge2$) and final amplitudes $A_D$ in Eq.~\eqref{eq:zero_mean_cond}
below.}
When the parameter laws do not depend on $N$
and $f$ is regular enough, the field becomes a Gaussian process as
$N\to\infty$, and at depth one the connected four-point function, when it is
finite, is suppressed by $1/N$~\cite{Lee:2017nngp,Halverson:2020trp}.
Theorem~\ref{thm:deep_unified}(3) states the conditions we need for the
Gaussian limit.
For $D=1$ and $f(x)=\cos(2\pi x)$, Eq.~\eqref{eq:arch_layer1} is the network
of Eq.~\eqref{eq:review_cosine_network} with $B$ and $C$ replaced by $B_1$
and $C_1$. We use activations of period one, so that all the periodic
activations of \secref{sec:numerical} share the same period.

\medskip

The parameters are random. All entries are drawn independently, and all
entries of the same species ($A_\ell$, $B_\ell$ or $C_\ell$) from the same law:
\begin{align}
    P(\theta)\, \mathrm{d}\theta &= \prod_{\ell=1}^{D} \left[ \prod_{i=1}^{N} P_{A_\ell}\!\left(A_\ell^{(i)}\right) \mathrm{d}A_\ell^{(i)}\, P_{C_\ell}\!\left(C_\ell^{(i)}\right) \mathrm{d}C_\ell^{(i)} \right] \nn \\
    &\quad \times \left[ \prod_{i=1}^{N} P_{B_1}\!\left(B_1^{(i)}\right) \mathrm{d}B_1^{(i)} \right] \prod_{\ell=2}^{D} \prod_{i,j=1}^{N} P_{B_\ell}\!\left(B_\ell^{(ij)}\right) \mathrm{d}B_\ell^{(ij)} .
    \label{eq:factorized_P}
\end{align}
In \secref{sec:numerical} these $3D$ laws are learned. Their supports are
bounded,
\begin{equation}
    \left|A_\ell^{(i)}\right| \le A_{\max} = 5, \qquad
    \left|B_1^{(i)}\right|,\ \left|B_\ell^{(ij)}\right| \le B_{\max} = 20, \qquad
    \left|C_\ell^{(i)}\right| \le C_{\max} = \pi,
    \label{eq:compact_support}
\end{equation}
and the last amplitudes and the couplings have zero mean,
\begin{equation}
    \VEV{A_D}_P = 0, \qquad \VEV{B_\ell}_P = 0 \quad (\ell = 2, \dots, D).
    \label{eq:zero_mean_cond}
\end{equation}
Without Eq.~\eqref{eq:zero_mean_cond}, the means of the pre-activations and
of $x(t)$ can grow like $\sqrt N$. We write $a_\ell\equiv\VEV{A_\ell^2}_P$
and $b_\ell\equiv\VEV{B_\ell^2}_P$ ($\ell\ge2$) for the second moments. The $n$-point functions are
$G^{(n)}_{\mathrm{NN}}(t_1,\dots,t_n)=\VEV{x(t_1)\cdots x(t_n)}_P$, and
$\GNN(t,s)=G^{(2)}_{\mathrm{NN}}(t,s)$. In \secref{sec:numerical}, we fit
$\GNN$ to the oscillator propagator~\eqref{eq:intro_target}, also written
$G_{\mathrm{HO}}$, for $t,s\in[-5,5]$.

\subsubsection*{One- and two-point functions}

Write the units of the last layer as $x_D^{(i)}(t)=A_D^{(i)}\phi_D^{(i)}(t)$,
that is, $\phi_1^{(i)}(t)=f(B_1^{(i)}t+C_1^{(i)})$ and, for $D\ge2$,
$\phi_D^{(i)}(t)=f\bigl(N^{-1/2}\sum_j B_D^{(ij)}x_{D-1}^{(j)}(t)+C_D^{(i)}\bigr)$.
Given the previous layer, the $N$ units of the last layer are independent and
identically distributed, and $A_D^{(i)}$ is independent of $\phi_D^{(i)}$.
Hence, for every $N$ (omitting the last term for $N=1$),
\begin{align}
    \VEV{x(t)}_P &= \sqrt{N}\, \VEV{A_D}_P\, \mu_D(t), \label{eq:1pt_exact} \\
    \GNN(t,s) &= \VEV{A_D^2}_P\, K_D^{(N)}(t,s) + (N - 1)\,\bigl(\VEV{A_D}_P\bigr)^2\, M_D^{(N)}(t,s), \label{eq:2pt_exact_general}
\end{align}
with $\mu_D(t) = \VEV{\phi_D^{(1)}(t)}_P$,
$K_D^{(N)}(t,s) = \VEV{\phi_D^{(1)}(t)\phi_D^{(1)}(s)}_P$ and
$M_D^{(N)}(t,s) = \VEV{\phi_D^{(1)}(t)\phi_D^{(2)}(s)}_P$.
Under Eq.~\eqref{eq:zero_mean_cond} the field has zero mean and
$\GNN=\VEV{A_D^2}_P K_D^{(N)}$.

At $D=1$, $K_1$ involves a single unit and does not depend on $N$:
\begin{equation}
    \GNN_{D=1}(t,s) = \VEV{A_1^2}_P \int \mathrm{d}B_1\, P_{B_1}(B_1) \int \mathrm{d}C_1\, P_{C_1}(C_1)\, f(B_1 t + C_1)\, f(B_1 s + C_1).
    \label{eq:2pt_D1_exact}
\end{equation}
The single-layer two-point function is therefore the same at every width~\cite[App.~B]{Halverson:2020trp},
and it is a two-dimensional integral over the laws of $B_1$ and $C_1$.
\secref{sec:numerical} evaluates this integral by deterministic quadrature
instead of by sampling networks; the reason is given at the end of
\secref{sec:nnft_cutoff}. The width independence and the integral form
also hold when $(A_1,B_1,C_1)$ are dependent, provided
$\Ebb[A_1f(B_1t+C_1)]=0$ for all $t$ (for instance if
$\Ebb[A_1\mid B_1,C_1]=0$, or if $f$ averages to zero over a period and
the phases are uniform as in Proposition~\ref{prop:uniform_phases}): then $\GNN_{D=1}$ is given by
Eq.~\eqref{eq:2pt_D1_exact} with $\VEV{A_1^2}_P P_{B_1}P_{C_1}$ replaced by
the amplitude-weighted measure
$\mu_{\mathrm{eff}}\equiv\Ebb[A_1^2\mid B_1,C_1]\,P_{B_1,C_1}$.
We use this form in \secref{sec:nnft_halverson}. How the width enters
beyond Eq.~\eqref{eq:2pt_D1_exact}, through the higher-point functions at
$D=1$ and through the two-point function itself at $D\ge2$, is discussed in
\secref{sec:nnft_finiteN}.

\subsection{Stationarity and reflection positivity at finite width}
\label{sec:nnft_rp}

Each parameter draw gives a trajectory $x(t)$. We write $\Ebb$ for
the average over draws. Suppose that a network reproduces the harmonic
oscillator propagator for every pair of times. What does this tell us about
the ensemble of trajectories? We focus on the roles of stationarity and
reflection positivity (RP) in reconstructing a quantum theory from Euclidean
correlation functions~\cite{Osterwalder:1973dx,Osterwalder:1975tc}.
Physically, RP is the condition under which Euclidean
correlation functions describe a quantum system. For a stationary field, RP
allows one to build from these correlation functions a Hilbert space of
states, on which the time translations by $t\ge0$ act as $e^{-tH}$ with a
Hamiltonian $H\ge0$~\cite[Ch.~1]{Neeb:2018rp}. Without RP this construction fails.

\subsubsection{Stationarity under time translations}

\begin{mathmodule}{Definition (Stationarity)}
A field $x(t)$ is stationary if shifting all observation times by the
same amount leaves the joint probability distribution of the field
values $x(t_1),\ldots,x(t_r)$ unchanged for every finite list of times.
\end{mathmodule}

Fix two intervals $I_1$ and $I_2$. For a stationary field, the probability
that $x(t_1)$ lies in $I_1$ and $x(t_2)$ lies in $I_2$ depends only on
$t_2-t_1$. How can a network achieve this symmetry?

\begin{proposition}[Stationarity with uniform phases]
\label{prop:uniform_phases}
In the single-layer network of \secref{sec:nnft_arch}, let $f$ have
period $P$. Suppose that, conditional on all amplitudes and frequencies,
the phases $C_1^{(i)}$ modulo $P$ are independent and uniform on $[0,P)$.
Then the field is stationary at every finite width $N$.
\end{proposition}

\begin{proof}
A shift $t\mapsto t+a$ adds $B_1^{(i)}a$ to the phase of unit $i$
modulo $P$. At fixed amplitudes and frequencies these shifts preserve
the joint probability distribution of the phases and hence that of the
field values~\cite{Halverson:2021aot,Meronen:2021per}.
\end{proof}

Proposition~\ref{prop:uniform_phases} extends to every depth: the deeper
layers depend on $t$ only through the first layer, so if the phases
$C_1^{(i)}$ are uniform modulo the period and independent of all other
parameters, as under Eq.~\eqref{eq:factorized_P} with such a phase law, a
common shift of all times leaves the law of the field unchanged.

At depth one, among the activations of \secref{sec:numerical} only the periodic ones
allow a nonconstant two-point function that is stationary on the whole time axis.
Let different units have independent parameters, and let each unit have zero
mean: $\Ebb[A_1f(B_1t+C_1)]=0$ for all $t$. Assume also that $\VEV{A_1^2}_P$
is finite, so that $\GNN$ is the covariance of the field. Two kinds of activations then give a stationary two-point function only if
it is constant (Proposition~\ref{prop:stationarity_mechanisms}): a bounded
activation that has finite limits at both ends of the real line (the step and
sigmoid functions and the wave packets), and an activation whose absolute value
diverges at one end (ReLU and GeLU). A periodic
activation keeps oscillating and escapes this restriction.

How restrictive is the assumption of uniform phases? For $f(x)=\cos(2\pi x)$ at $D=1$, with $A_1$
centered, all three parameters independent and the laws of $B_1$ and $C_1$ even, the identity
$\cos(2\pi(Bt+C))\cos(2\pi(Bs+C))=\tfrac12\cos(2\pi B(t-s))+\tfrac12\cos(2\pi B(t+s)+4\pi C)$
gives
\begin{equation}
    \GNN_{\cos}(t,s) = \frac{\VEV{A_1^2}_P}{2}\, \Ebb\Bigl[ \cos\bigl(2\pi B_1(t-s)\bigr) + \varphi_{C_1}(2)\,\cos\bigl(2\pi B_1(t+s)\bigr) \Bigr],
    \qquad \varphi_{C_1}(\xi) \equiv \VEV{e^{2\pi\ri\xi C_1}}_P .
    \label{eq:cos_general_BC}
\end{equation}
For $0<a_1<\infty$ and $\Pbb(B_1\ne0)>0$, the field is stationary only if
$\varphi_{C_1}(2)=0$. For a general activation of period one, stationarity
follows when $C_1$ is uniform modulo $1$
(Proposition~\ref{prop:uniform_phases}), that is, when $\varphi_{C_1}(j)=0$
for all integers $j\neq0$. A uniform law on an interval has this property if
and only if the length of the interval is an integer, and the length matters
in practice. In Eq.~\eqref{eq:review_cosine_densities} the angular phase
$2\pi C$ is uniform on $[-\pi,\pi)$, so $C$ is uniform on an interval of
length one and the field is stationary. If instead $C_1$ itself were uniform
on $[-\pi,\pi]$, an interval of length $2\pi$, then
$\varphi_{C_1}(2)=\sin(4\pi^2)/(4\pi^2)\approx0.0248$. For $\cos(2\pi x)$,
the nonstationary second term of Eq.~\eqref{eq:cos_general_BC} would then be
about $0.012\,\VEV{A_1^2}_P$ at $t+s=0$, far larger than the target at the
largest separation of the window, $G(10)\approx2.3\times10^{-5}$. A network
with this phase law could therefore not fit the target at large separations.
Under $|C_1|\le\pi$ the longest interval of integer length
symmetric about zero is
$[-3,3]$, six periods; this is why the phase laws of \secref{sec:numerical}
are initialized on $[-3,3]$ (Appendix~\ref{app:detail}). They are then
trained without a uniformity constraint, so stationarity is not guaranteed.

Stationarity matters for extrapolation. At fixed $t-s$, it preserves the
fit when we shift both times outside the training window. It does not
constrain the decay at separations $|t-s|>10$, which are absent from
training.

\subsubsection{Two-point reflection positivity}

\begin{mathmodule}{Definition (Two-point RP)}
Suppose $\Ebb[x(t)^2]<\infty$. Write $\bar x(t)=\Ebb[x(t)]$ for the mean
and $K(t,s)=\GNN(t,s)-\bar x(t)\bar x(s)$ for the covariance. Two-point RP
requires the reflected covariance matrix
\begin{equation}
    M_{ij}=K(-t_i,t_j),\qquad 1\le i,j\le r,
    \label{eq:twopoint_rp_def}
\end{equation}
to be symmetric with no negative eigenvalues for every finite list of
positive times $t_1,\ldots,t_r$.
\end{mathmodule}

\begin{mathmodule}{Example (Harmonic oscillator)}
For the oscillator, $M_{ij}=\tfrac12 e^{-t_i}e^{-t_j}$. This matrix
has one positive eigenvalue and $r-1$ zero eigenvalues.
\end{mathmodule}

In the oscillator example above, $r-1$ eigenvalues of $M$ are exactly
zero. For a network fitted to the oscillator two-point function, even a small
fitting error can therefore make one of these eigenvalues negative. A good fit
alone thus does not ensure two-point RP.

The fits of \secref{sec:numerical} probe only a discrete set of time
separations, so they do not constrain the covariance at separations smaller
than the grid spacing. Two-point RP on the same time interval does: it forces
a cusp at zero separation. More precisely, suppose that a continuous, nonconstant
stationary covariance $K(t,s)=k(t-s)$ satisfies two-point RP on $[-L,L]$.
Then $k$ has a cusp at zero separation, $k'(0^+)<0$.

For a network with a Lipschitz activation and bounded parameters, a
stationary covariance has $k'(0^+)=0$. Unless the covariance is constant,
the network therefore violates two-point RP on every interval, at any
width and depth (Theorem~\ref{thm:gaussian_rp_cusp}(2)). Improving the fit
cannot remove this violation.

Even an exact reproduction of the oscillator propagator does not guarantee
full RP~\cite[Thm.~4.1]{Harvey:2026iqd}. \secref{sec:finiteN_fullrp} gives an example at finite width
that satisfies two-point RP but violates full RP.

\subsection{Activations and depth}
\label{sec:nnft_halverson}
\label{sec:nnft_theorems}

This subsection describes how the choice of activation and the depth shape
the two-point function. Five of the activations of \secref{sec:numerical}
have period one: the cosine $\cos(2\pi x)$, the triangle, square and sawtooth
waves, and the beat wave $\cos(\pi x)\cos(3\pi x)$. At depth one their
two-point function has a simple structure (\secref{sec:nnft_harmonic}),
which shows how the frequency law must be matched to the harmonic content of
$f$. \secref{sec:nnft_cutoff} shows what the bounded frequencies of
Eq.~\eqref{eq:compact_support} do at short distances. We then turn to
monotone activations (\secref{sec:nnft_mono}) and to deeper networks
(\secref{sec:nnft_deep}). Among the
activations of \secref{sec:numerical}, the ReLU, step and sigmoid functions
are monotone (the GeLU function is not), and the step and sigmoid functions
and the three wave packets satisfy the condition $0\le f\le1$ of
Theorem~\ref{thm:deep_unified}(1).
In the following discussion, let $\tau\equiv|t-s|$ denote the Euclidean time separation.

\subsubsection[Harmonic factorization]{Harmonic factorization}
\label{sec:nnft_harmonic}

We first show that, at depth one with uniform phases, the activation and the
parameter law enter the two-point function separately: the activation through
its harmonic weights, and the parameter law through a symmetrized frequency
law (Eq.~\eqref{eq:harmonic_sum_g} below). This tells us which frequency law
reproduces the oscillator for a given periodic activation.

Let $D=1$ and $0<a_1<\infty$. Let $f$ have period one, zero average and
$0<R_f(0)<\infty$, where $R_f(u)=\int_{-1/2}^{1/2}f(x)f(x+u)\,\mathrm dx$ is
the autocorrelation of $f$. We expand $f$ in the Fourier series
$f(x)=\sum_{k\ge1}[u_k\cos(2\pi kx)+v_k\sin(2\pi kx)]$ and define its
harmonic weights $h_k=(u_k^2+v_k^2)/(2R_f(0))$, so that $\sum_kh_k=1$. Let
$C_1$ be uniform modulo $1$ and independent of $(A_1,B_1)$; $A_1$ and $B_1$
may be dependent. Define the amplitude-weighted, symmetrized frequency law and its
cosine transform,
\begin{equation}
    Q_{\mathrm{sym}}(\mathcal{B}) \equiv \frac{\Ebb\bigl[A_1^2\bigl(\mathbf{1}_{\{B_1 \in \mathcal{B}\}} + \mathbf{1}_{\{-B_1 \in \mathcal{B}\}}\bigr)\bigr]}{2\,\Ebb[A_1^2]},
    \qquad \psi_Q(\tau) \equiv \int_{\mathbb{R}} \cos(2\pi b \tau)\, Q_{\mathrm{sym}}(\mathrm{d}b).
    \label{eq:Qsym_factorization}
\end{equation}
If $B_1$ is independent of $A_1$ and has a probability density $P_{B_1}$,
then $Q_{\mathrm{sym}}$ has the density
$q(b)=[P_{B_1}(b)+P_{B_1}(-b)]/2$ on $\mathbb R$. This is $P_{B_1}$ itself
when $P_{B_1}$ is even. In either case, the density of $|B_1|$ on $[0,\infty)$ is $2q$.

Averaging over the phase gives $\Ebb_{C_1}[f(B_1t+C_1)f(B_1s+C_1)]=R_f(B_1(t-s))$
and $\Ebb_{C_1}[f(B_1t+C_1)]=0$. By the second identity,
$\Ebb[A_1f(B_1t+C_1)]=0$ whatever the joint law of $(A_1,B_1)$, so the terms
between different units vanish. The first identity, with
$R_f(u)=R_f(0)\sum_kh_k\cos(2\pi ku)$, then gives
\begin{equation}
    g(\tau) \equiv \frac{\GNN(\tau)}{\GNN(0)}
    = \int_{\mathbb R}\frac{R_f(b\tau)}{R_f(0)}\,Q_{\mathrm{sym}}(\mathrm db)
    = \sum_{k=1}^{\infty} h_k\, \psi_Q(k\tau).
    \label{eq:harmonic_sum_g}
\end{equation}
The field is stationary and its two-point function is the same at every $N$.
The activation enters only through its harmonic weights $h_k$, and the
parameter law only through $Q_{\mathrm{sym}}$. For the triangle wave,
this sum over harmonics was derived in
Ref.~\cite[App.~A.3]{Meronen:2021per}. Reproducing
$g(\tau)=e^{-m\tau}$ is therefore a deconvolution problem: we need a
probability measure $Q_{\mathrm{sym}}$ whose cosine transform, summed over
the harmonics, gives the exponential. Table~\ref{tab:periodic_exact} lists
the harmonic weights of the five activations.

For $g(\tau)=e^{-m\tau}$ this problem has explicit solutions, all with
unbounded frequency support. If $h_1>1/2$, the solution is unique even among
finite signed symmetric measures, so an exact parameter law exists if and only if this
solution is nonnegative (Theorem~\ref{thm:uniqueness_and_moebius}(1)). The
solution is a probability measure for the cosine~\cite{Halverson:2021aot} and the triangle wave. For
the square wave it takes negative values, so no exact parameter law exists
in this setting. These
single-layer solutions are given in Theorem~\ref{thm:uniqueness_and_moebius}
of Appendix~\ref{app:proof_uniqueness} and are compared with the learned laws in \secref{sec:comparison}.

\begin{table}[htb]
    \centering
    \caption{The periodic activations of \secref{sec:numerical}: harmonic
    weights $h_k$ (Eq.~\eqref{eq:harmonic_sum_g}) and the slope constant $c_f$
    of Proposition~\ref{prop:short_distance}.}
    \label{tab:periodic_exact}
    \begin{tabular}{llc}
        \toprule
        Activation & Harmonic weights $h_k$ & $c_f$ \\
        \midrule
        $\cos(2\pi x)$ & $h_1=1$ & $0$ \\
        triangle & $96/(\pi^4k^4)$, $k$ odd & $0$ \\
        square & $8/(\pi^2k^2)$, $k$ odd & $4$ \\
        sawtooth & $6/(\pi^2k^2)$ & $6$ \\
        beat & $h_1=h_2=1/2$ & $0$ \\
        \bottomrule
    \end{tabular}
\end{table}

\subsubsection[Frequency cutoff and short distances]{Frequency cutoff and short distances}
\label{sec:nnft_cutoff}

Under Eq.~\eqref{eq:compact_support} none of these exact solutions is
available, and the behavior
of $g$ at short distances depends on whether $f$ has jumps.

\begin{proposition}[Short-distance behavior at depth one]
\label{prop:short_distance}
In the setting of Eq.~\eqref{eq:harmonic_sum_g}, let
$\int b^2\,Q_{\mathrm{sym}}(\mathrm db)<\infty$, and write
$\Ebb_Q|b|\equiv\int|b|\,Q_{\mathrm{sym}}(\mathrm db)$.
\begin{enumerate}
\item If $f$ is Lipschitz (cosine, triangle and beat waves), then
    $1-g(\tau)=O(\tau^2)$ as $\tau\to0$.
\item If $f$ is piecewise $C^1$ with bounded derivative between
finitely many jump discontinuities $x_r$ in one period,
let $J_r \equiv f(x_r^+)-f(x_r^-)$ denote the corresponding jumps.
    Then $1-g(\tau)=c_f\,\Ebb_Q|b|\,\tau+O(\tau^2)$ with
    $c_f=\sum_rJ_r^2/(2R_f(0))$; $c_f=4$ for the square wave and $c_f=6$ for
    the sawtooth wave. For the square wave with $|B_1|\le B_{\max}$ the
    relation is exact, $g(\tau)=1-4\,\Ebb_Q|b|\,\tau$, for
    $\tau\le1/(2B_{\max})$.
\end{enumerate}
\end{proposition}

The target has $1-e^{-m\tau}=m\tau+O(\tau^2)$. A Lipschitz activation
with bounded frequencies therefore cannot produce the cusp of the oscillator.
Without a cusp, its two-point function violates two-point RP on every
interval unless it is constant (Theorem~\ref{thm:gaussian_rp_cusp}(2)). An activation with jumps produces a
cusp when $\Ebb_Q|b|>0$, and its slope is right when
$\Ebb_Q|b|=m/c_f$, that is, $1/4$ for the square wave and $1/6$ for the
sawtooth wave at $m=1$. A cusp alone does not give two-point RP, however.
For the square wave with $|B_1|\le B_{\max}$, the linear relation
$g(\tau)=1-4\,\Ebb_Q|b|\,\tau$ of Proposition~\ref{prop:short_distance}(2) is
not log-convex unless $g$ is constant, so by
Theorem~\ref{thm:gaussian_rp_cusp}(1) this network, too, violates two-point
RP on every interval.

The error caused by truncating an exact law, and the role of the width, are
discussed in \secref{sec:nnft_finiteN}. Finally, at large separation, the
two-point function is costly to estimate by sampling the network parameters
from their probability distributions: averaging
$x(t)x(s)$ over $M$ sampled networks has a relative error of order
$e^{m|t-s|}/\sqrt M$ for the Gaussian target~\cite{Zhang:2026opt}, so that at $m=1$ an accuracy of $1\%$
at $|t-s|=10$ would need about $5\times10^{12}$ samples.
\secref{sec:numerical} therefore evaluates $\GNN$ at $D=1$ by deterministic
quadrature.

\subsubsection[Monotone activations]{Monotone activations}
\label{sec:nnft_mono}

The ReLU, step and sigmoid functions are monotone. For these activations at
depth one, Theorem~\ref{thm:mono_nogo} shows that the two-point function
cannot come arbitrarily close to the oscillator propagator on a finite window.
As long as the units have zero mean, its largest deviation from the propagator
on the window is at least a positive amount fixed by the window length,
whatever the parameter laws.

\begin{theorem}[Monotone activations at depth one]
\label{thm:mono_nogo}
Let $D=1$ and let $f$ be monotone (ReLU, step, sigmoid). Assume
$\Ebb[A_1f(B_1t+C_1)]=0$ for all $t$, as is the case when $A_1$ is
independent of $(B_1,C_1)$ and $\VEV{A_1}_P=0$.
\begin{enumerate}
\item For all $t_1<t_2\le s_1<s_2$,
    \begin{equation}
        \Delta_{\square}\GNN \equiv \GNN(t_2,s_2) - \GNN(t_1,s_2) - \GNN(t_2,s_1) + \GNN(t_1,s_1) \ge 0 .
        \label{eq:four_corner_mono}
    \end{equation}
    A continuous, nonconstant stationary covariance $G^*$ with two-point RP on
    $[-T/2,T/2]$ has $\Delta_\square G^*<0$ for all such times. Hence
    $\sup|\GNN-G^*|\ge\tfrac14\max(-\Delta_\square G^*)$ on $[-T/2,T/2]^2$.
    For the oscillator,
    \begin{equation}
        \sup_{t,s \in [-T/2, T/2]} \bigl|\GNN(t,s) - G(t,s)\bigr| \ge \frac{1}{8}\bigl(1 - e^{-T/2}\bigr)^2 ,
        \label{eq:mono_linf_bound}
    \end{equation}
    which is $0.1233$, or $24.7\%$ of $G(0)$, for $T=10$.
\item The supremum of the relative error on $[-T/2,T/2]^2$ obeys
    \begin{equation}
        R_{\max} \equiv \sup_{t,s} \left| \frac{\GNN(t,s) - G(t,s)}{G(t,s)} \right| \ge \tanh^2\!\left(\frac{T}{4}\right) \approx 97.3\% \quad (T = 10).
        \label{eq:mono_rmax_bound}
    \end{equation}
\end{enumerate}
\end{theorem}

The bounds hold for every $N$ and every parameter law that satisfies the
assumption on the mean, in particular every law of the
form~\eqref{eq:factorized_P} with Eq.~\eqref{eq:zero_mean_cond}. At depth
one, a network with a monotone activation therefore stays at least this far
from the oscillator propagator, whatever frequency law it uses. The reason is
that each unit is a monotone function of $t$, so that the increments of the
field over two disjoint intervals are never anticorrelated, whereas those of a
nonconstant stationary covariance with two-point RP are. The proof is given
in Appendix~\ref{app:proof_mono},
together with an example showing that the assumption on the mean cannot be
dropped.

By the theorem, a network with the ReLU, step or sigmoid function at $D=1$
has a largest relative error of at least $97.3\%$ on the window of
\secref{sec:numerical}, for every parameter law of the
form~\eqref{eq:factorized_P} with $\VEV{A_1}_P=0$ and at every width.
\secref{sec:numerical} trains these networks with the zero mean of $A_1$
imposed by a penalty; their mean relative errors on the test pairs are
$353\%$, $265\%$ and $287\%$, the same at all three widths
(Table~\ref{tab:refined_accuracy}), so that even the mean exceeds this bound.

This does not contradict universal
approximation~\cite[Thm.~1]{Leshno:1993}. A single hidden layer with the
ReLU, step or sigmoid function approximates any continuous function uniformly
on compact sets, but with weights chosen for that function. Here the weights
are independent random variables, and the bound constrains the covariance of
the resulting field, which is an average over them.

\subsubsection[Deeper networks]{Deeper networks}
\label{sec:nnft_deep}

At depth $D\ge2$, the two-point function is no longer given by the two-dimensional
integral~\eqref{eq:2pt_D1_exact}. Theorem~\ref{thm:deep_unified} gives
three results: (1) for activations with $0\le f\le1$, a lower bound (the
pedestal) on the two-point function at large time separations; (2) an exact
description of the two-point function by a Markov chain over the layers, for
periodic activations with uniform phases and Gaussian couplings; and (3) the
limit of infinite width, at every depth.

\begin{theorem}[Deeper networks]
\label{thm:deep_unified}
Consider the network~\eqref{eq:arch_layer1}--\eqref{eq:arch_out} with
Eqs.~\eqref{eq:factorized_P} and~\eqref{eq:zero_mean_cond}, and with $D\ge2$ in items (1) and (2).
\begin{enumerate}
\item (Pedestal.) Assume $0<a_D\le A_{\max}^2$ and let $0\le f\le1$, as for the step and sigmoid functions. Then
    $\mu_D(t)\ge\GNN(t,t)/\VEV{A_D^2}_P$, and
    \begin{align}
        \GNN(t,s)&=\VEV{A_D^2}_P\bigl[\mu_D(t)\mu_D(s)+\operatorname{Cov}\bigl(\phi_D^{(1)}(t),\phi_D^{(1)}(s)\bigr)\bigr] \nn\\
        &\ge\frac{\GNN(t,t)\GNN(s,s)}{A_{\max}^2}+\VEV{A_D^2}_P\operatorname{Cov}\bigl(\phi_D^{(1)}(t),\phi_D^{(1)}(s)\bigr).
        \label{eq:pedestal_bound}
    \end{align}
    If this covariance is nonnegative at distant times, $\GNN(t,s)$ cannot
    fall below the pedestal $\GNN(t,t)\GNN(s,s)/A_{\max}^2$ there, which is about $0.01$
    for $\GNN(t,t)\approx\GNN(s,s)\approx1/2$, far above $G(10)$.
\item (Markov chain for periodic activations.) Let $f$ have period one,
    zero average and harmonic weights $h_k$ (Eq.~\eqref{eq:harmonic_sum_g}). Let $C_1$ be uniform modulo
    $1$ and independent of $(A_1,B_1)$, and for $\ell=2,\dots,D$ let
    $C_\ell$ be uniform modulo $1$ and $B_\ell\sim\mathcal N(0,\sigma_\ell^2)$.
    Define
    \begin{equation}
        V_\ell(t,s) \equiv \frac{1}{N}\sum_{j=1}^{N} \Bigl(x_\ell^{(j)}(t) - x_\ell^{(j)}(s)\Bigr)^2 .
        \label{eq:V_ell_def}
    \end{equation}
    Then, for every $N$ and $2\le\ell\le D$, the pairs $(x_\ell^{(i)}(t),x_\ell^{(i)}(s))$ given
    layer $\ell-1$ are independent copies of
    $\bigl(A_\ell f(\sigma_\ell\sqrt{V_{\ell-1}}\,Z+\tilde C),\,A_\ell f(\tilde C)\bigr)$
    with $Z\sim\mathcal N(0,1)$ and $\tilde C$ uniform on $[0,1)$. Hence
    $V_1\to V_2\to\cdots\to V_{D-1}$ is a Markov chain, the law of $V_1$
    depends only on $t-s$, and
    \begin{equation}
        \GNN(t,s)=\VEV{\mathcal H\bigl(V_{D-1}(t,s)\bigr)}_P,\qquad
        \mathcal H(v)=\VEV{A_D^2}_P\,R_f(0)\sum_{k\ge1}h_k\,e^{-2\pi^2k^2\sigma_D^2v},
        \label{eq:exact_1d_markov_G}
    \end{equation}
    is stationary.
\item (Infinite width.) Let the parameter laws be independent of $N$.
    \begin{enumerate}
    \item Define kernels recursively by
        $\mathcal K_1(t,s)=\VEV{A_1^2}_P\Ebb[f(B_1t+C_1)f(B_1s+C_1)]$ and,
        for $\ell\ge2$,
        $\mathcal K_\ell(t,s)=\VEV{A_\ell^2}_P\Ebb[f(U_\ell(t)+C_\ell)f(U_\ell(s)+C_\ell)]$
        with $U_\ell\sim\GP(0,\VEV{B_\ell^2}_P\mathcal K_{\ell-1})$
        independent of $C_\ell$. Let the parameters be bounded as in
        Eq.~\eqref{eq:compact_support}, and let $f$ be Lipschitz, or one of
        the step function, the square and sawtooth waves and the square wave
        packet (Table~\ref{tab:activations}), with
        $\Pbb\bigl(U_\ell(t)+C_\ell\in\mathcal D_f\bigr)=0$ for all $t$
        and $\ell\ge2$, where $\mathcal D_f$ is the set of discontinuities
        of $f$ (this holds whenever $\VEV{B_\ell^2}_P\mathcal K_{\ell-1}(t,t)>0$). Then the finite-dimensional distributions of $x$ converge as
        $N\to\infty$ to those of $\GP(0,\mathcal K_D)$.
    \item Under the conditions of (a) and for Lipschitz $f$, the limit is not
        $\GP(0,G)$ on any interval $I$, at any $D\ge1$.
    \end{enumerate}
\end{enumerate}
\end{theorem}

\begin{proof}[Proof of (1) and (2)]
(1) $f^2\le f$ gives $\GNN(t,t)=\VEV{A_D^2}_P\Ebb[\phi_D(t)^2]\le\VEV{A_D^2}_P\mu_D(t)$,
and $\VEV{A_D^2}_P\le A_{\max}^2$.
(2) Given layer $\ell-1$, the pre-activations $u^{(i)}(t)$ and $u^{(i)}(s)$ of
unit $i$ are jointly Gaussian, and $u^{(i)}(t)-u^{(i)}(s)\sim\mathcal N(0,\sigma_\ell^2V_{\ell-1})$.
Since $f$ has period one and $C_\ell^{(i)}$ is uniform modulo one, the pair
$(u^{(i)}(t)+C_\ell^{(i)},u^{(i)}(s)+C_\ell^{(i)})$ modulo one has the law of
$(\tilde C+\sigma_\ell\sqrt{V_{\ell-1}}Z,\tilde C)$, with $\tilde C$ uniform and
independent of $Z$. The units are independent given layer $\ell-1$. For
$\ell=1$ the same argument, with the uniform $C_1$, shows that the law of
$V_1(t,s)$ depends only on $t-s$. Finally
$\Ebb[f(y+\tilde C)f(\tilde C)]=R_f(y)=R_f(0)\sum_kh_k\cos(2\pi ky)$ and
$\Ebb[\cos(2\pi k\sigma Z\sqrt v)]=e^{-2\pi^2k^2\sigma^2v}$ give $\mathcal H$.
\end{proof}

The proof of (3) is in Appendix~\ref{app:proof_deep_nogo}. It compares
the increment variances
$\Delta_\ell(t,s)\equiv\mathcal K_\ell(t,t)+\mathcal K_\ell(s,s)-2\mathcal K_\ell(t,s)$
of the layers with that of the target.
The recursion of the kernels in (3)(a) is the standard one for wide
networks~\cite{Lee:2017nngp,Matthews:2018nngp}. The convergence theorems of
Refs.~\cite{Matthews:2018nngp,Hanin:2023gp} assume Gaussian biases. Here the
phases $C_\ell$ play the role of the biases and are bounded, so we prove the
convergence for this case in the appendix.

Two remarks
connect the theorem to \secref{sec:numerical}: item (2) motivates the
numerical scheme used there for $D=3,5$ but is not exact for the networks
there, and item (3) does not apply to them directly.
\begin{itemize}
\item By item (2), the two-point function can be computed layer by
    layer: given layer $\ell-1$, the joint law of the outputs of layer $\ell$
    at $t$ and $s$ depends only on one number, $V_{\ell-1}(t,s)$. The
    numerical scheme of \secref{sec:numerical} for $D=3,5$ is based on this
    property (Appendix~\ref{app:detail}). For the networks there, however, the
    property is not exact: their couplings are bounded
    (Eq.~\eqref{eq:compact_support}) and hence not Gaussian, and their learned
    phases need not be uniform. The scheme treats the pre-activations as
    Gaussian, which is a central-limit approximation.
\item Item (3) assumes parameter laws that do not depend on $N$. The laws of
    \secref{sec:numerical} are trained separately for each $N$,
    and for $D=3,5$ the initial frequency law of the first layer has the
    width $0.32/\sqrt N$ (Eq.~\eqref{eq:b1_init_setup}). Item (3) therefore
    does not constrain these networks directly.
    Item (3)(b) is restricted to Lipschitz activations; we make no
    statement here about the limit for the activations with jumps in (a).
\end{itemize}

\subsection{Finite width: no-go results and trade-offs}
\label{sec:nnft_finiteN}

The networks of \secref{sec:numerical} share a fixed setting:
\begin{enumerate}
\renewcommand{\theenumi}{S\arabic{enumi}}\renewcommand{\labelenumi}{(\theenumi)}
\item a finite width $N$;
\item parameter laws of bounded support, as in Eq.~\eqref{eq:compact_support}.
\end{enumerate}
Within this setting, we ask which of the following properties of the target
such a network can have at the same time:
\begin{enumerate}
\renewcommand{\theenumi}{P\arabic{enumi}}\renewcommand{\labelenumi}{(\theenumi)}
\item the oscillator propagator $\GNN(t,s)=\tfrac12e^{-|t-s|}$, including its
    cusp at $t=s$;
\item stationarity;
\item reflection positivity, for the two-point function (two-point RP) or
    for all observables (full RP).
\end{enumerate}
The target is a Gaussian field, so we do not ask the network for
non-Gaussian correlations. A finite width can produce them nevertheless.
When the parameter laws do not depend on $N$, the connected $n$-point
functions at $D=1$ are $O(N^{1-n/2})$ for finite moments
(Eq.~\eqref{eq:review_cumulants}), and the field becomes a Gaussian process
as $N\to\infty$ under the conditions of Theorem~\ref{thm:deep_unified}(3),
that is, a (generalized) free field (\secref{sec:nnft_review}). If
this limit is stationary, full RP reduces to two-point RP
(Proposition~\ref{prop:gaussian_limit_rp}).

The rest of this subsection has three parts.
\begin{itemize}
\item \secref{sec:finiteN_fullrp} asks, without the bounds (S2), whether
  (P1), (P2) and full RP can hold together at finite width. For the
  activations listed there they cannot
  (Corollary~\ref{cor:finite_network_rp}). This obstruction comes from the
  finite width alone: in a stationary Gaussian limit $N\to\infty$, full RP reduces to
  two-point RP (Proposition~\ref{prop:gaussian_limit_rp}).
\item \secref{sec:finiteN_bounded} adds the bounds (S2), under which the
  networks of \secref{sec:numerical} are trained. For the activations and
  phases stated there, (P1) then fails near $t=s$
  (Theorem~\ref{thm:bounded_freq_nogo}), and a stationary, nonconstant
  two-point function violates two-point RP
  (Corollary~\ref{cor:bounded_freq_rp}).
\item \secref{sec:finiteN_tradeoffs} describes what is kept and what is lost
  on the ways around these obstructions (Table~\ref{tab:finiteN_tradeoffs}),
  how the width enters, and what this means for the numerical study.
\end{itemize}

\subsubsection{Full reflection positivity at finite and infinite width}
\label{sec:finiteN_fullrp}

In \secref{sec:nnft_rp}, we tested reflection positivity only for linear
combinations of the centered field values $x(t_i)-\bar x(t_i)$. What
happens when we also allow nonlinear functions of the field values?

\begin{mathmodule}{Definition (Full RP)}
Let $(\theta x)(t)=x(-t)$. For any finite list of positive times, let
$F[x]=F_0(x(t_1),\ldots,x(t_r))$ with $F_0$ a bounded, measurable
complex function~\cite[Sec.~3]{Ferko:2025ogz}. Full RP requires
\begin{equation}
    q(F,F)\equiv\Ebb\!\left[\overline{F[\theta x]}\,F[x]\right]\ge0
    \label{eq:full_rp_def}
\end{equation}
for every such $F$.
\end{mathmodule}

For the following activations (among them the cosine, triangle and beat
waves trained in \secref{sec:result}), stationarity and full RP together
impose a restriction at any finite depth.

\begin{corollary}[Obstruction to full RP at finite width]
\label{cor:finite_network_rp}
Consider the network of \secref{sec:nnft_arch} at finite width and
depth with ReLU, GeLU, sigmoid, cosine, triangle wave, beat wave,
Gaussian packet or triangular packet activation. If the field is
stationary on $\mathbb R$ and satisfies full RP, almost every
trajectory is constant in time.
\end{corollary}

Theorem~\ref{thm:finite_rp_nogo} gives the general result.
To see its consequence for learning, consider an exact fit before
imposing the frequency cutoff.

\begin{mathmodule}{Example (The oscillator at finite width)}
Take a single layer with $f(z)=\cos(2\pi z)$ and independent parameters.
Let the phases be uniform on $[-1/2,1/2)$, the amplitudes be $\pm1$
with equal probability, and the angular frequencies $2\pi B_1$ have
the Cauchy probability density $p(b)=1/[\pi(1+b^2)]$ on $\mathbb R$.
At every finite width the field is stationary and
\[
    \GNN(t,s)=\tfrac12\,\Ebb[\cos(2\pi B_1(t-s))]
             =\tfrac12 e^{-|t-s|}.
\]
It satisfies two-point RP but violates full RP.
\end{mathmodule}

Proposition~\ref{prop:uniform_phases} gives stationarity. Averaging over
one period removes the term depending on $t+s$ in the product of the
two cosines. If full RP held, Corollary~\ref{cor:finite_network_rp}
would make almost every trajectory constant. The propagator would
then be independent of $t-s$. That this network violates full RP
at every finite width was shown by a different argument in
Ref.~\cite[Thm.~4.1]{Harvey:2026iqd}. Reference~\cite[Sec.~3.2]{Ferko:2026luj}
also notes that it does not reproduce the higher-point functions of the
oscillator. What changes when the width tends to
infinity? As $N\to\infty$, the field of this example becomes Gaussian by the
central limit theorem (\secref{sec:nnft_review}), and for a stationary Gaussian field
with mean zero, full RP reduces to two-point RP~\cite{Halverson:2021aot,Bailleul:2023wlq}:

\begin{proposition}[Reflection positivity in the Gaussian limit]
\label{prop:gaussian_limit_rp}
Let $x(t)$ be stationary with mean zero. Assume that for any finite
collection of times $t_1,\ldots,t_r$, the joint probability distribution
of the field values $x(t_1),\ldots,x(t_r)$ is Gaussian. Then full RP
is equivalent to two-point RP for all choices of positive times.
\end{proposition}

The Gaussian limit of the cosine example thus satisfies full RP.
Theorem~\ref{thm:gaussian_rp} and the example that follows it give
the details.

Theorem~\ref{thm:finite_rp_nogo} assumes locally absolutely continuous
trajectories. Among the
periodic activations of \secref{sec:numerical} it does not cover the square
and sawtooth waves, whose trajectories jump. For these activations, the
obstruction comes from the bounded frequencies instead. With uniform phases
and bounded first-layer frequencies, a stationary, nonconstant two-point
function of the square wave at every depth, or of the sawtooth wave at
$D=1$, violates two-point RP (Corollary~\ref{cor:bounded_freq_rp} below).
These networks therefore violate full RP as well, since full RP implies
two-point RP for a reflection-invariant field with finite second moments (the
first step of the proof of Theorem~\ref{thm:gaussian_rp}). Without
the bound on the frequencies, neither argument applies to the square and
sawtooth waves, and whether they can satisfy full RP at finite width is left
open here.

\subsubsection{Bounded frequencies}
\label{sec:finiteN_bounded}

The second obstruction comes from the bounds (S2). Under Eq.~\eqref{eq:compact_support}
no unit of the first layer oscillates faster than $B_{\max}$, and the
amplitudes and couplings of the later layers are bounded. For most
activations this already excludes the propagator near $t=s$.

\begin{theorem}[Bounded frequencies at finite width]
\label{thm:bounded_freq_nogo}
Let $N$ and $D$ be finite, and let the first-layer frequencies be bounded,
$|B_1^{(i)}|\le B_{\max}$. In each of the following cases, for every interval
$I$ of positive length and every $\varepsilon>0$, the relation
$\GNN(t,s)=\tfrac12e^{-|t-s|}$ fails for some $t\in I$ and some $s$ with $|t-s|\le\varepsilon$.
\begin{enumerate}
\renewcommand{\theenumi}{\alph{enumi}}\renewcommand{\labelenumi}{(\theenumi)}
\item $f$ is Lipschitz, and all parameters are bounded as in
    Eq.~\eqref{eq:compact_support}.
\item In the first layer, $f$ has period one and is piecewise constant,
    with finitely many jumps in a period, any two of which are at least $d>0$
    apart modulo one; the later layers may use other activations. The
    phases $C_1^{(i)}$ are uniform modulo one and independent of each other
    and of all other parameters, and $\Ebb[x(t)^2]<\infty$ for all $t$.
\item $D=1$, $f$ has period one and zero average, $C_1$ is uniform modulo one
    and independent of $(A_1,B_1)$, $\VEV{A_1^2}_P<\infty$, and $R_f(u)$
    coincides with a polynomial for some $u_0>0$ and all $0\le u\le u_0$.
\end{enumerate}
In cases (b) and (c), moreover, $\GNN(t,t+\tau)$ does not depend on $t$. In
case (b) it is a polynomial in $\tau$ of degree at most $N$ for
$0\le\tau\le d/B_{\max}$; in case (c) it is a polynomial in $\tau$ for
$0\le\tau\le u_0/B_{\max}$.
\end{theorem}

The proof is in Appendix~\ref{app:proof_bounded_freq}. In case (a), the
bounds on the parameters limit how fast a trajectory can change:
$|x(t)-x(s)|\le c\,|t-s|$, where $c$ depends on $f$, $N$, $D$ and the bounds
but is the same for every parameter draw. Hence
$\Ebb[(x(t+h)-x(t))^2]\le c^2h^2$, whereas the propagator requires this
mean-square increment to be $1-e^{-h}$, which is close to $h$ for small $h$.
This argument needs neither stationarity nor a zero mean. In case (b), each
first-layer unit changes its value between $t$ and $t+\tau$ with a
probability linear in $\tau$, and $N$ independent units give a polynomial of
degree at most $N$, whatever the later layers do. At $D=1$ the degree is at most one: for the
square wave, the polynomial is the linear relation
$g(\tau)=1-4\,\Ebb_Q|b|\,\tau$ of Proposition~\ref{prop:short_distance}(2).
Cases (a) and (b) differ in their dependence on the width. Case (a) holds for every $N$, and by
Theorem~\ref{thm:deep_unified}(3)(b) also in the limit $N\to\infty$ when the
laws do not depend on $N$. Case (b) is a statement at finite width: the
bound on the degree grows with $N$.

Cases (b) and (c) also decide two-point RP.

\begin{corollary}[Two-point RP with bounded frequencies]
\label{cor:bounded_freq_rp}
In case (b) or (c) of Theorem~\ref{thm:bounded_freq_nogo}, let
$\tau_*=d/B_{\max}$ or $\tau_*=u_0/B_{\max}$, respectively. If
$\GNN(t,t+\tau)$ is not constant for $0\le\tau\le\tau_*$, the network
violates two-point RP on $I_L=[-L,L]$ for every $L>0$.
\end{corollary}

The proof is in Appendix~\ref{app:proof_bounded_freq}. A covariance with
two-point RP on $I_L$ is a Laplace transform on $(0,2L)$
(Theorem~\ref{thm:gaussian_rp_cusp}(1)), and such a function coincides with
a polynomial near $\tau=0$ only if it is constant. The cusp of the square
wave at $D=1$ therefore does not restore two-point RP.
Theorem~\ref{thm:gaussian_rp_cusp}(2) gives the same conclusion for
Lipschitz activations with bounded parameters, if the covariance is
stationary and not constant. A similar statement is known for the free
field: with a sharp momentum cutoff, it is not reflection
positive~\cite[Thm.~3.2]{Bailleul:2023wlq}.

Case (a) covers every Lipschitz activation of \secref{sec:numerical} at
every depth, among them the cosine, triangle and beat waves. With uniform
phases, the square wave falls under (b) at every depth, with $d=\tfrac12$,
and the sawtooth wave falls under (c) at $D=1$, with
$R_f(u)=\tfrac13(1-6u+6u^2)$ for $0\le u\le1$. The other activations with
jumps, namely the step function, the square wave packet and the sawtooth
wave at $D\ge2$, are not covered, and we do not know whether the conclusion
holds for them. The phases of \secref{sec:numerical} are trained
without the uniformity constraint (Appendix~\ref{app:detail}), so for these
two activations the theorem does not apply to the learned networks
literally. Some restriction on $f$ is also necessary: an activation
can be tailored to the target, and a single frequency then reproduces the
propagator on the whole window of \secref{sec:numerical}
(Appendix~\ref{app:proof_bounded_freq}).

At finite width, the oscillator propagator (P1) is thus incompatible with
stationarity and full RP together, under the conditions of
Theorem~\ref{thm:finite_rp_nogo}. Under the bounds (S2), it fails near $t=s$
altogether, for every Lipschitz activation, for the square wave, and for the
sawtooth wave at $D=1$, the last two with uniform phases. For the same
activations, the bounds exclude two-point RP as well, for a stationary,
nonconstant two-point function (Theorem~\ref{thm:gaussian_rp_cusp}(2) and
Corollary~\ref{cor:bounded_freq_rp}). A network in this setting can
therefore only approximate the target, or reproduce it on a window while
losing some of its properties; each way has a cost.

\subsubsection{Trade-offs and the role of the width}
\label{sec:finiteN_tradeoffs}

By \secref{sec:finiteN_fullrp} and \secref{sec:finiteN_bounded}, a
network in the setting (S1)--(S2) cannot have all the properties
(P1)--(P3) of the target, under the conditions stated there. Some of them can
still be kept if something else is given up. We call such an exchange a
trade-off, and for each one ask what is kept, what is lost, and whether a
larger width $N$ reduces the loss. Table~\ref{tab:finiteN_tradeoffs} lists
four:
\begin{enumerate}
\renewcommand{\theenumi}{T\arabic{enumi}}\renewcommand{\labelenumi}{(\theenumi)}
\item the exact propagator (P1), at the price of the bounds (S2);
\item a Lipschitz activation, which loses the cusp, or an activation with
    jumps, which restores it at $D=1$ but not the exponential form near
    $t=s$;
\item the exact propagator and stationarity at every $N$, without the
    bounds, which come with non-Gaussian corrections and with violations of
    full RP and cluster decomposition;
\item a fit on a finite window, which controls neither the parameter law nor
    the two-point function outside the window.
\end{enumerate}
Giving up stationarity (P2) is not among them, for two reasons. First, the
target itself is stationary. Second, giving it up would not avoid the
obstruction at short distances: Theorem~\ref{thm:bounded_freq_nogo}(a) does
not assume (P2), so under (S2) a nonstationary network with a Lipschitz
activation meets the same obstruction near $t=s$. We discuss the four trade-offs in turn, then the origin of the
obstructions, and finally what they mean for the numerical study.

\begin{table}[htb]
    \centering
    \caption{Trade-offs at finite width. Each row states what can be kept,
    what is then lost or comes with it, and how the width $N$ enters. The conditions (uniform
    phases, a stationary nonconstant covariance, laws independent of $N$)
    are stated in the text.}
    \label{tab:finiteN_tradeoffs}
    \footnotesize
    \renewcommand{\arraystretch}{1.25}
    \begin{tabular}{l>{\raggedright\arraybackslash}p{0.25\textwidth}>{\raggedright\arraybackslash}p{0.3\textwidth}>{\raggedright\arraybackslash}p{0.27\textwidth}}
        \toprule
        & Kept & Lost & Role of $N$ \\
        \midrule
        (T1) & exact propagator (P1) & the bounds (S2) & none at $D=1$ \\
             & square wave, $D\ge2$: (P1) for $|t-s|\le N$ & bounded first-layer frequencies; laws independent of $N$ & the window grows with $N$ \\
        (T2) & Lipschitz $f$: Lipschitz trajectories & the cusp; two-point RP & none \\
             & square wave, sawtooth at $D=1$: the cusp at $D=1$ & exponential form near $t=s$; two-point RP & square wave: degree bound $N$; $\GNN$ can depend on $N$ at $D\ge2$ \\
        (T3) & (P1), (P2) at every $N$ (cosine--Cauchy, unbounded frequencies) & Gaussianity and cluster decomposition at $O(1/N)$; full RP & all three restored as $N\to\infty$; for Lipschitz $f$ under (S2), full RP is not \\
        (T4) & fit on a finite window & control of the law and of the two-point function outside the window & none \\
        \bottomrule
    \end{tabular}
\end{table}

\paragraph{(T1) Exact propagator versus bounded support.} Exact single-layer
parameter laws are known for the cosine and the triangle wave at every $N$
(Theorem~\ref{thm:uniqueness_and_moebius}). Their frequency laws, however,
have unbounded support. With bounded parameters, neither activation gives an
exact network (Theorem~\ref{thm:bounded_freq_nogo}(a)). Truncating the Cauchy law at $B_{\max}$ leaves
an error that oscillates at the cutoff frequency, decays only like
$1/|t-s|$, and rounds the cusp off at $|t-s|\lesssim1/(2\pi B_{\max})$
(Eq.~\eqref{eq:Halv_gibbs}).

The error caused by the truncation depends on the tail of the
exact law. At the cutoff $B_{\max}=20$ of \secref{sec:numerical}, the
truncated cosine solution leaves a mean relative error of $0.153\%$ on the
test pairs. The signed square-wave solution of
Theorem~\ref{thm:uniqueness_and_moebius}(2b) has a tail that decays like
$|b|^{-3}$ instead of $|b|^{-2}$, and truncating it leaves $0.00546\%$
(\secref{sec:comparison}). These numbers measure the truncation, not the
best that bounded laws can do: the learned cosine law, also bounded, reaches
$0.0392\%$ (Table~\ref{tab:refined_accuracy}).

At $D=1$ the two-point function does not depend
on $N$, so the width cannot reduce this truncation error. At $D\ge2$ it can. A
square-wave network with two layers and independent parameters reproduces
the propagator exactly for $|t-s|\le N$ (Eq.~\eqref{sec43ml:exact} in
\secref{sec:comparison}). It gives up the bound on the first-layer
frequencies, whose law must then have unbounded support by
Theorem~\ref{thm:bounded_freq_nogo}(b), and the independence of the laws
from $N$. In return, the window on which (P1) holds grows linearly with $N$.
On every interval $[-L,L]$ with $2L\le N$ the reflected covariance
matrix~\eqref{eq:twopoint_rp_def} is then that of the oscillator, so that
two-point RP holds there.

\paragraph{(T2) Cusp versus smoothness.} A Lipschitz activation with bounded
parameters gives Lipschitz trajectories and no cusp. At $D=1$ this means
$1-g(\tau)=O(\tau^2)$ (Proposition~\ref{prop:short_distance}(1)), and at
every depth a stationary, nonconstant two-point function violates two-point
RP on every interval (Theorem~\ref{thm:gaussian_rp_cusp}(2)).

At $D=1$ an
activation with jumps restores the cusp, with the slope of the oscillator
propagator ($m=1$) when $\Ebb_Q|b|=1/c_f$
(Proposition~\ref{prop:short_distance}(2)). For the square wave at every
depth and the sawtooth wave at $D=1$, with uniform phases, the two-point
function near $t=s$ is then a polynomial rather than an exponential, and
two-point RP still fails (Theorem~\ref{thm:bounded_freq_nogo}(b) and (c) and
Corollary~\ref{cor:bounded_freq_rp}).

The slopes measured in
\secref{sec:numerical} are consistent with this distinction: at the smallest
grid separation, the finite-difference slope $S_{\Delta t}$ of
Eq.~\eqref{eq:cusp_slope_setup} is $0.03$--$0.22$ for the cosine, triangle
and beat waves and $0.81$--$1.01$ for the square and sawtooth waves, against
$0.995$ for the target (Table~\ref{tab:refined_cusp}). At a fixed $\Delta t$
the slope does not decide whether a cusp is present, and two-point RP is not
tested there. For the square wave at $D=1$, $\Delta t<1/(2B_{\max})$, so that
with uniform phases Proposition~\ref{prop:short_distance}(2) gives
$S_{\Delta t}=4\,\Ebb_Q|b|$ exactly: the slope then measures the first
absolute moment discussed in \secref{sec:comparison}.

The width enters here only
at $D\ge2$. Given layer $\ell-1$, the weighted sums
$N^{-1/2}\sum_jB_\ell^{(ij)}x_{\ell-1}^{(j)}$ that enter a unit of layer
$\ell$ at times $t$ and $s$ have covariance
$\VEV{B_\ell^2}_P\,Q_{\ell-1}(t,s)$, where
$Q_{\ell-1}(t,s)=N^{-1}\sum_{j=1}^N x_{\ell-1}^{(j)}(t)x_{\ell-1}^{(j)}(s)$ is
the empirical overlap of the previous layer (the couplings have zero mean by
Eq.~\eqref{eq:zero_mean_cond}). At $\ell=2$, the standard deviation of this overlap is
$O(N^{-1/2})$, and these fluctuations, together with the non-Gaussianity of the
weighted sums for non-Gaussian couplings, can make $\GNN$ depend on $N$. The degree bound
of Theorem~\ref{thm:bounded_freq_nogo}(b) grows with $N$ for the same reason:
the later layers see all $N$ units of the first layer.

\secref{sec:comparison}
gives an example at $D=2$ that stays within the bounds (S2) for the widths
used there. Its first-layer frequencies are $\pm1/(2N)$, the couplings
$B_2^{(ij)}$ between the two layers are uniform on
$[-\sqrt N/4,\sqrt N/4]$, and the final amplitudes are bounded with
$\VEV{A_2^2}_P=\frac12$. This square-wave network has
$\GNN(t,s)=\frac12(1-\tau/N)^N$ for $\tau=|t-s|\le N$
(Eqs.~\eqref{sec43ml:fixed} and~\eqref{sec43ml:product}). This is a
polynomial of degree $N$. Its relative deviation from the propagator, about
$\tau^2/(2N)$ for $\tau^2\ll N$, decreases as $N$ grows. In \secref{sec:numerical}, where separate laws are trained for
each $N$, the dependence of the accuracy on $N$ is not uniform
(\secref{sec:result}).

\paragraph{(T3) Non-Gaussian corrections, full RP and clustering.} Without
the bounds (S2), the exact propagator and stationarity can be kept at every
$N$, as in the cosine--Cauchy example of \secref{sec:finiteN_fullrp}. What
is lost then shows up beyond the two-point function. At $D=1$ the
connected four-point function is of order $1/N$, and the equal-time excess
kurtosis obeys $\kappa_4\ge-2/N$ whenever $A_1$ is independent of
$(B_1,C_1)$ and has zero mean (Eq.~\eqref{eq:kurtosis_D1}), so that the
width bounds how far the field can be from a Gaussian one in this direction.

These corrections come with defects in the axioms. For stationary networks with the activations of
Corollary~\ref{cor:finite_network_rp} full RP fails unless the trajectories
are constant, and for the cosine
with Cauchy frequencies the frequency of each unit is shared by all times~\cite[Sec.~3.3]{Ferko:2026luj},
so cluster decomposition fails at order $1/N$
(Eq.~\eqref{eq:clustering_violation}). For this network both defects
disappear as $N\to\infty$, together with the non-Gaussianity, because the
limit is the Gaussian process with the oscillator propagator. Under (S2),
with a Lipschitz activation and laws independent of $N$, the limit has no
cusp either
(Appendix~\ref{app:proof_deep_nogo}), so by
Theorem~\ref{thm:gaussian_rp_cusp}(2) it violates two-point RP if its
covariance is stationary and not constant, and full RP is not restored.

Nonzero connected correlators mean that the field is not Gaussian, so its
probability distribution is not that of a free field with a quadratic action
(\secref{sec:nnft_review}). They do not by
themselves mean that the reconstructed quantum theory is interacting. If $x$ is the stationary
Gaussian Markov process with the oscillator propagator (the
Ornstein--Uhlenbeck process) and $\varphi$ is
strictly monotone, then $y(t)=\varphi(x(t))$ is non-Gaussian unless $\varphi$
is affine; yet the observables of $y$ at positive times are those of $x$, so
$y$ satisfies full RP (see also Ref.~\cite[Prop.~4.2]{Ferko:2025ogz}), and its Osterwalder--Schrader reconstruction gives the
same Hilbert space and the same Hamiltonian, that of the free oscillator.

\paragraph{(T4) Fit on a window versus extrapolation.} Without the bounds (S2), even an
exact fit of the two-point function on a finite window does not determine the frequency law
(Theorem~\ref{thm:uniqueness_and_moebius}(2c)). Under (S2), at $D=1$ and
for the cosine with uniform phases, $\psi_Q$ is entire, so exact values on
the window would determine $Q_{\mathrm{sym}}$ and the two-point function
everywhere. No bounded law fits exactly,
however (Theorem~\ref{thm:bounded_freq_nogo}(a)), and analytic continuation
from approximate values is unstable, so a fit of finite accuracy need
not control the two-point function uniformly over all separations. This holds at every $N$.

This is related to the accuracy reported in \secref{sec:numerical},
which refers to the window: the learned networks are evaluated at held-out
pairs of times inside it (\secref{sec:setup}). Moreover, a good fit on the
window does not fix the law. \secref{sec:comparison} gives an example for the cosine
at $D=1$. A least-squares fit of nonnegative weights to the target on the
test pairs has a mean relative error of $0.00417\%$ there, about one tenth of
the error of the learned law. Yet in the six bins of $|b|$ compared there
($0.05\le|b|\le4.47$), the total weight of this fit in a bin differs from the
probability of that bin under the exact law by up to $50\%$, whereas the
probability under the learned law agrees with it within $5\%$.

\paragraph{Origin of the obstructions and interactions.}
Not all these obstructions have the same origin. Some of them use the
independence of the units: the Gaussian limit, the $1/N$ suppression of the
connected four-point function at $D=1$, and
Theorem~\ref{thm:bounded_freq_nogo}(b) and (c), which use only the
independence of the phases. Coupling the units can change these results, for
instance by reweighting the parameter law as in
Eq.~\eqref{eq:review_interaction}. By contrast,
Theorem~\ref{thm:finite_rp_nogo}, Theorem~\ref{thm:bounded_freq_nogo}(a) and
Theorem~\ref{thm:gaussian_rp_cusp}(2) use only the regularity of the
trajectories. They therefore hold for every joint law of the parameters
(within the bounds, for the last two), including such reweighted ones.

An interacting theory requires a non-Gaussian field that still satisfies full
RP and cluster decomposition. In the cases where we can decide whether the
finite-width corrections above are of this kind, they are not. Under the
conditions of
Theorem~\ref{thm:finite_rp_nogo}, a stationary network with nonconstant trajectories violates full RP for
every joint law of its parameters, and the cosine--Cauchy network also
violates clustering at order $1/N$. Coupling the units as in
Eq.~\eqref{eq:review_interaction} can lift the $1/N$ suppression and can keep
the field non-Gaussian as $N\to\infty$ (\secref{sec:nnft_review}), but at
finite width it does not remove the obstruction of
Theorem~\ref{thm:finite_rp_nogo}. Interacting targets are beyond the scope of
this paper.

\paragraph{Relation to the numerical study.}
\secref{sec:numerical} works in the setting (S1)--(S2). There no network with a
Lipschitz activation reproduces the propagator exactly near $t=s$, whatever
its parameter laws (Theorem~\ref{thm:bounded_freq_nogo}(a)), and the same
holds for the square and sawtooth waves under the conditions of
Theorem~\ref{thm:bounded_freq_nogo}(b) and (c). Case (a) assumes neither
uniform phases nor zero means, so it applies to every learned network with a
Lipschitz activation. The numerical question is
therefore how close the learned two-point function comes on the time window.
\secref{sec:numerical} measures the accuracy on held-out pairs of times, the
slope at the smallest grid separation and the dependence on the width and
the depth, and compares the learned laws with the exact solutions of
Theorem~\ref{thm:uniqueness_and_moebius}.

Reflection positivity and the
higher-point functions are treated analytically in this section instead; its
results hold for every parameter law that satisfies their assumptions,
learned or not. Where the assumptions include a stationary covariance,
uniform phases or exact zero means, the results describe an idealized form
of the setting of \secref{sec:numerical}, in which these assumptions hold
exactly. In \secref{sec:numerical} itself, the phase laws are
initialized uniform on $[-3,3]$ and then trained, and the zero means are
imposed by a penalty, to within $10^{-3}$ in converged runs
(Eq.~\eqref{eq:mean_check_setup}).

In summary, this section has described which properties of the oscillator a
finite-width network with bounded parameters can have at the same time. For the
periodic activations, a close approximation of the two-point function on a
finite time window remains possible even where an exact reproduction is not.
The next section studies by learning how close this approximation can be made
in practice.


\section{Numerical analysis}
\label{sec:numerical}

\subsection{Setup}
\label{sec:setup}

Building upon the analytical framework presented in \secref{sec:nnft}, we introduce our numerical learning approach. In this subsection, we describe the setup to learn the two-point function. Our objective is to determine the probability distributions of the network parameters, rather than identifying the weights and biases of a single network that approximates a specific trajectory. To this end, we employ the finite-width architecture defined in Eqs.~\eqref{eq:arch_layer1}–\eqref{eq:arch_out} and utilize the factorized probability measure given in Eq.~\eqref{eq:factorized_P} throughout the analysis.

\subsubsection{Data structure}

As the target two-point function, we use the zero-temperature Euclidean propagator of the harmonic oscillator, which is given by
\begin{align}
    G(t,s) = \frac{1}{2}e^{-|t-s|},
    \label{eq:target_setup}
\end{align}
where we adopt $\hbar=m=\omega=1$ and $t,s\in[-5,5]$. We discretize the time interval uniformly into $L=1{,}000$ points:
\begin{align}
    t_a=-5+a\Delta t,\qquad
    \Delta t=\frac{10}{L-1},\qquad a=0,\ldots,L-1.
\end{align}
The dataset comprises $L^2=1{,}000{,}000$ ordered pairs $(t_a,t_b)$ along with their corresponding values $G(t_a,t_b)$. Note that the target values span more than four orders of magnitude (i.e., $G(t,t)=0.5$ and $G(-5,5)\simeq 2.27\times10^{-5}$).

\medskip

We denote the set of all ordered lattice pairs by $\mathcal{S}_{\mathrm{grid}} = \{(t_a,t_b)\mid a,b=0,\ldots,L-1\}$.
Using a fixed random seed \texttt{20261201}, we partition this set into three mutually disjoint subsets:
\begin{align}
    \mathcal{S}_{\mathrm{grid}}
    =
    \mathcal{S}_{\mathrm{train}}
    \sqcup
    \mathcal{S}_{\mathrm{val}}
    \sqcup
    \mathcal{S}_{\mathrm{test}}.
    \label{eq:data_partition_setup}
\end{align}
Here, $\mathcal{S}_{\mathrm{train}}$ denotes the candidate training pool, $\mathcal{S}_{\mathrm{val}}$ the validation set, and $\mathcal{S}_{\mathrm{test}}$ the test set, with
\begin{align}
    |\mathcal{S}_{\mathrm{train}}|=720{,}000,\qquad
    |\mathcal{S}_{\mathrm{val}}|=80{,}000,\qquad
    |\mathcal{S}_{\mathrm{test}}|=200{,}000,
\end{align}
where $|\mathcal{S}|$ represents the number of elements.
The partition is shared across all experimental conditions.
To reduce computational cost, we denote the fixed subset used for parameter optimization by $\mathcal{S}'_{\mathrm{train}}\subseteq\mathcal{S}_{\mathrm{train}}$.
$\mathcal{S}'_{\mathrm{train}}$ is constructed by selecting every third entry from the randomly ordered candidate training pool, while also retaining all pairs in the pool for which at least one of the two time coordinates lies among the first or last three points of the time grid. This approach promotes that accuracy is maintained near the boundaries of the data intervals.
After all, $|\mathcal{S}'_{\mathrm{train}}|=245{,}731$.
Similarly, we introduce a fixed subset $\mathcal{S}'_{\mathrm{test}}\subseteq \mathcal{S}_{\mathrm{test}}$, consisting of every second entry from the randomly ordered test set, such that $|\mathcal{S}'_{\mathrm{test}}|=100{,}000$.
This subset is used exclusively to record reference test errors during training. 
The test accuracy measures the model's ability to reproduce the target two-point function at held-out coordinate pairs within the same time grid, rather than its capacity to extrapolate beyond the specified time interval.

\medskip

During training, we apply early stopping and select the model for final evaluation based on the validation loss defined in Eq.~\eqref{eq:validation_loss_setup} and the following positivity condition:
\begin{align}
    \min_{a,b}
    \GNN(t_a,t_b)\geq\delta,
    \label{eq:pointwise_positivity_setup}
\end{align}
where we adopt $\delta=10^{-6}$. This pointwise positivity condition is imposed to ensure the numerical evaluation of the logarithm and should not be confused with reflection positivity. When selecting checkpoints, priority is given to those that satisfy the numerical positivity check. Among checkpoints with the same positivity status, the one with the lower validation loss is preferred. Detailed numerical criteria are provided in Appendix~\ref{app:detail}.

\subsubsection{Activation functions and loss function}

\begin{figure}[thb]
    \centering
    \includegraphics[width=0.84\linewidth]{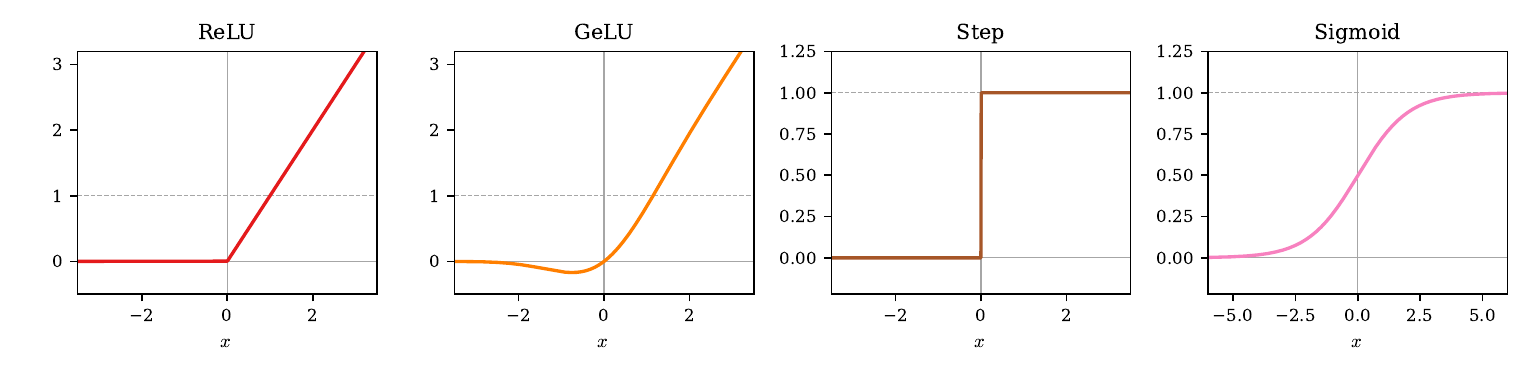}\\[4pt]
    {\small (a) Standard activation functions}\\[8pt]
    \includegraphics[width=0.98\linewidth]{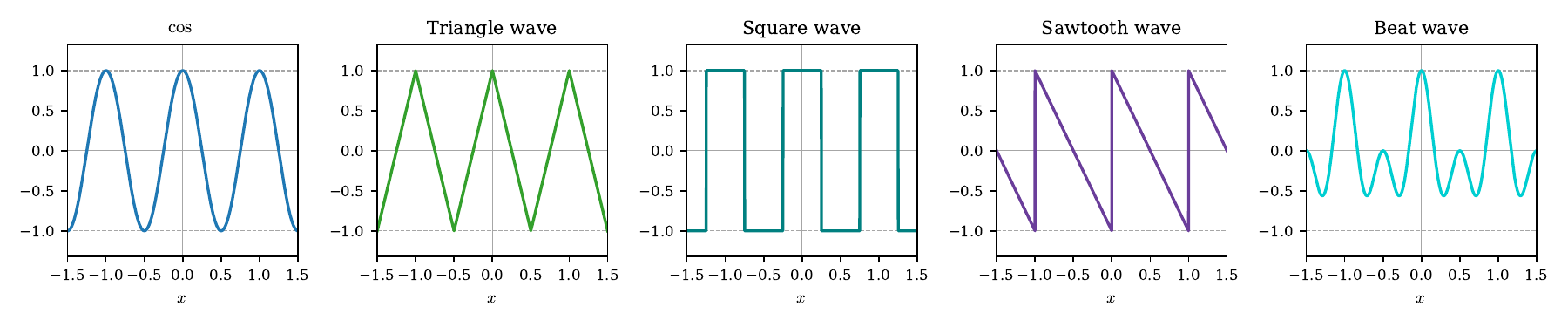}\\[4pt]
    {\small (b) Periodic activation functions (fundamental period $1$)}\\[8pt]
    \includegraphics[width=0.66\linewidth]{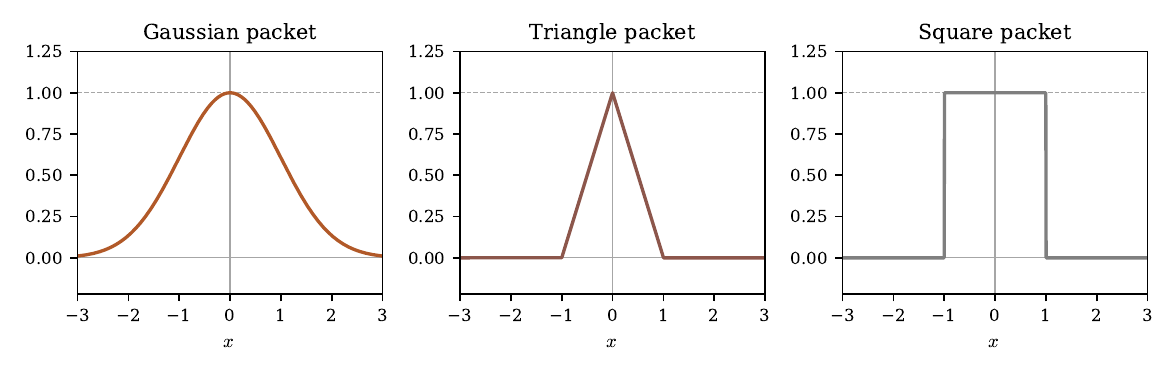}\\[4pt]
    {\small (c) Localized wave-packet activation functions}
    \caption{Profiles of the 12 activation functions listed in Table~\ref{tab:activations}. Dashed horizontal lines indicate $\pm 1$.}
    \label{fig:activations}
\end{figure}

To investigate the dependence on the NNFT architecture, we consider widths $N\in\{32,64,128\}$ and depths $D\in\{1,3,5\}$. We classify the 12 activation functions into three groups: \textit{Standard activation functions} (ReLU, GeLU, the step function, and the sigmoid function), \textit{Periodic activation functions} (cosine, triangle, square, sawtooth, and beat waves), and \textit{Localized activation functions} (Gaussian, triangle, and square wave packets). Their definitions and profiles are presented in Table~\ref{tab:activations} and \figref{fig:activations}, respectively. By comparing these groups, we examine how periodicity, localization, and discontinuities in the activation functions affect the learning of the two-point function. The full benchmark consists of $12\times3\times3=108$ combinations of $(f,D,N)$.

\begin{table}[thb]
    \centering
    \caption{Definitions and ranges of activation functions.}
    \label{tab:activations}
    \vspace{4pt}
    \footnotesize
    \renewcommand{\arraystretch}{1.32}
    \resizebox{\textwidth}{!}{%
    \begin{tabular}{ll l l l}
        \toprule
        Category & Activation $f$ & Definition & Range \\
        \midrule
        Standard
        & $\mathrm{ReLU}$ & $\max(0, x)$ & $[0, \infty)$ \\
        & $\mathrm{GeLU}$ & $\tfrac{1}{2}x\bigl[1 + \mathrm{erf}(x/\sqrt{2})\bigr]$ & $[-0.170, \infty)$ \\
        & $\mathrm{Step}$ & $\Theta(x) = 1\ (x \ge 0),\ 0\ (x < 0)$ & $\{0, 1\}$ \\
        & $\mathrm{Sigmoid}$ & $(1 + e^{-x})^{-1}$ & $(0, 1)$ \\
        \midrule
        Periodic
        & $\cos$ & $\cos(2\pi x)$ & $[-1, 1]$ & \\
        & Triangle wave & $1 - 4|u(x)|$ & $[-1, 1]$ \\
        & Square wave & $+1\ (|u|<\tfrac{1}{4}),\ -1\ (\tfrac{1}{4}\le |u|\le \tfrac{1}{2})$ & $\{-1, 1\}$ \\
        & Sawtooth wave & $1 - 2u\ (u \ge 0),\ -1 - 2u\ (u < 0)$ & $(-1, 1]$ \\
        & Beat wave & $\cos(\pi x)\cos(3\pi x)$ & $[-\tfrac{9}{16}, 1]$ \\
        \midrule
        Wave packet
        & Gauss packet & $e^{-x^2/2}$ & $(0, 1]$ \\
        & Triangle packet & $\max(0, 1 - |x|)$ & $[0, 1]$ \\
        & Square packet & $1\ (|x|\le 1),\ 0\ (|x|>1)$ & $\{0, 1\}$ \\
        \bottomrule
    \end{tabular}%
    }
\end{table}

\medskip

For each $Y\in\{A_\ell,B_\ell,C_\ell\}$ ($\ell=1,\ldots,D$), we introduce an independent one-hidden-layer multilayer perceptron (MLP) with ReLU activation, which maps a uniform random variable $u\sim\mathcal{U}(-1,1)$ to $Y$:
\begin{align}
    Y(u)=b_2+\sum_{m=1}^{H} w_{2m}\,\mathrm{ReLU}(w_{1m}u+b_{1m}),
    \label{eq:dist_generator_setup}
\end{align}
with $H=1{,}280$. Note that the MLPs representing the parameter distributions are distinct from the NNFT network representing the field $x(t)$. The ReLU activation in $Y(u)$ is used regardless of the choice of $f$ in the field network. In practice, we partition the support of each distribution into $H$ fixed intervals and take the logits $\{\vartheta_m\}_{m=1}^{H}$ associated with the interval probability masses, as the trainable parameters. The probability masses are obtained via the softmax transformation, from which the MLP weights and biases in Eq.~\eqref{eq:dist_generator_setup} are determined through the inverse cumulative distribution function (CDF) representation (see Appendix~\ref{app:detail}). Thus, we optimize the logits rather than the MLP weights and biases directly. For optimization, we employ Adam~\cite{Kingma:2014adam}, the ReduceLROnPlateau learning-rate scheduler, and the limited-memory BFGS (L-BFGS) method, all implemented in PyTorch. After training with Adam, the model parameters are further refined using the L-BFGS method.

\medskip

The loss function to be minimized with respect to the trainable logits is defined as follows:
\begin{align}
    \mathcal{L}_{\mathrm{opt}}
    &=
    \mathcal{L}_{\mathrm{data}}
    (\mathcal{S}'_{\mathrm{train}})
    +\Lmean
    +\mathcal{L}_{\mathrm{smooth}}
    +\mathcal{L}_{\mathrm{pos}}.
    \label{eq:L_opt_setup}
\end{align}
The definitions of each term are provided below.
\begin{enumerate}
    \item 
    $\mathcal{L}_{\mathrm{data}}$ is the main fitting term, which is defined as follows:
    \begin{align}
        \mathcal{L}_{\mathrm{data}}(\mathcal{S})
        =
        \begin{cases}
            \mathcal{L}(\mathcal{S})
            & (\text{Adam stage}),\\
            \widetilde{\mathcal{L}}(\mathcal{S})
            & (\text{L-BFGS stage}).
        \end{cases}
    \end{align}
    Since the target two-point function varies over several orders of magnitude, we employ a relative loss in logarithmic space.
    In other words, for a given data set $\mathcal{S}$, we define the data-fitting loss as
    \begin{align}
        \mathcal{L}(\mathcal{S}) &=
        \frac{1}{|\mathcal{S}|}\sum_{(t,s)\in\mathcal{S}}
        \left|r_\delta(t,s)\right|,
        \label{eq:log_rel_loss}
    \end{align}
    where
    \begin{align}
    r_\delta(t,s) =
    \frac{ \ell_\delta(\GNN(t,s)) - \log G(t,s) }{\log G(t,s)},\qquad \ell_\delta(z) =
        \begin{cases}
            \log z & (z\geq\delta),\\
            \log\delta+u & (z<\delta),
        \end{cases}
    \label{eq:r_delta}
    \end{align}
    with $u=(z-\delta)/\delta$ and $\delta=10^{-6}$.
    During the Adam stage, the data-fitting term in Eq.~\eqref{eq:L_opt_setup} is simply this relative logarithmic loss.
    The continuously differentiable extension $\ell_\delta$ allows gradient-based optimization even when the estimated two-point function becomes non-positive during training.
    It coincides with the ordinary logarithm for $\GNN(t,s)\geq\delta$.

    \medskip

    On the other hand, during the L-BFGS stage, we replace the absolute-value function by the smooth approximation:
    \begin{align}
        \widetilde{\mathcal{L}}(\mathcal{S})
        &=
        \frac{1}{|\mathcal{S}|}
        \sum_{(t,s)\in\mathcal{S}}
        \left[ \sqrt{\{\widetilde{r}_\delta(t,s)\}^2+\varepsilon^2}-\varepsilon \right],\\
        \widetilde{r}_\delta(t,s) &=
        \frac{ \widetilde{\ell}_\delta(\GNN(t,s)) - \log G(t,s) }{\log G(t,s)}.
        \label{eq:L_smooth_data_setup}
    \end{align}
    with $\varepsilon=10^{-6}$ for $D=1$ and $\varepsilon=2\times10^{-6}$ for $D=3,5$.
    For $D=3,5$, we retain $\widetilde{\ell}_\delta=\ell_\delta$, whereas for $D=1$ we employ the smoother logarithmic extension
    \begin{align}
        \widetilde{\ell}_\delta(z)
        &=
        \begin{cases}
            \log z & (z\geq\delta),\\
            \displaystyle
            \log\delta+u-\frac{u^2}{2(1-u)}
            & (z<\delta),
        \end{cases}
    \end{align}

    \item 
    $\Lmean$ is a constraint term on the learned parameter distributions.
    To enforce the zero-mean conditions in Eq.~\eqref{eq:zero_mean_cond}, we introduce quadratic penalties:
    \begin{align}
        \Lmean =
        \lambda_{A_D}\bigl(\VEV{A_D}_P\bigr)^2
        +\sum_{\ell=2}^{D}
        \lambda_{B_\ell}\bigl(\VEV{B_\ell}_P\bigr)^2,
        \label{eq:L_mean_def}
    \end{align}
    with $\lambda_{A_D}=\lambda_{B_\ell}=100$.
    
    \item 
    $\mathcal{L}_{\mathrm{smooth}}$ is a suppression term designed to reduce rapid oscillations in the learned probability densities. For each parameter variable $Y\in\{A_\ell,B_\ell,C_\ell\}$, we partition its prescribed support into $H$ intervals with fixed boundaries $y_0<y_1<\cdots<y_H$. The $m$-th interval is defined as $(y_{m-1},y_m)$, and its width is given by $\Delta y_m=y_m-y_{m-1}$. Let $\vartheta_m\in\mathbb{R}$ denote the trainable logit associated with the probability mass of the $m$-th interval.
    The probability mass $p_m$ is parameterized by the softmax transformation
    \begin{align}
        p_m=
        \frac{\exp(\vartheta_m)}
        {\sum_{j=1}^{H}\exp(\vartheta_j)}.
    \end{align}
    We assume a constant probability density within each interval, as described in Appendix~\ref{app:detail}.
    Introducing the unnormalized logarithmic density $\eta_m=\vartheta_m-\log\Delta y_m$, we define the smoothness functional by
    \begin{align}
        \mathcal{J}(Y)
        &=
        \frac{1}{H-2}
        \sum_{m=2}^{H-1}
        \left(
            \eta_{m+1}-2\eta_m+\eta_{m-1}
        \right)^2.
        \label{eq:density_roughness_setup}
    \end{align}
    $\mathcal{J}(Y)$ quantifies the roughness of the logarithmic probability density by computing discrete second differences with respect to the interval index. Unlike a regularization term that penalizes deviations from an initial distribution, it depends solely on the current probability density and does not favor any specific reference distribution.

    \medskip

    The smoothness contribution to the optimization objective is a weighted sum of the individual smoothness functionals:
    \begin{align}
        \mathcal{L}_{\mathrm{smooth}}
        =
        \sum_{\ell=1}^{D}
        \sum_{Y\in\{A_\ell,B_\ell,C_\ell\}}
        \lambda_Y^{\mathrm{smooth}}\mathcal{J}(Y).
        \label{eq:L_smooth_general}
    \end{align}
    In the present numerical experiments, the nonzero regularization coefficients are chosen such that
    \begin{align}
        \mathcal{L}_{\mathrm{smooth}}
        =
        \begin{cases}
            5\times10^{-9}\mathcal{J}(B_1)
            +5\times10^{-6}\mathcal{J}(C_1)
            & (D=1,\ \text{Adam}),\\
            5\times10^{-9}\mathcal{J}(B_1)
            & (D=1,\ \text{L-BFGS}),\\
            3\times10^{-6}\mathcal{J}(B_1)
            & (D=3,5).
        \end{cases}
        \label{eq:L_smooth_setup}
    \end{align}
    For $D=1$, the penalty on the density of $C_1$ is omitted in the L-BFGS stage.
    For $D=3,5$, the same smoothness penalty is employed in both the Adam and L-BFGS stages.
    
    \item 
    $\mathcal{L}_{\mathrm{pos}}$ is a term that incorporates the positivity of the two-point function into the learning process.
    The positivity penalty is defined by
    \begin{align}
        \mathcal{L}_{\mathrm{pos}}
        =
        \frac{1}{|\mathcal{S}|}
        \sum_{(t,s)\in\mathcal{S}}
        \phi_{\mathrm{pos}}(\GNN(t,s)),
        \label{eq:L_pos_setup}
    \end{align}
    where
    \begin{align}
        \phi_{\mathrm{pos}}(z)
        =
        \begin{cases}
            5\times10^{-8} \cdot \{\max(1.1-z\times10^{6},0)\}^2
            & (D=1,\ \text{Adam}),\\
            0
            & (D=1,\ \text{L-BFGS}),\\
            \max(1.2-z\times10^{5},0)
            & (D=3,5).
        \end{cases}
    \end{align}
    Therefore, $\mathcal{L}_{\mathrm{pos}}$ acts as a soft constraint on the estimated two-point function and provides an additional incentive for the optimization to remain within the domain of the ordinary logarithm.
\end{enumerate}

\medskip

For both the Adam and L-BFGS stages, we define the validation loss used for early stopping and checkpoint selection as
\begin{align}
    \Lval \equiv \mathcal{L}(\mathcal{S}_{\mathrm{val}})
    =
    \frac{1}{|\mathcal{S}_{\mathrm{val}}|}
    \sum_{(t,s)\in\mathcal{S}_{\mathrm{val}}}
    |r_\delta(t,s)|,
    \label{eq:validation_loss_setup}
\end{align}
where $\mathcal{L}$ and $r_\delta$ are defined in Eqs.~\eqref{eq:log_rel_loss} and \eqref{eq:r_delta}, respectively. Unlike the optimization objective in Eq.~\eqref{eq:L_opt_setup}, the validation loss contains neither the auxiliary penalty terms nor the smooth approximation employed during the L-BFGS stage. It is evaluated on the entire validation set $\mathcal{S}_{\mathrm{val}}$ throughout training.




\subsubsection{Other procedures}

This section presents an excerpt from the calculation procedure; further details are provided in Appendix \ref{app:detail}. The two-point function represents an ensemble average over the network parameters. Evaluating it solely by sampling individual networks is computationally expensive, especially at large values of $\tau=|t-s|$, where the target two-point function becomes small: the relative error of an average over $M$ sampled networks grows like $e^{\tau}/\sqrt M$ (see \secref{sec:nnft_halverson}). Therefore, we employ different numerical integration schemes for $D=1$ and $D=3,5$. In particular, for $D=3,5$, the scheme is motivated by the Markov chain described in Theorem~\ref{thm:deep_unified}(2) (see Appendix~\ref{app:detail}). In each scheme, the activation function is incorporated through evaluations of $f$ itself, without any activation-dependent choice of estimator, initialization, or optimization schedule. The finite-width field network and the parameter distributions remain as defined in \secref{sec:nnft}. For the final accuracy assessment, we independently re-evaluate the two-point function at a higher numerical resolution without further parameter optimization. For $D=3,5$, we also perform independent calibrations to assess the sensitivity to numerical calibration.

\medskip

Early stopping is governed by the improvement status of the validation loss $\Lval$, considering the numerical positivity of the checkpoints. However, the threshold on $m_{\max}$ defined below is not used as a criterion for early stopping or checkpoint selection. After training and restoring the selected checkpoint, we classify a run as practically converged if and only if all of the following conditions are satisfied:
\begin{enumerate}
    \item The learning procedure terminates via early stopping.
    \item The recorded validation loss history is finite and passes the tail-stability check described below.
    \item All model parameters of the restored checkpoint are finite.
    \item Both the reconstructed and independently re-evaluated two-point functions satisfy the numerical positivity condition in Eq.~\eqref{eq:pointwise_positivity_setup} at all $L^2$ grid points.
    \item The maximum absolute mean of the parameter variables subject to the zero-mean conditions satisfies
    \begin{align}
        m_{\max}
        =
        \begin{cases}
            |\VEV{A_1}_P|,
            & (D=1),\\[4pt]
            \displaystyle
            \max\left\{
                |\VEV{A_D}_P|,
                \max_{2\leq\ell\leq D}
                |\VEV{B_\ell}_P|
            \right\},
            & (D=3,5)
        \end{cases}
        \leq 10^{-3}.
        \label{eq:mean_check_setup}
    \end{align}
    \item The maximum absolute discrepancy between the inverse-CDF representation and its explicit ReLU-MLP representation is less than $10^{-6}$ over the numerical test points for all $3D$ parameter generators.
\end{enumerate}

\subsection{Results}
\label{sec:result}

\subsubsection{Relative errors and early stopping}

In this section, we present the learning results obtained using the method described in \secref{sec:setup}. Although we utilize an Intel(R) Core(TM) Ultra 7 265 (2.40 GHz) processor and an NVIDIA GeForce RTX 5080 (16GB) GPU, the overall computations can be performed on less powerful hardware. To compare the learning outcomes, we calculate the mean and maximum relative errors in the original two-point function: 
\begin{align}
    R(\mathcal{S}) =
    \frac{100}{|\mathcal{S}|}\sum_{(t,s)\in\mathcal{S}}
    \left|\frac{\GNN(t,s)}{G(t,s)}-1\right|,\qquad
    R_{\max} =100\max_{a,b}
    \left|\frac{\GNN(t_a,t_b)}{G(t_a,t_b)}-1\right|.
    \label{eq:relative_error_setup}
\end{align}
Both quantities are expressed as percentages. While $R(\mathcal{S})$ measures the typical relative deviation from the target two-point function, $R_{\max}$ quantifies the largest relative deviation across all lattice pairs. We use $R_{\mathrm{test}}=R(\mathcal{S}_{\mathrm{test}})$, obtained by independently re-evaluating the validation-selected model, as the primary accuracy metric in the comparisons below.

\medskip

\begin{figure}[H]
    \centering
    \includegraphics[width=0.95\linewidth]
        {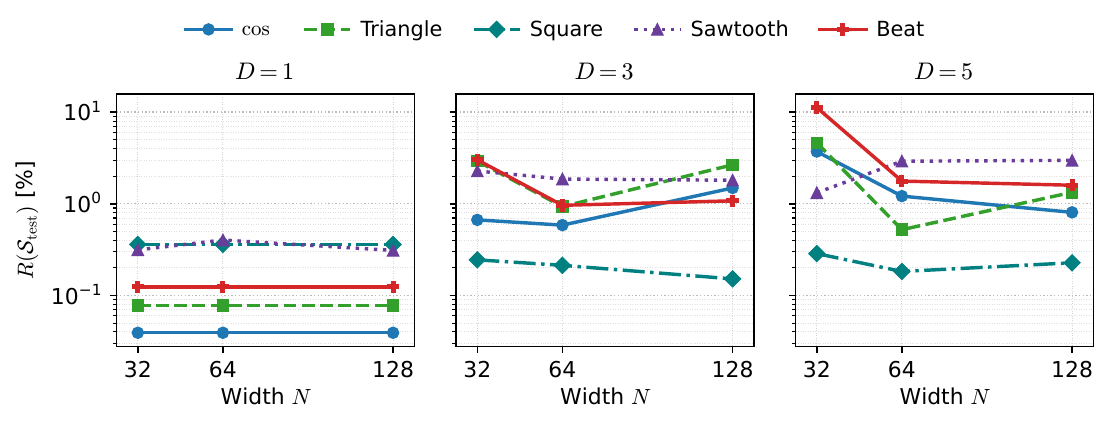}
    \caption{Mean relative errors $R(\mathcal{S}_{\mathrm{test}})$ [\%] as functions of the network width $N$ for the five periodic activation functions at depths $D=1,3,5$. The three panels share the same logarithmic vertical scale.}
    \label{fig:R_vs_N}
\end{figure}

\begin{figure}[H]
    \centering
    \includegraphics[width=0.95\linewidth]
        {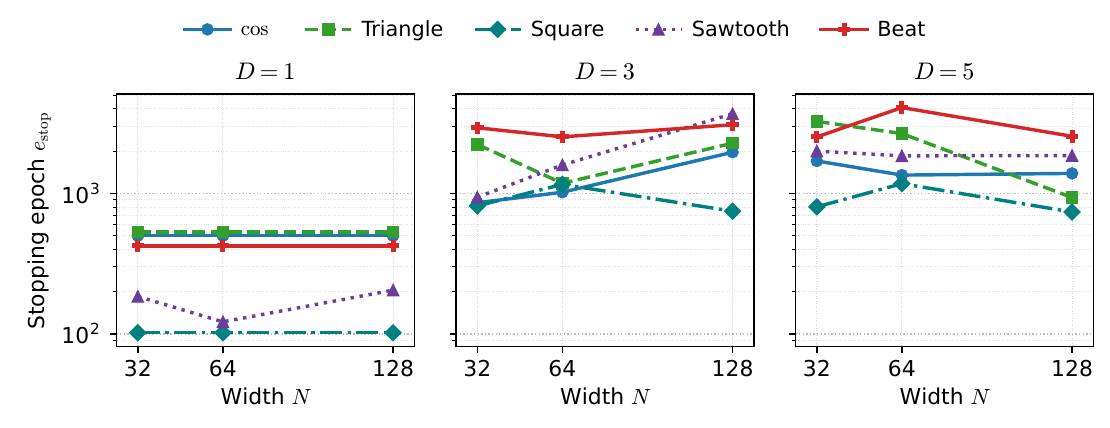}
    \caption{Early stopping epochs $e_{\mathrm{stop}}$ as functions of the network width $N$ for the five periodic activation functions at depths $D=1,3,5$. The three panels share the same logarithmic vertical scale.}
    \label{fig:epoch_vs_N}
\end{figure}

\figref{fig:R_vs_N} shows the width dependence of $R_{\mathrm{test}}=R(\mathcal{S}_{\mathrm{test}})$ at depths $D=1,3,5$ for the five periodic activation functions. In addition, \figref{fig:epoch_vs_N} summarizes the stopping epochs for each of the 45 runs involving periodic activation functions. All runs terminated via early stopping, without imposing a fixed upper limit on the total number of epochs.

\medskip

\begin{figure}[H]
    \centering
    \begin{minipage}{\linewidth}
        \centering
        \includegraphics[width=0.95\linewidth]
            {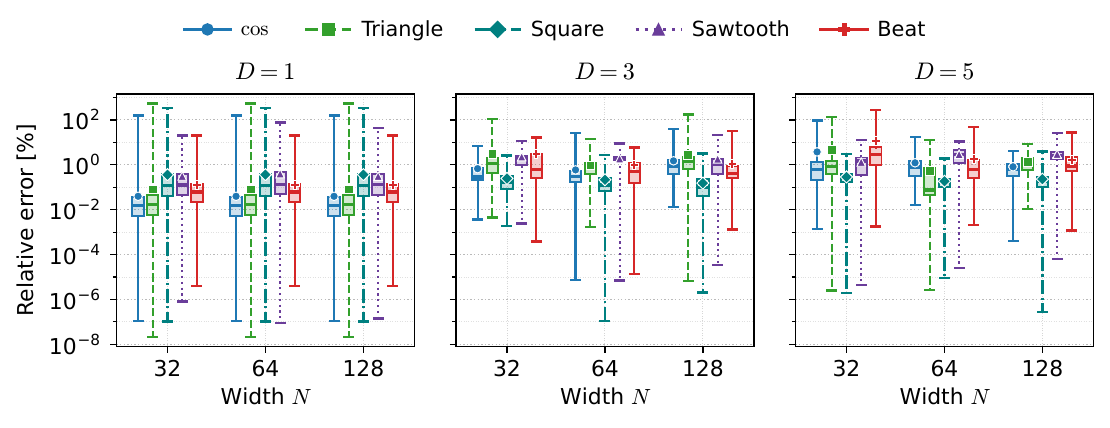}
    \end{minipage}
    \\[4pt]
    \begin{minipage}{\linewidth}
        \centering
        \includegraphics[width=0.95\linewidth]
            {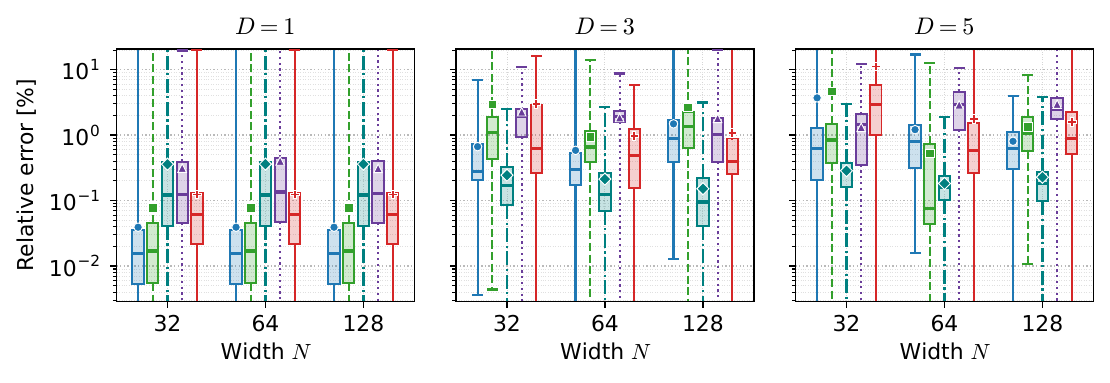}
    \end{minipage}
    \caption{
        Pointwise relative errors, expressed as $100\cdot|\GNN(t,s)/G(t,s)-1|$ [\%], are shown on the test set $\mathcal{S}_{\mathrm{test}}$ as functions of the network width $N$ for the five periodic activation functions at depths $D=1,3,5$. Each box plot displays the interquartile range with a median line; the marker indicates the mean error $R(\mathcal{S}_{\mathrm{test}})$, and the whiskers extend to the minimum and maximum values over $\mathcal{S}_{\mathrm{test}}$. The upper panels present the full vertical range, while the lower panels provide an enlarged view around the interquartile ranges. 
    }
    \label{fig:R_boxplot_vs_N}
\end{figure}

\figref{fig:R_boxplot_vs_N} complements the mean errors shown in \figref{fig:R_vs_N} by illustrating the distribution of pointwise relative errors on the test set. At $D=1$, the upper whiskers extend well beyond the interquartile range, indicating that small errors for typical test pairs can coexist with large errors for specific pairs. For the multi-layer networks, the square wave generally concentrates the pointwise errors at comparatively small values, consistent with its lower mean relative errors.

\medskip

The independently re-evaluated mean relative errors on the test set are summarized in Table~\ref{tab:refined_accuracy}, and this table highlights the contrast between periodic and nonperiodic activations. At $D=1$, standard activation functions yield mean relative errors of approximately 257\% to 353\%, whereas localized wave packets achieve errors ranging from 3.82\% to 35.2\%. Both groups perform worse than the periodic activations at the same widths. For the ReLU, step, and sigmoid functions, which are monotone, Theorem~\ref{thm:mono_nogo} shows that no parameter law with $\VEV{A_1}_P=0$ can reduce the largest relative error on the window below 97.3\%, regardless of width; at $D=1$, these activations cannot reproduce the target, regardless of training. For $D=3,5$, their reported errors are on the order of $10^4\%$ or higher, with the smallest value being $7.46\times10^3\%$ for the square packet. In light of this, the following discussion will focus on periodic functions.

\begin{table}[H]
    \centering
    \caption{Mean relative errors $R_{\mathrm{test}}$ [\%] obtained from an independent re-evaluation of the validation-selected NNFT models. Bold entries indicate the smallest reported error for a given $(D,N)$ among the evaluated activation functions.}
    \label{tab:refined_accuracy}
    \small
    \setlength{\tabcolsep}{4pt}
    \resizebox{\textwidth}{!}{%
    \begin{tabular}{l rrr rrr rrr}
        \toprule
        & \multicolumn{3}{c}{$D=1$} & \multicolumn{3}{c}{$D=3$} & \multicolumn{3}{c}{$D=5$} \\
        \cmidrule(lr){2-4}\cmidrule(lr){5-7}\cmidrule(lr){8-10}
        Activation & $N=32$ & $64$ & $128$ & $32$ & $64$ & $128$ & $32$ & $64$ & $128$ \\
        \midrule
        $\mathrm{ReLU}$ & 353 & 353 & 353 & $1.24\times 10^{4}$ & $2.10\times 10^{4}$ & $1.48\times 10^{5}$ & $1.20\times 10^{4}$ & $1.29\times 10^{4}$ & $1.46\times 10^{4}$ \\
        $\mathrm{GeLU}$ & 257 & 257 & 258 & $1.29\times 10^{4}$ & $1.47\times 10^{5}$ & $8.36\times 10^{4}$ & $1.29\times 10^{4}$ & $1.24\times 10^{4}$ & $1.26\times 10^{4}$ \\
        $\mathrm{Step}$ & 265 & 265 & 265 & $4.06\times 10^{4}$ & $1.12\times 10^{4}$ & $1.34\times 10^{4}$ & $1.36\times 10^{4}$ & $1.29\times 10^{4}$ & $1.29\times 10^{4}$ \\
        $\mathrm{Sigmoid}$ & 287 & 287 & 287 & $1.29\times 10^{4}$ & $1.29\times 10^{4}$ & $1.31\times 10^{4}$ & $1.29\times 10^{4}$ & $1.29\times 10^{4}$ & $1.29\times 10^{4}$ \\
        \midrule
        $\cos$ & \textbf{0.0392} & \textbf{0.0392} & \textbf{0.0392} & 0.668 & 0.585 & 1.49 & 3.72 & 1.21 & 0.807 \\
        Triangle wave & 0.0775 & 0.0775 & 0.0775 & 2.93 & 0.933 & 2.66 & 4.63 & 0.522 & 1.34 \\
        Square wave & 0.361 & 0.361 & 0.361 & \textbf{0.245} & \textbf{0.213} & \textbf{0.152} & \textbf{0.286} & \textbf{0.183} & \textbf{0.227} \\
        Sawtooth wave & 0.314 & 0.403 & 0.310 & 2.28 & 1.86 & 1.81 & 1.32 & 2.92 & 2.98 \\
        Beat wave & 0.124 & 0.124 & 0.124 & 3.02 & 0.963 & 1.08 & 11.2 & 1.77 & 1.59 \\
        \midrule
        Gaussian packet & 35.2 & 35.2 & 35.2 & $1.07\times 10^{4}$ & $1.38\times 10^{4}$ & $1.40\times 10^{4}$ & $1.29\times 10^{4}$ & $1.29\times 10^{4}$ & $1.29\times 10^{4}$ \\
        Triangle packet & 3.82 & 3.82 & 3.82 & $1.17\times 10^{4}$ & $1.18\times 10^{4}$ & $1.24\times 10^{4}$ & $1.27\times 10^{4}$ & $1.22\times 10^{4}$ & $1.24\times 10^{4}$ \\
        Square packet & 10.1 & 10.1 & 10.2 & $7.46\times 10^{3}$ & $1.18\times 10^{4}$ & $2.09\times 10^{4}$ & $1.34\times 10^{4}$ & $1.78\times 10^{4}$ & $1.43\times 10^{4}$ \\
        \bottomrule
    \end{tabular}%
    }
\end{table}

\begin{table}[H]
    \centering
    \caption{Maximum relative errors $R_{\max}$ [\%] obtained through independent re-evaluation of the validation-selected NNFT models using periodic activation functions. Bold entries indicate the smallest reported error for a given $(D,N)$ among the evaluated periodic activations.}
    \label{tab:refined_accuracy_max}
    \small
    \setlength{\tabcolsep}{4pt}
    \resizebox{0.8\textwidth}{!}{%
    \begin{tabular}{l rrr rrr rrr}
        \toprule
        & \multicolumn{3}{c}{$D=1$}
        & \multicolumn{3}{c}{$D=3$}
        & \multicolumn{3}{c}{$D=5$} \\
        \cmidrule(lr){2-4}
        \cmidrule(lr){5-7}
        \cmidrule(lr){8-10}
        Activation
        & $N=32$ & $64$ & $128$
        & $32$ & $64$ & $128$
        & $32$ & $64$ & $128$ \\
        \midrule
        $\cos$
        & 205 & 205 & 205
        & 6.94 & 25.7 & 38.3
        & 94.2 & 17.2 & 3.97 \\
        Triangle wave
        & 667 & 667 & 667
        & 106 & 14.3 & 170
        & 136 & 12.7 & 8.63 \\
        Square wave
        & 414 & 414 & 414
        & \textbf{2.57} & \textbf{2.71} & \textbf{3.17}
        & \textbf{3.03} & \textbf{1.96} & \textbf{3.87} \\
        Sawtooth wave
        & 34.3 & 90.5 & 62.7
        & 11.5 & 8.73 & 20.5
        & 12.3 & 10.8 & 25.6 \\
        Beat wave
        & \textbf{26.8} & \textbf{26.8} & \textbf{26.8}
        & 16.3 & 5.81 & 31.3
        & 270 & 48.6 & 26.9 \\
        \bottomrule
    \end{tabular}%
    }
\end{table}

\subsubsection{Single layer vs. multi layer}

We begin with the results for $D=1$ presented in Table~\ref{tab:refined_accuracy}. Among the periodic activation functions, the cosine wave achieves the smallest test relative error of $0.0392\%$. The triangle wave and the beat wave yield errors of $0.0775\%$ and $0.1240\%$, respectively. These accuracies are within $\mathcal{O}(1)$ times that of the cosine wave, indicating that they achieve a qualitatively comparable level of accuracy. Thus, the cosine is not the only activation function for which learning a sufficiently accurate two-point function is possible. This result aligns with the discussion of alternative periodic representations in Theorem~\ref{thm:uniqueness_and_moebius}(2a).

\medskip

Regarding the dependence on network width, the results for the cosine, triangle, square, and beat waves are identical at the displayed precision for all three values of $N$. This behavior can be understood from Eq.~\eqref{eq:2pt_D1_exact}: under the zero-mean condition, the ensemble two-point function is independent of the number of neurons. For the sawtooth wave, we observe slightly different relative errors, ranging from $0.3103\%$ to $0.4027\%$. Since the analytical expression of the ensemble average is width-independent at zero mean, these differences do not indicate a physical dependence on $N$; rather, they may reflect numerical optimization and checkpoint selection. Note also that the absence of width dependence in the single-layer two-point function does not imply its absence in higher-point functions, as shown in Eq.~\eqref{eq:4pt_connected_D1}.

\medskip

We next discuss the results for $D=3$ and $D=5$. We observe a different trend compared to the single-layer NNFT. Among the periodic activations, the square wave yields the smallest independent mean relative error across all six multi-layer combinations of $(D,N)$. The errors range from 0.1517\% to 0.2448\% for $D=3$, and from 0.1827\% to 0.2864\% for $D=5$. In contrast, the cosine activation produces errors ranging from 0.5854\% to 1.4890\% for $D=3$ and from 0.8070\% to 3.7158\% for $D=5$. Therefore, a discontinuous periodic activation can be advantageous in the multi-layer NNFT, even though it is less accurate than the cosine in the single-layer case. These points will be discussed in greater detail in \secref{sec:comparison}.

\medskip

Regarding the dependence on $N$, the square-wave error decreases as the width increases at $D=3$, whereas at $D=5$ its minimum value occurs at $N=64$. For the other activation functions, the dependence on $N$ is also non-uniform. For example, the beat wave at $D=5$ and $N=32$ exhibits a relatively large error of 11.23\%, which decreases to 1.77\% and 1.59\% at $N=64$ and $N=128$, respectively. Stability with respect to $N$ in multilayer network learning remains a topic for future research, requiring testing and evaluation over a broader range of $N$ values.

\medskip

The maximum relative errors presented in Table~\ref{tab:refined_accuracy_max} offer a complementary comparison. At $D=1$, the cosine activation achieves the smallest mean test error but exhibits a maximum relative error of $R_{\max} = 205\%$ across all three widths, whereas the beat wave activation yields the smallest maximum error of $26.8\%$. Thus, the ranking based on mean error does not necessarily coincide with that based on maximum error. For $D=3,5$, the square wave activation attains the smallest $R_{\max}$ among the periodic activations for each of the six $(D,N)$ combinations, with values ranging from $1.96\%$ to $3.87\%$. In these numerical evaluations, its advantage in mean error also extends to the smallest maximum relative deviation on the grid.
\footnote{Although Gaussianity, reflection positivity, and cluster decomposition may fail at finite width (see \secref{sec:nnft_finiteN}), these limitations do not necessarily compromise the accuracy of the learned two-point function on the prescribed time grid.}

\medskip

The stopping epochs shown in \figref{fig:epoch_vs_N} also depend on the activation function and network depth. For $D=1$, the square-wave runs stop at approximately 100 epochs, whereas the cosine, triangle, and beat waves require several hundred epochs. The multi-layer runs generally stop later, exhibiting no consistent monotonic trend as $N$ increases. In most multi-layer comparisons, the square wave terminates after relatively few epochs while achieving relatively high accuracy, as reported in Tables~\ref{tab:refined_accuracy} and~\ref{tab:refined_accuracy_max}.


\subsubsection{Short-distance structure}

We have examined how accurately the learned NNFT reproduces the target two-point function on the prescribed time grid. However, a small mean relative error does not guarantee the correct behavior of the two-point function in the short-distance limit. Therefore, it is important to analyze the short-distance properties of the learned field networks independently of their overall numerical accuracy. The cusp of the target function also plays a crucial role in reflection positivity: a stationary, nonconstant covariance with two-point reflection positivity (RP) on an interval exhibits a cusp at zero separation (Theorem~\ref{thm:gaussian_rp_cusp}), which a Lipschitz activation function with bounded parameters cannot reproduce (Theorem~\ref{thm:bounded_freq_nogo}(a)). The slope defined below compares the decrease over the first grid spacing with that of the target; however, at a fixed $\Delta t$ it does not determine whether a cusp is present.

\medskip

We generate $M=65{,}536$ independent realizations of the field network using the learned parameter distributions for the periodic activation functions with $N=64$ at each depth. Using the central 301 points of the time grid, we calculate 
\begin{align}
    G_{\mathrm{MC}}(t_a,t_b)=
    \frac{1}{M}\sum_{r=1}^{M}x^{[r]}(t_a)x^{[r]}(t_b),
    \qquad
    \overline{G}_{\mathrm{MC}}(\tau_k)=
    \frac{1}{n_k}\sum_{|t_a-t_b|=\tau_k}G_{\mathrm{MC}}(t_a,t_b),
    \label{eq:direct_MC_setup}
\end{align}
where $x^{[r]}$ is generated by Eqs.~\eqref{eq:arch_layer1}–\eqref{eq:arch_out}, and $n_k$ is the number of pairs at separation $\tau_k=k\Delta t$ within the central subgrid.

\medskip

To quantify the short-distance behavior independently of the overall normalization of the two-point function, we consider its normalized decrease from zero separation to the smallest nonzero lattice separation. For the target propagator, the normalized lag dependence is
\begin{align}
    \frac{G(\tau)}{G(0)}
    =e^{-\tau}
    =1-\tau+\frac{\tau^2}{2}+O(\tau^3),
    \qquad \tau\to0^+,
\end{align}
whose right derivative at $\tau=0$ is $-1$. Motivated by this behavior, we define the finite-difference slope
\begin{align}
    S_{\Delta t}=
    \frac{\overline{G}_{\mathrm{MC}}(0)
    -\overline{G}_{\mathrm{MC}}(\Delta t)}
         {\Delta t\,\overline{G}_{\mathrm{MC}}(0)},
    \label{eq:cusp_slope_setup}
\end{align}
which estimates the negative right derivative of the normalized lag-averaged two-point function at the origin. Normalizing by $\overline{G}_{\mathrm{MC}}(0)$ allows us to distinguish deviations in the local shape of the propagator from deviations in its overall amplitude. Therefore, the quantity $S_{\Delta t}$ serves as a diagnostic tool to differentiate between cusp-like and smooth short-distance behavior at the available lattice resolution.

\medskip

For the target propagator, the corresponding finite-difference value is
\begin{align}
    S_{\Delta t}^{\mathrm{target}}
    =\frac{1-e^{-\Delta t}}{\Delta t}
    \simeq0.9950,
\end{align}
which approaches unity as $\Delta t\to0^+$. Comparing the measured values with this reference allows us to evaluate whether the learned field networks accurately reproduce the magnitude of the short-distance decay of the target propagator at the smallest resolved separation.
\footnote{It should be emphasized that this diagnostic complements the mean relative test error introduced above. While the latter measures the overall accuracy of the reconstructed two-point function on the time grid, $S_{\Delta t}$ probes a local property that, in the stationary case, is directly related to the short-distance fluctuations of the field.}

\medskip

Table~\ref{tab:refined_cusp} presents the numerical values obtained from the learned field networks. For continuous periodic waves (cosine, triangle, and beat), $S_{\Delta t}$ is significantly less than unity. Specifically, the cosine wave yields $S_{\Delta t}=0.217$, $0.027$, and $0.120$ for $D=1,3,5$, respectively. In contrast, the slopes for the square and sawtooth waves at $D=3,5$ closely approximate the target value. For example, we obtain $0.975$ and $0.980$ for the square wave, and $0.990$ and $1.011$ for the sawtooth wave at $D=3$ and $5$, respectively. These results suggest that a jump-discontinuous activation function is favorable for reproducing the linear decrease of the target propagator at the smallest lattice separations. This tendency can be qualitatively understood from the differing behavior of the increments of continuous and discontinuous activations, as discussed under (T2) in \secref{sec:finiteN_tradeoffs}: with bounded parameters, a Lipschitz activation yields no cusp at any depth (Theorem~\ref{thm:bounded_freq_nogo}(a)), whereas an activation with jumps can produce a linear decrease near $t=s$ (Proposition~\ref{prop:short_distance}(2) and Theorem~\ref{thm:bounded_freq_nogo}(b)).

\medskip

In summary, our numerical experiments described above demonstrate that gradient-based learning of independent parameter distributions can effectively approximate the oscillator two-point function using various periodic activations. In particular, the cosine activation performs favorably at $D=1$ in terms of mean test error, whereas the square wave yields both low independent test errors and a short-distance slope close to that of the target function at $D=3,5$. We will explore this point further in the next section.

\begin{table}[H]
    \centering
    \caption{Finite-difference slope $S_{\Delta t}$ defined in Eq.~\eqref{eq:cusp_slope_setup}, obtained from 65,536 directly sampled field trajectories at $N=64$. The target value on the same grid is 0.9950.}
    \label{tab:refined_cusp}
    \begin{tabular}{lrrr}
        \toprule
        Activation & $D=1$ & $D=3$ & $D=5$ \\
        \midrule
        $\cos$ & 0.217 & 0.027 & 0.120 \\
        Triangle wave & 0.198 & 0.030 & 0.130 \\
        Square wave & 0.810 & 0.975 & 0.980 \\
        Sawtooth wave & 0.862 & 0.990 & 1.011 \\
        Beat wave & 0.132 & 0.068 & 0.082 \\
        \bottomrule
    \end{tabular}
\end{table}

\subsection{On square waves}
\label{sec:comparison}

In this subsection, we discuss the learning results for the square wave, which stand out among the results of \secref{sec:result}.
In the single-layer NNFT ($D=1$), the square wave leaves a mean relative error about nine times as large as that of the cosine, for which the Cauchy frequency distribution reproduces the target exactly \cite{Halverson:2021aot}.
In the multi-layer NNFT ($D=3,5$), in contrast, the error of the square wave decreases, whereas that of every other activation increases (Table~\ref{tab:refined_accuracy}).

\medskip

We first consider $D=1$.
As references, we prepare the pairs of an activation function and a frequency density that reproduce the target two-point function in Eq.~\eqref{eq:target_setup} for all time separations, for the cosine and for the square wave; for the square wave, the density takes negative values.
We compare the learned distributions with these solutions.
We argue that the difference in the learning results is likely to come from the differences between the two densities in the first absolute moment and in the decay of the tail.

\medskip

We then turn to $D\geq2$ and show that an exact solution exists for the square wave there as well.
Comparing it with the learned multi-layer models, we discuss the improvement in terms of the richer representations available to multi-layer networks.

\subsubsection{\texorpdfstring{The exact square-wave solution for $D=1$}{The exact square-wave solution for D=1}}

Here we compare how the cosine and the square wave realize the two characteristic features of the target in Eq.~\eqref{eq:target_setup}, the cusp at coincident times and the exponential decay, and how the cutoff in Eq.~\eqref{eq:compact_support} affects each.
The single-layer solutions for periodic activations at a general mass $m>0$ are stated and proved in Theorem~\ref{thm:uniqueness_and_moebius} of Appendix~\ref{app:proof_uniqueness}; we use them here at $m=1$.

\medskip

In the learning protocol of Eq.~\eqref{eq:factorized_P}, $A_1$ is independent of $B_1$.
Then $Q_{\mathrm{sym}}$ in Eq.~\eqref{eq:Qsym_factorization} is the symmetrization of $P_{B_1}$,
\begin{align}
    Q_{\mathrm{sym}}(\mathrm{d}b) = q(b)\,\mathrm{d}b,
    \qquad
    q(b) = \frac{1}{2}\bigl[P_{B_1}(b)+P_{B_1}(-b)\bigr].
    \label{sec43:eq_q_density}
\end{align}
We further allow $q$ to take negative values.
We require only $\int_{\mathbb{R}}q(b)\,\mathrm{d}b=1$ and $\int_{\mathbb{R}}|q(b)|\,\mathrm{d}b<\infty$, i.e.\ $Q_{\mathrm{sym}}$ may be a signed measure of finite total variation.
The sum in Eq.~\eqref{eq:harmonic_sum_g} remains absolutely convergent, and the target is reproduced if
\begin{align}
    \VEV{A_1^2}_P\,R_f(0)\sum_{k=1}^{\infty}h_k\,\psi_Q(k\tau)=\frac{1}{2}e^{-\tau}
    \qquad(\tau\equiv|t-s|\ge0).
    \label{sec43:eq_condition}
\end{align}
For $q\ge0$, the left-hand side is $\GNN_{D=1}(t,s)$ in Eq.~\eqref{eq:2pt_D1_exact}; otherwise, we define $\GNN_{D=1}(t,s)$ by it.
A pair $(\VEV{A_1^2}_P,q)$ satisfying Eq.~\eqref{sec43:eq_condition} is an exact solution if $q\ge0$; such a pair corresponds to an exact parameter law in Theorem~\ref{thm:uniqueness_and_moebius}(1).
If $q$ takes negative values, we call the pair an \emph{exact solution as a signed density}.

\medskip

For the cosine $f(x)=\cos(2\pi x)$, one has $R_f(0)=\frac12$ and $h_1=1$.
Theorem~\ref{thm:uniqueness_and_moebius}(2a) at $m=1$ gives the density \cite{Halverson:2021aot}
\begin{align}
    q_{\cos}(b)=\gamma_{1/(2\pi)}(b),
    \qquad
    \gamma_\lambda(b)\equiv\frac{\lambda}{\pi(b^2+\lambda^2)},
    \label{sec43:eq_qcos}
\end{align}
where $\gamma_\lambda$ is the centered Cauchy density of scale $\lambda$, whose cosine transform is $e^{-2\pi\lambda|\tau|}$.
Together with $\VEV{A_1^2}_P=1$, it solves Eq.~\eqref{sec43:eq_condition}, and we call this pair the cosine solution.
Its normalized restriction to $|b|\le B_{\max}$ is Eq.~\eqref{eq:Halv_PB}.
The tail is $\gamma_{1/(2\pi)}(b)\simeq\frac{1}{2\pi^2}|b|^{-2}$ for $|b|\gg1$, so that the first absolute moment $\int_{\mathbb{R}}|b|\,q(b)\,\mathrm{d}b$ diverges.

\medskip

For the square wave in Table~\ref{tab:activations}, one has $R_f(0)=1$ and $h_k=\frac{8}{\pi^2k^2}$ for odd $k$, with $h_k=0$ for even $k$.
Setting $m=1$ in Eq.~\eqref{eq:moebius_square} of Theorem~\ref{thm:uniqueness_and_moebius}(2b) gives the density
\begin{align}
    q_{\mathrm{sq}}(b)=\frac{\pi^2}{8}\sum_{\text{\rm odd } n\ge1}\frac{\mu(n)}{n^2}\,\gamma_{n/(2\pi)}(b).
    \label{sec43:eq_qsq}
\end{align}
The series converges absolutely, and $q_{\mathrm{sq}}$ satisfies $\int_{\mathbb{R}}q_{\mathrm{sq}}(b)\,\mathrm{d}b=1$ and $\int_{\mathbb{R}}|q_{\mathrm{sq}}(b)|\,\mathrm{d}b<\infty$.
The amplitude is not part of the theorem; $G(t,t)=\frac12$ and $R_f(0)=1$ fix it to $\VEV{A_1^2}_P=\frac12$.
The weights $\frac{\pi^2}{8}\mu(n)/n^2$ have both signs; for example, they are negative for $n=3,5,7$.
This alone does not decide the sign of $q_{\mathrm{sq}}$.
However, for any $b_0>0$ there exists $b$ with $|b|>b_0$ and $q_{\mathrm{sq}}(b)<0$ (Proposition~\ref{sec43:prop_negative} in Appendix~\ref{sec43:app_square_tail}), as stated in Theorem~\ref{thm:uniqueness_and_moebius}(2b).
Hence $q_{\mathrm{sq}}$ is not a probability density, and by the uniqueness in Theorem~\ref{thm:uniqueness_and_moebius}(1) the square wave has no exact parameter law.
The pair of Eq.~\eqref{sec43:eq_qsq} and $\VEV{A_1^2}_P=\frac12$ is an exact solution as a signed density, and we call it the square-wave solution.

\medskip

The tail of $q_{\mathrm{sq}}$ is lighter than that of the density $\gamma_{1/(2\pi)}$ of the cosine solution.
Each term of Eq.~\eqref{sec43:eq_qsq} decays as $\gamma_{n/(2\pi)}(b)\simeq\frac{n}{2\pi^2}|b|^{-2}$, but the coefficients of $|b|^{-2}$ sum to $\frac{1}{16}\sum_{\text{\rm odd } n\ge1}\mu(n)/n=0$.
The asymptotic analysis in Appendix~\ref{sec43:app_square_tail} gives
\begin{align}
    q_{\mathrm{sq}}(b)\simeq\frac{1}{32\log2}\,|b|^{-3}
    \qquad(1\ll|b|\ll10^{18}).
    \label{sec43:eq_tail}
\end{align}
Theorem~\ref{thm:uniqueness_and_moebius}(2b) states that $q_{\mathrm{sq}}$ remains positive for $|b|\lesssim10^{18}$.
This rests on two grounds of different strength.
First, a numerical evaluation of Eq.~\eqref{sec43:eq_qsq} with a rigorous bound on the truncated sum gives $q_{\mathrm{sq}}>0$ at all $2001$ equally spaced points in $0\le|b|\le10^{3}$; the positivity between these points has not been verified.
Second, for $10^{3}<|b|\lesssim10^{18}$, the positivity is an estimate based on the approximation in Eq.~\eqref{sec43:eq_tail_osc}, not a proven statement.
Equation~\eqref{sec43:eq_tail_osc} also indicates that for $|b|\gtrsim10^{18}$ the sign of $q_{\mathrm{sq}}$ oscillates, with an envelope estimated to decrease as $|b|^{-5/2}$.
The derivation and the assumptions are given in Appendix~\ref{sec43:app_square_tail}.

\medskip

The two solutions produce the cusp of the target in different ways.
For the square wave, the normalized autocorrelation of the activation is $\sum_{k}h_k\cos(2\pi kx)=1-4|x|$ for $|x|\le\frac12$.
Its cusp at $x=0$ comes from the jump discontinuities of $f$.
The first absolute moment of $q_{\mathrm{sq}}$ is finite, $\int_{\mathbb{R}}|b|\,|q_{\mathrm{sq}}(b)|\,\mathrm{d}b<\infty$.
Its value, $\int_{\mathbb{R}}|b|\,q_{\mathrm{sq}}(b)\,\mathrm{d}b=\frac14$, follows from the limit $z\to1^-$ of the moments $\mathcal{M}(z)$ in Eq.~\eqref{sec43:eq_mellin}, and it fixes the behavior of $g(\tau)$ in Eq.~\eqref{eq:harmonic_sum_g} at short separations,
\begin{align}
    g(\tau)=1-4\tau\int_{\mathbb{R}}|b|\,q_{\mathrm{sq}}(b)\,\mathrm{d}b+o(\tau)=1-\tau+o(\tau)
    \quad(\tau\to0^{+}).
    \label{sec43:eq_cusp}
\end{align}
The slope agrees with that of the target, $g(\tau)=e^{-\tau}$.
The cusp is thus carried by the activation function, and the density enters it only through its first absolute moment.
For the cosine, the normalized autocorrelation $\cos(2\pi x)$ is smooth at $x=0$.
A finite first absolute moment of $Q_{\mathrm{sym}}$ then gives $g'(0^+)=0$, as for the truncated density in Eq.~\eqref{eq:Halv_PB}.
The cusp therefore requires the divergent moment, which the $|b|^{-2}$ tail of the Cauchy density provides.

\medskip

The exponential decay, in contrast, has a similar origin in the two solutions: the fundamental harmonic $k=1$ combined with the Cauchy component of scale $1/(2\pi)$, whose cosine transform is $e^{-\tau}$.
For the cosine, this is the only term.
For the square wave, however, the higher harmonics and the Cauchy components of larger scale generate terms that decay faster, and these terms have to cancel.
Indeed, in the square-wave solution, the $k$-th harmonic and the component of scale $n/(2\pi)$ contribute $\frac{\mu(n)}{k^2n^2}e^{-kn\tau}$ to the sum in Eq.~\eqref{sec43:eq_condition}.
The term with $kn=1$ is $e^{-\tau}$, and the terms with the same product $N\equiv kn\ge3$ cancel by the M\"obius identity $\sum_{n\mid N}\mu(n)=\delta_{N,1}$, as in the proof of Theorem~\ref{thm:uniqueness_and_moebius}(2b) in Appendix~\ref{app:proof_uniqueness}.
The conditions that the coefficient of $e^{-N\tau}$ be $1$ for $N=1$ and $0$ for $N=3,5,\dots$ determine the weights one after another, so that the weights are not adjustable.

\medskip

Finally, we impose the cutoff $|b|\le B_{\max}=20$ in Eq.~\eqref{eq:compact_support}.
For the cosine, the truncated solution is the density in Eq.~\eqref{eq:Halv_PB} with $\VEV{A_1^2}_P=\frac{2}{\pi}\arctan\Lambda$ ($\Lambda=2\pi B_{\max}$).
Its deviation from the target is the Gibbs tail in Eq.~\eqref{eq:Halv_gibbs}.
For the square wave, the truncated solution is $q_{\mathrm{sq}}$ restricted to $|b|\le B_{\max}$ and normalized to unity, with $\VEV{A_1^2}_P=\frac12\int_{-B_{\max}}^{B_{\max}}q_{\mathrm{sq}}(b)\,\mathrm{d}b=0.49994$.
It is positive at all grid points of the check above, $41$ of which lie in $|b|\le B_{\max}$.
We evaluate the mean relative error $R(\mathcal{S}_{\mathrm{test}})$ in Eq.~\eqref{eq:relative_error_setup} for these two truncated solutions, on the same test pairs as for the learned models.
It is $0.153\%$ for the cosine and $0.00546\%$ for the square wave.
At this cutoff, the truncated square-wave solution is thus closer to the target than the truncated cosine solution by more than an order of magnitude in this measure.

\subsubsection{Comparison with the learned single-layer models}

\begin{figure}[htb]
    \centering
    \includegraphics[width=\linewidth]{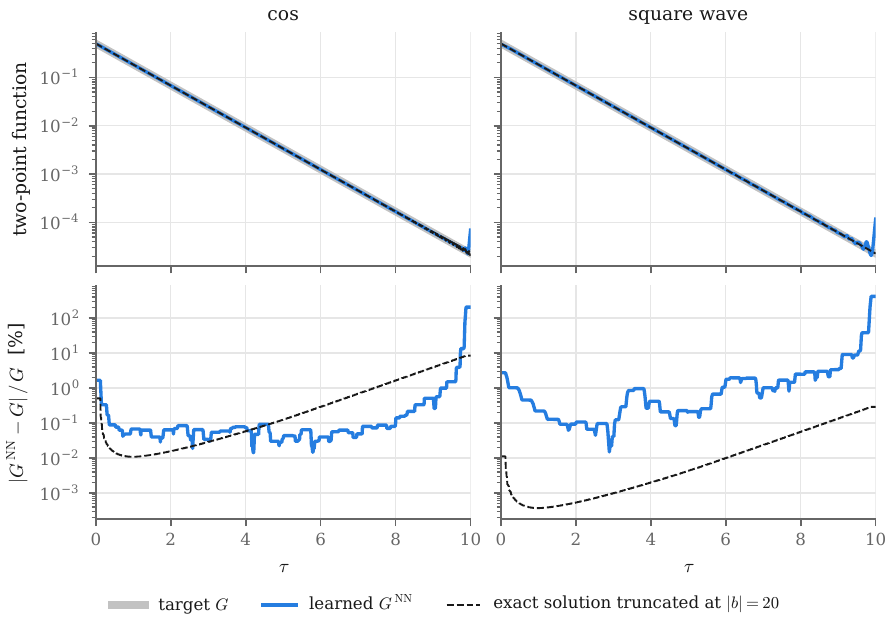}
    \caption{Two-point functions (upper panels) and their relative errors $|\GNN-G|/G$ in percent (lower panels) as functions of $\tau=|t-s|$ at $D=1$ and $N=32$, for the cosine (left) and the square wave (right). The thick gray lines are the target $G$ in Eq.~\eqref{eq:target_setup}. The solid lines are the learned models, evaluated from the learned $\VEV{A_1^2}_P$ and $P_{B_1}$ by Eq.~\eqref{eq:2pt_D1_exact} with $C_1$ taken uniform over one period, separately from the evaluation of $R_{\mathrm{test}}$ in Table~\ref{tab:refined_accuracy}. The dashed lines are the truncated solutions with $B_{\max}=20$: the density in Eq.~\eqref{eq:Halv_PB} with $\VEV{A_1^2}_P=\frac{2}{\pi}\arctan\Lambda$ for the cosine, and $q_{\mathrm{sq}}$ in Eq.~\eqref{sec43:eq_qsq} restricted to $|b|\le B_{\max}$ and normalized to unity, with $\VEV{A_1^2}_P=\frac12\int_{-B_{\max}}^{B_{\max}}q_{\mathrm{sq}}(b)\,\mathrm{d}b$, for the square wave. Each line in the lower panels is the maximum over a window of $25$ consecutive points of the grid of $\tau$ (about $0.25$ in $\tau$), not the average; its height is therefore not $R(\mathcal{S})$ in Eq.~\eqref{eq:relative_error_setup}.}
    \label{sec43:fig_G_error}
\end{figure}

\begin{figure}[htb]
    \centering
    \includegraphics[width=\linewidth]{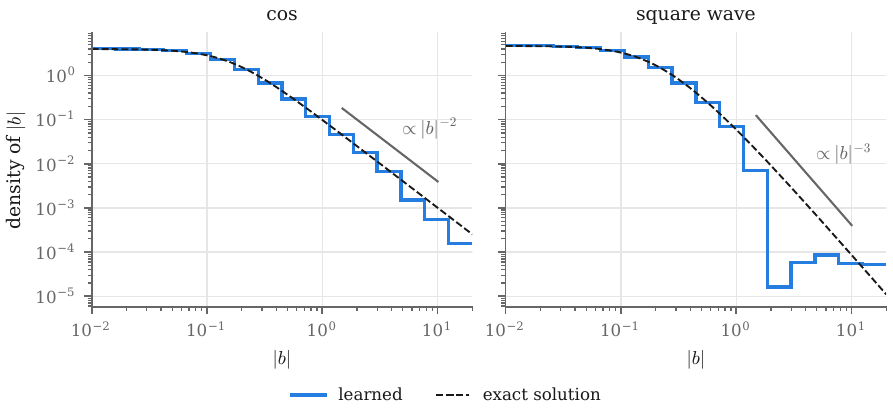}
    \caption{Distributions of $|B_1|$ at $D=1$ and $N=32$ for the cosine (left) and the square wave (right). The vertical axis is the one-sided density of $|b|$, which equals $2q(b)$ for $b\ge0$ with the two-sided density $q$ in Eq.~\eqref{sec43:eq_q_density}. The solid lines are the learned distributions, shown as the probability per bin width in $16$ bins of equal width in $\log|b|$; the comparison in the text uses six coarser bins in $0.05\le|b|\le4.47$. The dashed lines are $2\gamma_{1/(2\pi)}(b)$ for the cosine solution and $2q_{\mathrm{sq}}(b)$ for the square-wave solution on $|b|\le B_{\max}$, not renormalized. The gray straight lines indicate the slopes $|b|^{-2}$ and $|b|^{-3}$ of the tails; their heights carry no meaning.}
    \label{sec43:fig_density}
\end{figure}

We now compare the single-layer models learned in \secref{sec:result} with the cosine and square-wave solutions.
A small $R_{\mathrm{test}}$ alone does not imply that a learned distribution is close to an exact solution, as an example below shows.
We therefore compare not only the two-point functions (\figref{sec43:fig_G_error}) but also the distributions (\figref{sec43:fig_density}).
The learned $P_{B_1}$ is not symmetric under $b\to-b$, but the two-point function depends on it only through $q$ in Eq.~\eqref{sec43:eq_q_density}.
All statements below therefore concern the distribution of $|B_1|$.
The two-point function in Eq.~\eqref{eq:2pt_D1_exact} is independent of $N$, and the distributions learned at $N=32$, $64$, and $128$ coincide.
We therefore show $N=32$ only, and the three widths do not count as independent confirmations.

\medskip

For the learned models, $R_{\mathrm{test}}$ in Table~\ref{tab:refined_accuracy} is $0.0392\%$ for the cosine and $0.361\%$ for the square wave, about nine times as large.
For the truncated solutions, the order is reversed: as stated above, $R(\mathcal{S}_{\mathrm{test}})$ is $0.153\%$ for the cosine and $0.00546\%$ for the square wave.

\medskip

The square-wave solution is the more robust of the two against the cutoff.
The cosine solution has the tail $|b|^{-2}$, whereas in the square-wave solution the $|b|^{-2}$ terms of the Cauchy components in Eq.~\eqref{sec43:eq_qsq} cancel, and the tail is $|b|^{-3}$ (Eq.~\eqref{sec43:eq_tail}).
The mass discarded at $|b|>B_{\max}$ is therefore $5.1\times10^{-3}$ for the cosine solution but only $1.1\times10^{-4}$ for the square-wave solution.
The dashed lines in the lower panels of \figref{sec43:fig_G_error} (window maxima) show the same ordering: toward $\tau=10$ the error due to the cutoff rises to about $8\%$ for the cosine but only to about $0.3\%$ for the square wave.
According to the approximation in Eq.~\eqref{sec43:eq_tail_osc}, $q_{\mathrm{sq}}$ can become negative only for $|b|\gtrsim10^{18}$ (Appendix~\ref{sec43:app_square_tail}), far beyond $B_{\max}$.
Hence, within $|b|\le B_{\max}$, the truncated square-wave solution is positive at all grid points examined and deviates from the target only slightly; the cutoff is not the cause of the error of the learned square-wave model.
We therefore turn to the learned distributions, first for the cosine and then for the square wave.

\medskip

For the cosine, we compare the learned distribution of $|B_1|$ with the cosine solution by the ratio of their masses in bins of $|b|$.
The ratio is the probability of $|B_1|$ in a bin under the learned $P_{B_1}$ divided by the mass of the cosine solution in the same bin, $\int_{|b|\in\mathrm{bin}}\gamma_{1/(2\pi)}(b)\,\mathrm{d}b$ (the density $\gamma_{1/(2\pi)}$ itself, not the normalized density in Eq.~\eqref{eq:Halv_PB}).
The bins are the first six of eight bins of equal width in $\log|b|$ that divide $0.05\le|b|\le B_{\max}$, and they cover $0.05\le|b|\le4.47$.
The initial $P_{B_1}$ is a truncated Gaussian (Appendix~\ref{app:detail}).
It is not fitted to the target, nor is it initialized with the Cauchy distribution.
After the learning, the ratio is within $5\%$ of unity in all six bins; the left panel of \figref{sec43:fig_density} shows the two densities.
The ratios are $1.022$, $1.014$, $1.016$, $1.011$, $0.9986$, and $0.9624$ in increasing order of $|b|$.
In this range and in this sense, the learned distribution of $|B_1|$ agrees with the cosine solution, with three limitations.
First, the margin is small.
The ratio in the sixth bin, $0.9624$, is close to the edge of the $5\%$ band, and the deviation sets in at $|b|\gtrsim3$.
In the two remaining bins the learned mass is smaller than that of the cosine solution.
Second, the agreement does not follow from the accuracy of the two-point function alone.
For example, the learned $P_{B_1}$ is piecewise constant on $1{,}280$ intervals (Appendix~\ref{app:detail}), and on these intervals, folded to $|b|$, we fit nonnegative weights to the target by least squares of the relative error over the test pairs.
This fit is not a result of learning.
On the same test pairs it gives $R(\mathcal{S}_{\mathrm{test}})=0.00417\%$, about one tenth of the learned value, whereas its ratios are $1.493$, $0.7246$, $1.100$, $0.8826$, $1.007$, and $1.026$.
The agreement is thus a result obtained under the present learning procedure, which starts from a smooth density, refines it from coarse to fine, and penalizes its roughness (Eq.~\eqref{eq:L_smooth_setup} and Appendix~\ref{app:detail}).
We have not examined which of these elements is responsible.
Without the cutoff, for the cosine even the exact two-point function on a finite time window does not determine the density (Theorem~\ref{thm:uniqueness_and_moebius}(2c)).
Third, only one initialization has been examined.
Its amplitude $\VEV{A_1^2}_P=1$ coincides with that of the cosine solution.
We do not claim that the same distribution is reached from other initializations.

\medskip

For the square wave, in contrast, the learned distribution lacks the region of the $|b|^{-3}$ tail.
In \figref{sec43:fig_density}, the learned density for the cosine follows the $|b|^{-2}$ tail of the cosine solution up to $|b|\approx3$.
For the square wave, the ratio (with $q_{\mathrm{sq}}$ in place of $\gamma_{1/(2\pi)}$) falls to $0.44$ in the fifth of the six bins ($1.0\le|b|\le2.1$) and to $0.016$ in the sixth ($2.1\le|b|\le4.47$).
The learned probability of $1.6<|B_1|<5$ is only $1.4\times10^{-4}$, whereas the mass of $q_{\mathrm{sq}}$ in this range is $0.013$.
For $|b|\gtrsim5$ the learned density is nearly flat and does not reproduce the $|b|^{-3}$ slope.

\medskip

The missing region affects the error at small $\tau$.
Since the normalized autocorrelation $1-4|x|$ of the square wave has a cusp at $x=0$, the slope of the target at $\tau\to0^{+}$ is reproduced for $\VEV{A_1^2}_P=\frac12$ only if $\int_{\mathbb{R}}|b|\,q(b)\,\mathrm{d}b=\frac14$ (Eq.~\eqref{sec43:eq_cusp} and Proposition~\ref{prop:short_distance}(2)).
As a rough estimate, the missing mass $0.013$ times a typical value $|b|\sim2$ is about one tenth of this moment.
Indeed, the mean relative error of the learned models over the test pairs with $0\le\tau\le1$ is $0.55\%$ for the square wave and $0.072\%$ for the cosine.
This difference, however, also contains the contribution of the learned $\VEV{A_1^2}_P$, which is $2.7\%$ below $\frac12$.

\medskip

We next consider why this region is hard to learn.
The mass in $4<|b|\le B_{\max}$ is $0.0203$ for the cosine solution but only $0.00252$, about one eighth of it, for the square-wave solution.
Moreover, the $|b|^{-3}$ form appears only through the cancellation among the Cauchy components, whose weights have both signs.
For the cosine it suffices to fit a heavy tail, whereas for the square wave the learning has to fit a structure whose outer part, $4<|b|\le B_{\max}$, carries about eight times less mass.
We therefore conjecture that the loss provides only a weak signal for fitting this region.

\medskip

We consider the main cause of the large $R_{\mathrm{test}}$ that remains for the square wave to be that the learning missed the $|b|^{-3}$ region.
Neither the piecewise-constant representation of the density nor the quadrature is the main cause.
The reason is that the same fit of nonnegative weights as for the cosine, carried out with $48$ quadrature nodes per interval as in the learning (Appendix~\ref{app:detail}), lowers $R(\mathcal{S}_{\mathrm{test}})$ to $0.0377\%$ and brings the ratios in the fifth and sixth bins to $1.001$ and $0.994$, in agreement with the square-wave solution there.
In addition, we place the truncated square-wave solution on the same intervals and multiply it by a smooth factor fitted to the target; this is not a result of learning.
It reduces the objective of Eq.~\eqref{eq:L_opt_setup} in the L-BFGS stage to about one ninth of its value for the learned distribution, and its $R(\mathcal{S}_{\mathrm{test}})$ is $0.0695\%$.
Hence a better distribution exists, but the learning did not reach it.
Note also that the validation loss of the square-wave run did not improve after epoch $72$, against epoch $485$ for the cosine.
That the smallness of the mass hindered the learning, however, remains a conjecture.
Moreover, the pairs with $\tau>5$ carry $53\%$ of $R_{\mathrm{test}}$, and the present explanation alone does not account for this part.
To confirm the explanation, the learning has to be repeated with other initializations and other learning procedures.

\subsubsection{\texorpdfstring{An exact square-wave solution at finite width for $D\geq 2$}{An exact square-wave solution at finite width for D >= 2}}

    The single-layer square-wave solution discussed above uses a signed frequency density to reproduce the two-point function in Eq.~\eqref{eq:target_setup} for all time separations.
    A multi-layer square-wave network of finite width $N$ can reproduce the same two-point function exactly for $0\leq |t-s|\leq N$ using independent probability distributions for its parameters.
    At each of the three widths used in \secref{sec:setup}, this interval covers all pairs of times on the grid.

    \medskip

    We consider a simple example with two layers ($D=2$).
    We defer the derivation of an explicit probability distribution for the first-layer frequencies to Appendix~\ref{app:sec43ml}.
    The extension of this solution to $D\geq 3$ is straightforward.

    \medskip

    We begin by writing the exponential as a product of $N$ identical factors,
    \begin{align}
        G(t,s)
        &=\frac{1}{2}e^{-\tau}
        =\frac{1}{2}\left(e^{-\tau/N}\right)^{N}
        =\frac{1}{2}\left(1-\frac{\tau}{N}+\frac{\tau^2}{2N^2}-\cdots\right)^{N},
        \qquad \tau=|t-s|.
        \label{sec43ml:factor}
    \end{align}
    We interpret each factor $e^{-\tau/N}$ as the probability that a given first-layer neuron has the same sign at $t$ and $s$.
    By independence, all $N$ signs agree between the two times with probability $e^{-\tau}$.
    With a suitable choice of distributions, averaging over the second-layer weights and phases gives a sign correlation of one if all signs agree and zero otherwise.
    The final-layer amplitudes supply the factor $1/2$.

    \medskip

    We use the fully connected network in Eqs.~\eqref{eq:arch_layer1}--\eqref{eq:arch_out} with the square wave in Table~\ref{tab:activations}.
    The parameters are independent as in Eq.~\eqref{eq:factorized_P}, with the same distribution for all entries of a given parameter in each layer.
    We evaluate the network at \(t\) and \(s\) using the same realization of all parameters.
    For the analytical construction, we allow point masses and do not impose the cutoffs in Eq.~\eqref{eq:compact_support}.

    \paragraph{First layer.}
    Following \secref{sec:nnft_arch}, we write $x_{\ell}^{(i)}(t)=A_{\ell}^{(i)}\phi_{\ell}^{(i)}(t)$, where $\phi_{\ell}^{(i)}(t)=\pm1$ is the sign before multiplication by the amplitude.
    Recall that the square wave $f$ has period one and is defined over a single period by
    \begin{align*}
        f(x)=
        \begin{cases}
            +1, & |x|<\frac{1}{4},\\
            -1, & \frac{1}{4}\leq |x|\leq\frac{1}{2}.
        \end{cases}
    \end{align*}
    We take the first-layer phase to be uniform over one period,
    \begin{align}
        \phi_1^{(j)}(t)=f\!\left(B_1^{(j)}t+C_1^{(j)}\right),
        \qquad C_1^{(j)}\sim\mathcal{U}\!\left(-\frac{1}{2},\frac{1}{2}\right).
        \label{sec43ml:first}
    \end{align}
    Let $p(\tau)$ denote the probability that a given first-layer neuron has opposite signs at $t$ and $s$.
    The square wave changes sign twice per period, at $x=\pm 1/4$ modulo one.
    For fixed $B_1$, the phase $B_1s+C_1$ is uniformly distributed modulo one.
    From time $s$ to time $t$, the phase shifts by $B_1(t-s)$.
    If $|B_1|\tau\leq 1/2$, the phase can cross at most one of the two discontinuities.
    For each discontinuity, the initial phases that lead to a crossing form an interval of length $|B_1|\tau$ modulo one.
    Since the two intervals overlap at most at their endpoints, the probability of opposite signs is $2|B_1|\tau$.
    To match the probability of agreement $1-2|B_1|\tau$ to the first-order expansion of $e^{-\tau/N}$ in Eq.~\eqref{sec43ml:factor}, we set
    \begin{align}
        |B_1|=\frac{1}{2N}
        \quad\Longrightarrow\quad
        1-p(\tau)=1-2|B_1|\tau=1-\frac{\tau}{N},
        \qquad 0\leq\tau\leq N.
        \label{sec43ml:fixed}
    \end{align}
    By independence, the probability of agreement across the entire layer is $[1-p(\tau)]^N$.
    At the frequency in Eq.~\eqref{sec43ml:fixed}, its logarithm is
    \begin{align*}
        N\log\!\left(1-\frac{\tau}{N}\right)
        =-\tau-\frac{\tau^2}{2N}-\frac{\tau^3}{3N^2}-\cdots,
        \qquad 0\leq\tau<N.
    \end{align*}
    Every correction to $-\tau$ is negative for $\tau>0$, so with this choice of frequency the product decays too rapidly.
    To compensate for these corrections we require
    \begin{align}
        [1-p(\tau)]^N=e^{-\tau}
        \quad\Longleftrightarrow\quad
        p(\tau)=1-e^{-\tau/N}
        =\frac{\tau}{N}-\frac{\tau^2}{2N^2}+\cdots.
        \label{sec43ml:flip}
    \end{align}
    A distribution of frequencies can supply the higher powers of $\tau$.
    Once $|B_1|\tau$ exceeds half a period, the probability of opposite signs begins to decrease.
    Higher frequencies reach this turning point earlier.
    Appendix~\ref{app:sec43ml} constructs a probability distribution that uses these turning points to satisfy Eq.~\eqref{sec43ml:flip} throughout $0\leq\tau\leq N$.
    The resulting distribution has unbounded support for every finite $N$.
    This is essential because a finite frequency cutoff would make $p(\tau)$ exactly linear for sufficiently small $\tau$, in conflict with Eq.~\eqref{sec43ml:flip}.
    More generally, under our assumptions on the first-layer phases, Theorem~\ref{thm:bounded_freq_nogo}(b) implies that a finite frequency cutoff would make the two-point function a polynomial of degree at most $N$ near $\tau=0$, regardless of the subsequent layers.

    \paragraph{Second layer.}
    For $D=2$, we choose the final amplitudes $A_2^{(i)}$ to have zero mean.
    The second term in Eq.~\eqref{eq:2pt_exact_general} then vanishes, and the two-point function reduces to
    \begin{align*}
        \GNN_{D=2}(t,s)
        &=\VEV{A_2^2}_P K_2^{(N)}(t,s),\\
        K_2^{(N)}(t,s)
        &=\VEV{\phi_2^{(i)}(t)\phi_2^{(i)}(s)}_P.
    \end{align*}
    Here $K_2^{(N)}(t,s)$ is the correlation between the signs of the same second-layer neuron at times $t$ and $s$.

    \medskip

    We now show how to choose the weights and phases in Eq.~\eqref{eq:arch_layerL} so that $K_2^{(N)}(t,s)$ equals $[1-p(\tau)]^N$, the probability that the first-layer sign vectors at $t$ and $s$ coincide.
    Set $A_{\ell}^{(j)}=1$ for $\ell<D$, so that $x_1^{(j)}=\phi_1^{(j)}$.
    For neuron $i$ in the second layer, we choose
    \begin{align}
        \phi_2^{(i)}(t)
        &=f\!\left(\frac{1}{\sqrt{N}}\sum_{j=1}^{N}B_2^{(ij)}x_1^{(j)}(t)+C_2^{(i)}\right),
        \nonumber\\
        B_2^{(ij)}&\sim\mathcal{U}\!\left(-\frac{\sqrt{N}}{4},\frac{\sqrt{N}}{4}\right),
        \qquad C_2^{(i)}\sim\mathcal{U}\!\left(-\frac{1}{2},\frac{1}{2}\right).
        \label{sec43ml:second}
    \end{align}
    This scaling ensures that $B_2^{(ij)}/\sqrt{N}$ is uniformly distributed over $[-1/4,1/4]$ for every finite $N$.

    \medskip

    We first compute the sign correlation in the second layer with the first-layer sign vectors at $t$ and $s$ held fixed.
    For neuron $i$, let $\Delta$ denote the difference between the arguments of $f$ at $t$ and $s$.
    The phase $C_2^{(i)}$ is the same at both times and cancels upon subtraction, leaving
    \begin{align*}
        \Delta=\frac{1}{\sqrt{N}}\sum_{j=1}^{N}B_2^{(ij)}
        \left[\phi_1^{(j)}(t)-\phi_1^{(j)}(s)\right].
    \end{align*}
    If all signs agree, the arguments coincide and the product of the second-layer signs is one.
    Otherwise, choose an index $j$ at which the signs differ.
    The corresponding term in $\Delta$ is uniformly distributed over one period,
    \begin{align}
        \frac{B_2^{(ij)}}{\sqrt{N}}\left[\phi_1^{(j)}(t)-\phi_1^{(j)}(s)\right]
        =\pm\frac{2B_2^{(ij)}}{\sqrt{N}}
        \sim\mathcal{U}\!\left(-\frac{1}{2},\frac{1}{2}\right).
        \label{sec43ml:term}
    \end{align}
    By independence, this term remains uniformly distributed when the other weights are held fixed.
    The remaining terms simply shift the interval, so that $\Delta$ is uniformly distributed over an interval of length one.
    Since $f$ has period one, we may reduce its argument modulo one without changing its value.
    Following Table~\ref{tab:activations}, we denote the representative of $x$ in $[-1/2,1/2)$ by $u(x)$,
    \begin{align*}
        u(x)=x-\left\lfloor x+\frac{1}{2}\right\rfloor,\qquad f(x)=f(u(x)).
    \end{align*}
    Every translated interval of length one covers this interval exactly once modulo one.\footnote{For example, if the remaining terms sum to $0.3$, then $\Delta$ is uniform on $[-0.2,0.8)$.
    The part $[-0.2,0.5)$ stays in place, and subtracting one maps $[0.5,0.8)$ to $[-0.5,-0.2)$ without changing the density.}
    Hence $u(\Delta)$ remains uniform when we average over the other weights.

    \medskip

    A uniform phase difference alone does not guarantee that the product of the two signs has zero mean.\footnote{Take $N=1$ and opposite first-layer signs.
    If we set $C_2^{(1)}=0$, the two arguments of $f$ would be $B_2^{(11)}$ and $-B_2^{(11)}$.
    Their difference would still be uniform by Eq.~\eqref{sec43ml:term}, but the signs would always agree because $f$ is even.}
    The independent, uniform phase $C_2^{(i)}$ in Eq.~\eqref{sec43ml:second} is essential to this argument.
    Denote the phase at $s$ modulo one by $\widetilde{C}_2^{(i)}$.
    Periodicity then implies
    \begin{align*}
        \widetilde{C}_2^{(i)}
        &=u\!\left(\frac{1}{\sqrt{N}}\sum_{j=1}^{N}B_2^{(ij)}x_1^{(j)}(s)+C_2^{(i)}\right),\\
        \phi_2^{(i)}(s)&=f\!\left(\widetilde{C}_2^{(i)}\right),\qquad
        \phi_2^{(i)}(t)=f\!\left(\widetilde{C}_2^{(i)}+u(\Delta)\right).
    \end{align*}
    Fix two distinct first-layer sign vectors, one at $t$ and one at $s$.
    For a single neuron $i$ in the second layer, we now average the product $\phi_2^{(i)}(t)\phi_2^{(i)}(s)$ over its weights and phase.

    \medskip

    For any fixed weights, the weighted sum at $s$ merely shifts the uniform phase $C_2^{(i)}$ modulo one.
    The resulting phase $\widetilde{C}_2^{(i)}$ is therefore uniform for every choice of weights and hence independent of $u(\Delta)$, which depends only on the weights.
    Since $u(\Delta)$ is itself uniform, the phase at $t$ is uniform modulo one even when the phase at $s$ is fixed.

    \medskip

    The two phases are thus independent and uniformly distributed over one period.
    Since the square wave takes each sign over half a period, the pair $(\phi_2^{(i)}(t),\phi_2^{(i)}(s))$ takes the four values $(+1,+1)$, $(+1,-1)$, $(-1,+1)$, and $(-1,-1)$ with equal probability $1/4$.
    Their product is therefore equally likely to be $+1$ or $-1$, and its mean vanishes.

    \medskip

    When the two first-layer sign vectors coincide, the product is always one.
    Averaging over the first-layer signs therefore leaves only the probability that the two vectors coincide.
    The correlation defined in \secref{sec:nnft_arch} reduces to
    \begin{align}
        K_2^{(N)}(t,s)
        &=\VEV{\phi_2^{(i)}(t)\phi_2^{(i)}(s)}_P
        =\prod_{j=1}^{N}\Pbb\!\left(\phi_1^{(j)}(t)=\phi_1^{(j)}(s)\right)
        \nonumber\\
        &=[1-p(\tau)]^N=\left(e^{-\tau/N}\right)^N=e^{-\tau},
        \label{sec43ml:product}
    \end{align}
    where the last line uses Eq.~\eqref{sec43ml:flip}.

    \medskip

    To complete the construction, we draw the final amplitudes independently from any distribution with mean zero and variance $1/2$.\footnote{For the fixed-frequency example discussed under (T2) in \secref{sec:finiteN_tradeoffs}, we may take $A_2^{(i)}=\pm 1/\sqrt{2}$ with equal probability to satisfy the amplitude bound in Eq.~\eqref{eq:compact_support}.}
    For the comparison with the learned model in \figref{sec43ml:fig_cdf}(c), we choose a Gaussian distribution with these moments.
    Using Eq.~\eqref{sec43ml:product}, we obtain
    \begin{align}
        \GNN_{D=2}(t,s)
        &=\VEV{A_2^2}_P K_2^{(N)}(t,s)
        =\frac{1}{2}[1-p(\tau)]^N
        =\frac{1}{2}e^{-|t-s|},\qquad 0\leq |t-s|\leq N.
        \label{sec43ml:exact}
    \end{align}
    Thus, two layers suffice to reproduce the harmonic-oscillator propagator exactly at finite width over a continuous interval of time separations.

    \medskip

    The extension to $D>2$ is straightforward.
    It suffices to preserve the sign correlation established in the second layer.\footnote{For example, we may choose independent standard Gaussian weights and fix $C_\ell^{(i)}=1/4$ for $\ell\geq3$, keeping all intermediate amplitudes equal to unity and the final amplitudes distributed as above.
    For distinct first-layer sign vectors, independence across rows makes the two second-layer sign vectors conditionally independent and uniform on $\{-1,1\}^{N}$.
    Since $f(1/4+x)=-f(1/4-x)$ almost everywhere, each subsequent layer defines an odd map for almost every realization of its weights.
    The conditional correlation therefore remains zero, while identical inputs remain identical.}

\subsubsection{Comparison with the learned multi-layer models}

    As in the single-layer comparison, we first examine the two-point functions learned with the cosine and the square wave.
    We then compare the learned parameter distributions and the correlations in successive layers of the square-wave network with those of the exact solution.

    \begin{figure}[htbp]
        \centering
        \includegraphics[width=\linewidth]{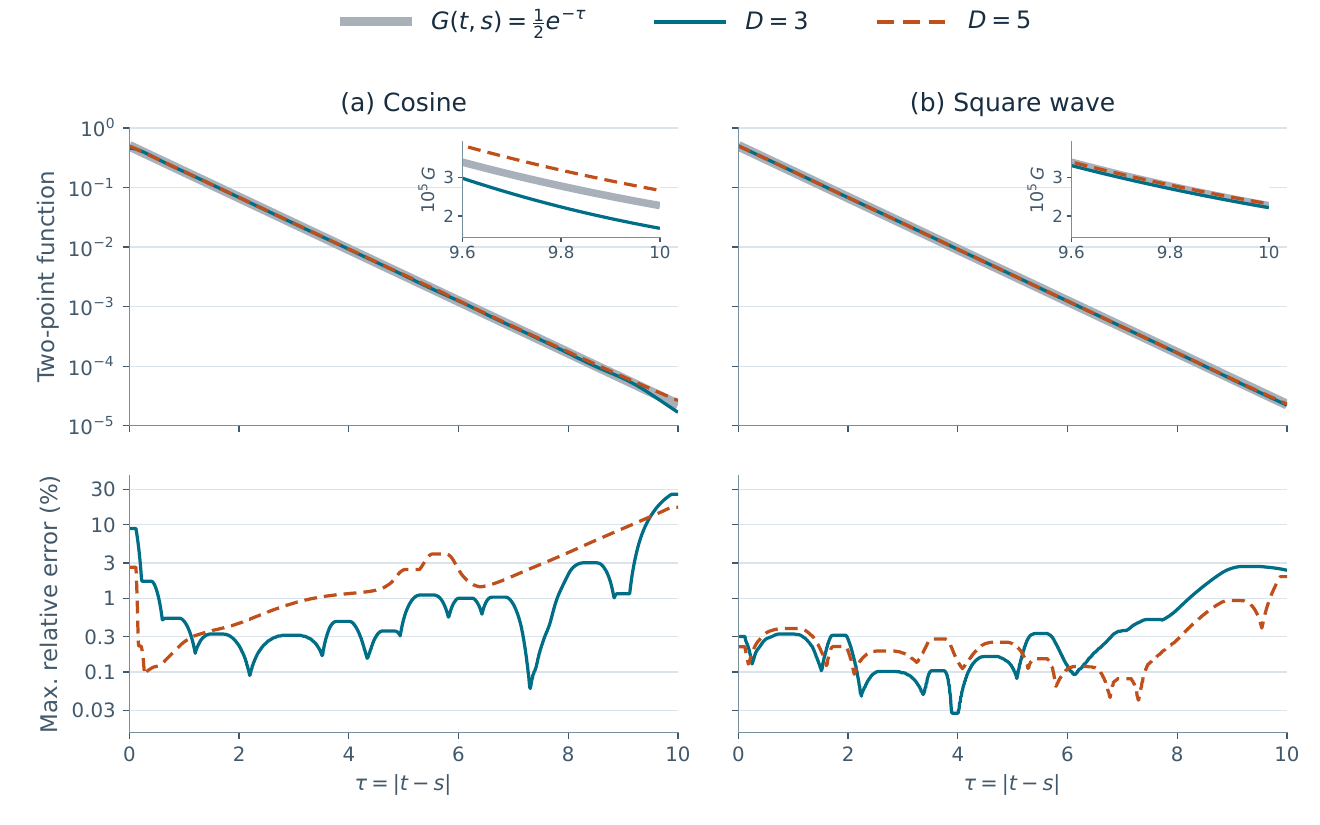}
        \caption{Two-point functions and relative errors at $N=64$ for the cosine (left) and the square wave (right).
        The upper panels compare the target in Eq.~\eqref{eq:target_setup} (thick gray) with the estimates at $D=3$ (solid) and $D=5$ (dashed), averaged over all ordered pairs at each $\tau$.
        The insets enlarge $9.6\leq\tau\leq10$.
        The lower panels show the maximum absolute relative error (in percent) of the averaged two-point function over a window of 25 consecutive grid points centered at each $\tau$.
        As in \figref{sec43:fig_G_error}, the window is shortened near the endpoints.}
        \label{sec43ml:fig_G}
    \end{figure}

    \figref{sec43ml:fig_G} uses the independent re-evaluation of the models in \secref{sec:result}.
    At each of the $1{,}000$ equally spaced separations from zero to ten, we average the estimates over all grid pairs $(t,s)$ with that separation.\footnote{The reported errors include contributions from the numerical evaluation of the two-point function.
    For example, consider the learned square-wave network at $N=64$ and $D=5$.
    Since $f^2=1$, we have $K_5^{(N)}(t,t)=1$.
    With $\VEV{A_5^2}_P\simeq0.508$ and $|\VEV{A_5}_P|<10^{-10}$, Eq.~\eqref{eq:2pt_exact_general} then implies $\GNN(t,t)\simeq0.508$.
    The corresponding numerical estimate in \figref{sec43ml:fig_G} is $0.499$.}
    All four curves closely follow the target exponential decay.
    At both depths, the square wave generally yields smaller relative errors than the cosine.

    \medskip

    Interestingly, the relative performance of the two activation functions is reversed compared with the single-layer case.
    The mean relative errors $R_{\mathrm{test}}$ in Eq.~\eqref{eq:relative_error_setup} are $0.585\%$ and $1.21\%$ for the cosine and $0.213\%$ and $0.183\%$ for the square wave, in order of increasing depth (Table~\ref{tab:refined_accuracy}).

    \medskip

\begin{figure}[htbp]
        \centering
        \includegraphics[width=\linewidth]{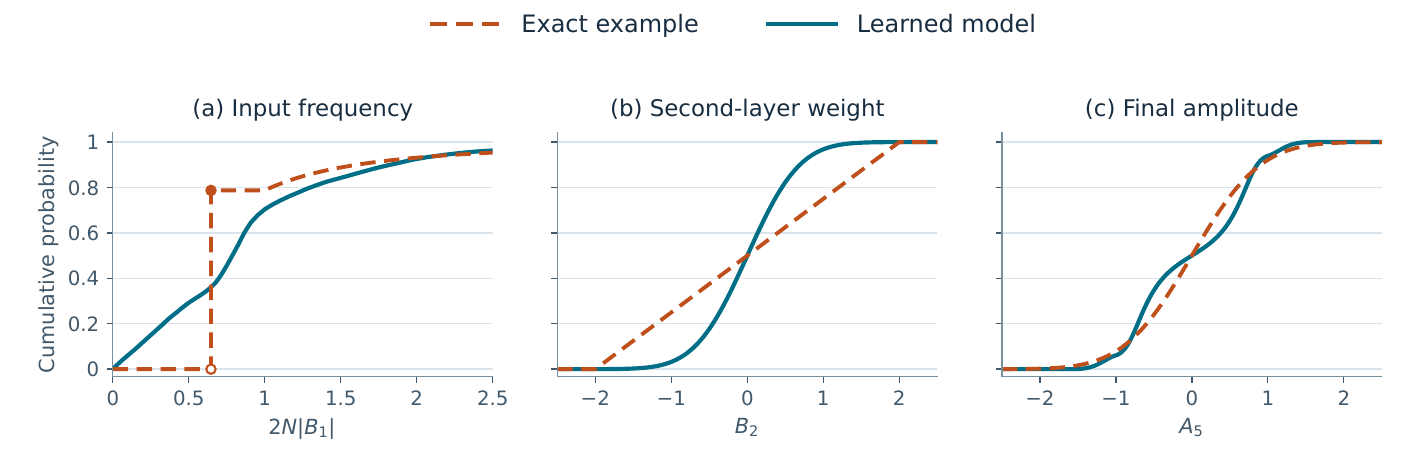}
        \caption{Cumulative distributions for the square wave at $N=64$ and $D=5$ in the analytical construction (dashed) and the learned model (solid).
        The panels show (a) the absolute input frequency in units of $1/(2N)$, (b) a second-layer weight and (c) a final-layer amplitude.}
        \label{sec43ml:fig_cdf}
    \end{figure}

    We now compare the learned square-wave network with the analytical solution constructed above.
    As illustrated in \figref{sec43ml:fig_cdf}, the learned parameter distributions differ considerably from those of our analytical solution.\footnote{In fact, the learned frequency distribution cannot coincide exactly with the one constructed in Appendix~\ref{app:sec43ml}, since training imposes the cutoff $|B_1|\leq B_{\max}=20$ in Eq.~\eqref{eq:compact_support}, whereas the latter has unbounded support.}

    The roles of the individual layers also differ.
    In our analytical solution, the second layer already reproduces the desired exponential decay, and the subsequent layers simply preserve it.
    In the learned network, the third and subsequent layers also contribute to the formation of the exponential decay.
    For example, at $N=64$ and $D=5$, the estimated maximum absolute deviation of the sign correlation $K_{\ell}^{(N)}(t,s)$ from $e^{-\tau}$ decreases from $0.354$ in the second layer to $0.00572$ in the fifth layer.\footnote{We approximate the first-layer phase as uniform modulo one and compute $p(\tau)$ from the learned frequency distribution.
    Let $k$ denote the number of first-layer neurons whose signs differ at $t$ and $s$, and let $\Gamma_\ell(k)$ denote the sign correlation in layer $\ell$ conditional on $k$ such disagreements.
    Since $k$ follows a binomial distribution with parameters $N$ and $p(\tau)$, we have
    \begin{align*}
        K_\ell^{(N)}(t,s)
        \simeq\sum_{k=0}^{N}\binom{N}{k}
        p(\tau)^k[1-p(\tau)]^{N-k}\Gamma_\ell(k).
    \end{align*}
    To estimate $\Gamma_\ell(k)$, we draw a first-layer sign vector uniformly at random and form a second vector by flipping the signs of its first $k$ entries.
    By permutation symmetry, the choice of these $k$ entries is immaterial.
    We propagate both vectors through the remaining layers using the same realization of the learned parameters.
    We average the products of the paired signs over all neurons in each layer and over $16{,}384$ independent realizations, using the sampling probabilities of Appendix~\ref{app:detail}.
    The maximum is taken over the same $1{,}000$ separations as in \figref{sec43ml:fig_G}.}

\subsubsection*{Non-uniqueness of the multi-layer representation}

    The exact representation of the two-point function by a multi-layer square-wave network is not unique.
    In fact, we can modify the low-frequency part of the distribution of $B_1$ constructed in Appendix~\ref{app:sec43ml} without changing the two-point function in Eq.~\eqref{sec43ml:exact}.

    \medskip

    For $|B_1|\leq 1/(2N)$, the phase difference $|B_1|\tau$ never exceeds half a period over $0\leq\tau\leq N$, so the probability of opposite signs at fixed $B_1$ is $2|B_1|\tau$.
    Within this frequency range, we may redistribute the point mass in Eq.~\eqref{sec43ml:atom} while preserving its total probability and first absolute moment.
    Such a redistribution leaves $p(\tau)$ unchanged throughout the interval.
    Infinitely many distinct frequency distributions thus reproduce exactly the same two-point function, even at fixed width and depth.

    \medskip

    Furthermore, the behavior of the learned networks suggests that there may also exist exact representations in which the third and subsequent layers play a nontrivial role in reproducing the exponential decay.
    This freedom in the choice of parameter distributions illustrates the richness of neural-network representations.

    \medskip

    With two layers, we obtain an exact representation for $0\leq |t-s|\leq N$ using probability distributions for all network parameters.
    This construction also avoids the need for the signed frequency density that appears in the single-layer square-wave solution.

    \medskip

    A single layer of cosine neurons with Cauchy-distributed frequencies provides a simple exact representation of the two-point function of the harmonic oscillator~\cite{Halverson:2021aot}.
    In the present work, we learned the parameter distributions directly from the two-point function without specifying an analytical construction in advance.
    The high accuracy achieved by the multi-layer square-wave networks led us to discover the nontrivial exact representation of the propagator given in Eq.~\eqref{sec43ml:exact}.

\section{Conclusions}
\label{sec:con}

In this work, we have investigated parameter-distribution learning as a method for constructing NNFTs and exploring alternative representations of a given quantum theory. 
At finite width, we have analytically identified trade-offs among the exact reproduction of the propagator, bounded network parameters, and reflection positivity 
 (see Section \ref{sec:nnft}).
Using the Euclidean two-point function of the quantum harmonic oscillator as training data, we have obtained accurate approximations of the propagator on a finite time grid for several periodic activation functions. Among the periodic activations tested, the cosine function yields the smallest mean relative test error for single-layer networks, while the square wave performs best for the deeper networks studied
(see Section \ref{sec:numerical}).

\medskip

The freedom to choose the activation function is not limited to approximate fits on a finite grid. We have constructed a parameter distribution with unbounded frequency support for a single-layer triangle-wave network that reproduces the oscillator propagator at any width  (Section \ref{sec:nnft}). In the infinite-width limit, this network yields the same Gaussian process as the cosine construction. The high accuracy of the learned multi-layer square-wave networks led us to an unexpected analytical representation of the oscillator propagator. In this representation, a finite-width network reproduces the propagator exactly over a continuous interval of time separations, using ordinary probability distributions for all network parameters (Section \ref{sec:numerical}). With unrestricted frequencies, both the single-layer cosine and multi-layer square-wave constructions admit infinitely many frequency distributions that reproduce the same propagator on a finite time window, even with a fixed architecture.

\medskip

While our exact square-wave construction requires unbounded first-layer frequencies at any finite width, our numerical study imposes bounded parameters. These bounds become particularly significant at short distances. Despite its small mean relative error, the single-layer cosine network underestimates the decrease of the normalized propagator over the first lattice spacing, whereas deeper square-wave and sawtooth-wave networks capture this behavior more accurately (Section \ref{sec:numerical}). This difference aligns with our analytical results: with bounded parameters, finite-width networks employing Lipschitz activations cannot reproduce the cusp of the oscillator propagator, whereas networks with discontinuous activations can produce a cusp. However, the presence of a cusp does not guarantee exact agreement with the target propagator. For a square-wave network with bounded frequencies and independent uniform first-layer phases, the short-distance dependence is polynomial rather than exponential. Increasing the width alone does not necessarily overcome these limitations (Section \ref{sec:nnft}).

\medskip

Our analytical results in Section \ref{sec:nnft} demonstrate that
even exact agreement with the continuum propagator does not establish equivalence to the target quantum theory. For a certain class of activations, we show that finite-width networks cannot reproduce the oscillator propagator while simultaneously preserving both stationarity and full reflection positivity. Under the conditions of our bounded-parameter no-go results, a nonconstant stationary two-point function cannot satisfy even two-point reflection positivity. For example, the cosine construction with unbounded Cauchy frequencies reproduces the exact propagator and satisfies two-point reflection positivity, while violating full reflection positivity and cluster decomposition at finite width. These violations disappear in the infinite-width limit. When extending distribution learning to higher-point functions, full reflection positivity must also be verified.

\medskip

Our long-term goal is to use distribution learning to identify alternative representations in which physical processes become explicit. In our multi-layer square-wave construction, the normalized propagator within the range of exact agreement corresponds to the probability that every first-layer unit changes sign an even number of times between the two time points. This description, framed in terms of discrete transitions, suggests an analogy with the instanton picture of a double-well potential. Extending distribution learning to a double-well system would enable us to test whether these sign changes correspond to tunneling events and whether their statistical weights can be extracted from the learned distributions. This can lead us to a conjecture that the neural network basis can be thought of as our old friend --- the instanton expansion. 

\medskip

Another intriguing direction is an application to quantum gravity through the AdS/CFT correspondence. In the deep learning approach to holography \cite{Hashimoto:2018bnb,Hashimoto:2018ftp,Hashimoto:2019bih}, the weights of a deep neural network encode the bulk metric, and learning the weights from boundary field theory data amounts to reconstructing a classical bulk geometry. From this perspective, learning a distribution of network weights, as pursued in this work, naturally suggests a generalization from classical to quantum gravity. In particular, one may attempt to determine the gravitational path integral measure directly from CFT correlation functions, without assuming a microscopic action for quantum gravity. An interesting question is whether the non-uniqueness of the learned weight distributions can be related to diffeomorphism invariance in the bulk. In this connection, a degeneracy of bulk geometries reconstructed from boundary fermionic spectral functions has recently been observed \cite{Hashimoto:2026hfz}. Extending NNFT learning to holographic CFTs may thus provide a new approach to defining bulk quantum gravity.

\medskip

Our findings in this paper suggest that machine learning in NNFT can serve as a tool for theoretical discovery, guiding us from known observables to previously unanticipated analytical representations of physical systems.

\acknowledgments

This work was supported in part by the Ginpu Fund (2026) of the Graduate School of Science, Kyoto University (S.N.), JSPS KAKENHI Grant Numbers JP25KJ1927 (S.N.), JP22H05111 (N.T.), JP25K07282 (N.T.), JP22H05111 (K.H.), JP22H05115 (K.H., T.Y.), JP25K17390 (T.Y.), JST SPRING Grant Number JPMJSP2110 (T.S.), JST ARiSE Japan Grant Number JPMJAR2633 (K.H.).

\appendix

\section{Analytical results and proofs}
\label{app:proofs}

This appendix contains the proofs that are not given in \secref{sec:nnft}, the
exact single-layer solutions for periodic activations with their proofs, and
the analysis of the square-wave solution used in \secref{sec:comparison}. It is
organized as follows.

Appendix~\ref{app:rp} collects general statements on reflection positivity (RP).
Full RP excludes stationary fields with regular, nonconstant trajectories, which
gives Corollary~\ref{cor:finite_network_rp} (Appendix~\ref{app:proof_finite_rp}).
For reflection-invariant Gaussian fields, full RP reduces to two-point RP, which gives
Proposition~\ref{prop:gaussian_limit_rp} (Appendix~\ref{app:proof_gaussian_rp}).
On a finite interval, two-point RP forces a cusp at zero separation
(Theorem~\ref{thm:gaussian_rp_cusp}, Appendix~\ref{app:proof_cusp}); the proofs
for monotone activations and for bounded frequencies use this theorem.

The remaining appendices treat specific networks.
\begin{itemize}
\item Appendix~\ref{app:periodic} is about single-layer networks with
  periodic activations. It explains why, among the activations of
  \secref{sec:numerical}, only the periodic ones allow a nonconstant
  stationary covariance on the whole time axis
  (Appendix~\ref{app:proof_wiener}). It gives the exact parameter laws for
  the oscillator (Theorem~\ref{thm:uniqueness_and_moebius},
  Appendix~\ref{app:proof_uniqueness}). It proves
  Proposition~\ref{prop:short_distance} on short distances, together with the
  error made by truncating the Cauchy law
  (Appendix~\ref{app:proof_short_distance}).
\item Appendix~\ref{sec43:app_square_tail} studies the sign and the tail of
  the exact square-wave solution.
\item Appendix~\ref{app:mono_deep} proves Theorem~\ref{thm:mono_nogo} on
  monotone activations and Theorem~\ref{thm:deep_unified}(3) on the
  infinite-width limit of deeper networks.
\item Appendix~\ref{app:proof_bounded_freq} proves
  Theorem~\ref{thm:bounded_freq_nogo} and Corollary~\ref{cor:bounded_freq_rp}
  on bounded frequencies.
\item Appendix~\ref{app:proof_clustering} derives the connected four-point
  function at depth one, which enters the trade-off (T3) of
  \secref{sec:finiteN_tradeoffs}.
\end{itemize}

\subsection{Reflection positivity}
\label{app:rp}

\subsubsection{Full reflection positivity and regular trajectories}
\label{app:proof_finite_rp}

The following theorem uses only stationarity and full RP. It places no
independence or moment conditions on the parameters.

\begin{mathmodule}{Definition (Regularity of a trajectory)}
A trajectory is \emph{locally absolutely continuous} if, on each bounded
interval, its derivative exists almost everywhere, is integrable, and
recovers every increment,
\[
    x(v)-x(u)=\int_u^v x'(t)\,\mathrm{d}t .
\]
Here \emph{almost everywhere} allows an exceptional set of times of
total length zero. An event holds \emph{almost surely} if its
probability is one.
\end{mathmodule}

For example, integrating the slope of $x(t)=|t|$ recovers every increment
even though $x'(0)$ is undefined. Joint measurability in the theorem
allows us to integrate over both time and parameter draws.

\begin{theorem}[Trajectory obstruction to full RP]
\label{thm:finite_rp_nogo}
Let $x(t)$ be a jointly measurable, stationary real field on $\mathbb R$
satisfying full RP. If almost every trajectory is locally absolutely
continuous, then almost every trajectory is constant.
\end{theorem}

\begin{proof}
Reflection reverses the sign of a slope. To use this fact with a bounded
observable~\cite{Ferko:2025ogz}, take $h>0$ and set
\[
    F_h[x]=\tanh\!\left(\frac{x(2h)-x(h)}{h}\right).
\]
By stationarity, the RP inequality holds about every fixed time $a$.
Writing $x_a(t)=x(a+t)$, we integrate it over $-L\le a\le L$.
Wherever $x'(a)$ exists, $F_h[x_a]$ and $F_h[\theta x_a]$ tend to
$\tanh x'(a)$ and $-\tanh x'(a)$, respectively. Both are bounded by
one in absolute value. Fubini's theorem and bounded convergence give
\[
  0\le\lim_{h\downarrow0}\int_{-L}^L
       \Ebb\!\left[F_h[\theta x_a]F_h[x_a]\right]\mathrm{d}a
    =-\Ebb\!\left[\int_{-L}^L\tanh^2 x'(a)\,\mathrm{d}a\right].
\]
Taking $L=1,2,\ldots$ shows that on almost every trajectory the derivative
vanishes almost everywhere on $\mathbb R$. Absolute continuity then
makes every increment zero.
\end{proof}

A related result is Prop.~3.1 of Ref.~\cite{Ferko:2025ogz}. It concerns networks
that satisfy RP about every time by a particular mechanism, in which separate
parameters control the two sides of the reflection. Such a network cannot be an
analytic function of $t$ at any point. Theorem~\ref{thm:finite_rp_nogo} assumes
no particular mechanism.

\begin{mathmodule}{Definition (Local Lipschitz continuity)}
A function $f$ is locally Lipschitz if, on each bounded interval, some
finite $M$ satisfies $|f(u)-f(v)|\le M|u-v|$ for all $u,v$ in that
interval. The constant may depend on the interval.
\end{mathmodule}

\begin{proof}[Proof of Corollary~\ref{cor:finite_network_rp}]
Each activation in the corollary is locally Lipschitz. On a bounded
time interval the inputs to the first layer are bounded affine functions.
For each fixed parameter draw, taking finite linear combinations and
applying a locally Lipschitz function preserves boundedness and Lipschitz
continuity there. Induction through the layers gives a locally Lipschitz
trajectory, hence a locally absolutely continuous one.
Theorem~\ref{thm:finite_rp_nogo} applies.
\end{proof}

\subsubsection{Gaussian fields}
\label{app:proof_gaussian_rp}

For a reflection-invariant Gaussian field, such as a stationary infinite-width limit in
Theorem~\ref{thm:deep_unified}(3), the covariance determines whether full RP
holds: full RP is then no stronger than two-point RP. This is a known
result~\cite[Lemma~3.1]{Bailleul:2023wlq}; we give a proof for completeness.

\begin{mathmodule}{Definition (Gaussian fields and reflection invariance)}
A real field is \emph{Gaussian} if every finite real linear combination
of its field values has a normal probability distribution, allowing
zero variance. It is \emph{reflection invariant} if the joint probability
distribution of the field values at any list of times is unchanged when
all times are reflected about zero.
\end{mathmodule}

\begin{theorem}[Full RP of Gaussian fields]
\label{thm:gaussian_rp}
For a reflection-invariant Gaussian field, full RP is equivalent to
two-point RP.
\end{theorem}

\begin{proof}
For a reflection-invariant field the means at $t$ and $-t$ agree.
Apply full RP to a linear combination of centered field values,
first clipping each centered value to $[-M,M]$. Finite second moments
allow $M\to\infty$ by convergence in mean square. The resulting
inequality is two-point RP.

Conversely, suppose the field is Gaussian and satisfies two-point RP.
Let $Y_j[x]$ be real linear combinations of centered field values at
positive times. Set
\[
    R_{jk}=\Ebb[Y_j[\theta x]Y_k[x]],\qquad
    F_j[x]=\exp\!\left(\ri Y_j[x]+\tfrac12\Ebb[Y_j[x]^2]\right).
\]
Two-point RP makes $R$ positive semidefinite. Reflection invariance
gives equal variances at the two signs of time. Using the Gaussian
characteristic function for $Y_k[x]-Y_j[\theta x]$ gives
\[
    \Ebb\!\left[\overline{F_j[\theta x]}F_k[x]\right]=e^{R_{jk}} .
\]
The matrix with entries $e^{R_{jk}}$ is positive semidefinite.
Indeed, each matrix with entries $(R_{jk})^n$ for $n\ge1$ is positive
semidefinite by the Schur product theorem, and the constant term in
the exponential series is the matrix of ones. This proves
Eq.~\eqref{eq:full_rp_def} for every finite complex linear combination of exponentials
$e^{\ri Y[x]}$ with $Y[x]$ a real linear combination of field values at
positive times.

It remains to pass to a general observable $F[x]=F_0(x(t_1),\ldots,x(t_r))$
with $F_0$ bounded and measurable. By reflection invariance,
$X_+=(x(t_1),\ldots,x(t_r))$ and $X_-=(x(-t_1),\ldots,x(-t_r))$ have the same
probability distribution $\mu$. The functions $y\mapsto e^{\ri u\cdot y}$,
$u\in\mathbb R^r$, span a dense subspace of $L^2(\mu)$: if $h\in L^2(\mu)$ is
orthogonal to all of them, the finite complex measure $h\,\mathrm d\mu$ has
zero Fourier transform, so $h=0$ almost everywhere with respect to $\mu$.
Hence there are finite sums $p_n$ of these exponentials with
$\Ebb[|p_n(X_\pm)-F_0(X_\pm)|^2]\to0$ for both signs, and by the
Cauchy--Schwarz inequality
\[
   \Ebb\!\left[\overline{F_0(X_-)}F_0(X_+)\right]
   =\lim_{n\to\infty}\Ebb\!\left[\overline{p_n(X_-)}p_n(X_+)\right]\ge0 .
\]
\end{proof}

\begin{proof}[Proof of Proposition~\ref{prop:gaussian_limit_rp}]
For a stationary real field, the mean is constant and the covariance
is unchanged by simultaneous time reflection. These quantities determine
every joint probability distribution of a Gaussian field. Thus the field
is reflection invariant and Theorem~\ref{thm:gaussian_rp} applies.
\end{proof}

On the whole time axis, two-point RP has a classical spectral form, the
K\"all\'en--Lehmann representation: a continuous stationary covariance
$g(t-s)$ on $\mathbb R$ satisfies two-point RP if and only if
\begin{equation}
    g(\tau)=\int_{[0,\infty)} e^{-E|\tau|}\,\rho(\mathrm{d}E),
    \qquad \rho([0,\infty))=g(0)<\infty ,
    \label{eq:KL_laplace}
\end{equation}
for a nonnegative measure $\rho$, which is then
unique~\cite{Widder:1946,Jorgensen:2016rp,Jorgensen:2016sigma,Neeb:2018rp}.
Here $\rho(\mathrm{d}E)$ is the weight of states with energies near $E$. For
example, in the setting of Eq.~\eqref{eq:harmonic_sum_g}, two-point RP holds
whenever $Q_{\mathrm{sym}}$ is a mixture of centered Cauchy laws, because a
component of scale $\lambda$ contributes $h_k\,e^{-2\pi k\lambda|\tau|}$ with
$h_k\ge0$ to the $k$th harmonic.

\begin{mathmodule}{Example (One energy level)}
In the cosine--Cauchy example of \secref{sec:nnft_finiteN}, fix any finite
list of times $t_1,\ldots,t_r$. As $N\to\infty$, the joint probability
distribution of $x(t_1),\ldots,x(t_r)$ converges to that of a
Gaussian field with zero mean and covariance $\tfrac12 e^{-|t-s|}$.
This field satisfies full RP. Its total spectral weight in
Eq.~\eqref{eq:KL_laplace} is $1/2$, all at $E=1$.
\end{mathmodule}

The multivariate central limit theorem applies to the independent,
bounded contributions of the units at the fixed observation times.

\subsubsection{Two-point reflection positivity on a finite interval}
\label{app:proof_cusp}

Equation~\eqref{eq:KL_laplace} characterizes two-point RP on the whole time
axis. The fits of \secref{sec:numerical} live on a finite window, so we also
need the version on an interval $I_L=[-L,L]$. Let $x(t)$, $t\in I_L$, have
finite second moments and a stationary covariance
$K(t,s)=k(t-s)$. Two-point RP on $I_L$ requires the matrix
$[K(-t_i,t_j)]=[k(t_i+t_j)]$ to be positive semidefinite for every finite
list of times $t_i\in(0,L]$.

Parts of the following theorem are known. On the whole time axis, the cusp
follows directly from Eq.~\eqref{eq:KL_laplace}. That two-point RP makes the
two-point function convex in Euclidean time is used for $d\ge2$ in
Ref.~\cite[App.~A]{Harvey:2026iqd}. The log-convexity in (1) is a general
property of exponentially convex functions~\cite[Cor.~2]{Anwar:2010exp}; in
lattice field theory, it means that the effective mass does not increase with
the time separation~\cite{Cucchieri:2004pos}.

\begin{theorem}[Two-point RP on an interval and the cusp]
\label{thm:gaussian_rp_cusp}
Let $k$ be continuous and even on $[-2L,2L]$. Suppose that the covariance
$K(t,s)=k(t-s)$ is positive semidefinite on $I_L$ and satisfies two-point RP
on $I_L$.
\begin{enumerate}
\item Either $k\equiv0$ on $[0,2L]$, or $k>0$ on $[0,2L]$ and $\log k$ is
    convex there. In particular $k$ is convex on $[0,2L]$. Moreover
    $k(\tau)=\int_{\mathbb R}e^{-E\tau}\rho(\mathrm dE)$ for $0<\tau<2L$ with a
    nonnegative measure $\rho$~\cite[Thm.~3.2]{Jorgensen:2016rp}. Unlike
    Eq.~\eqref{eq:KL_laplace}, $\rho$ may charge $E<0$.
\item (Cusp.) The right derivative $k'(0^+)$ exists in $[-\infty,0]$, and
    $k'(0^+)<0$ unless $k$ is constant on $[0,2L]$. In particular, if $f$ is
    Lipschitz and the parameters are bounded as in
    Eq.~\eqref{eq:compact_support}, a field of the
    form~\eqref{eq:arch_layer1}--\eqref{eq:arch_out} with a nonconstant
    stationary covariance violates two-point RP on $I_L$, at any $D$ and $N$.
\end{enumerate}
\end{theorem}

\begin{proof}
(1) The $1\times1$ and $2\times2$ minors of $[k(t_i+t_j)]$ with
$t_i\in\{a,b\}\subset(0,L]$ give $k(2a)\ge0$ and
$k(2a)k(2b)\ge k(a+b)^2$. Thus $k\ge0$ on $(0,2L]$ and
$k(u)k(v)\ge k(\tfrac{u+v}{2})^2$ for $u,v\in(0,2L]$. If $k(u_0)=0$ for some
$u_0$, the last inequality forces $k=0$ at the midpoint of $u_0$ and any
other point; repeating, $k$ vanishes on a dense set and hence, by continuity,
on $[0,2L]$. Otherwise $k>0$ on $(0,2L]$, and $k(0)\ge|k(\tau)|$ (a $2\times2$
minor of $K$ on $I_L$) gives $k(0)>0$. Then $\log k$ is midpoint convex and
continuous, hence convex, on $[0,2L]$; a log-convex function is convex. For
the Laplace form, set $\varphi(u)=k(u)$ for $u\in(0,2L)$. The kernel
$\varphi(\tfrac{u+v}{2})=k(t_i+t_j)$ with $u=2t_i$, $v=2t_j$ is positive
semidefinite, which is the hypothesis of Theorem~3.2 of
Ref.~\cite{Jorgensen:2016rp}, a result going back to Widder.

(2) A convex function on $[0,2L]$ has a right derivative at $0$ with values
in $[-\infty,\infty)$, and its right derivative is nondecreasing. If
$k'(0^+)\ge0$, then $k$ is nondecreasing on $[0,2L]$. Since
$|k(\tau)|\le k(0)$, $k$ is then constant. Hence $k'(0^+)\le0$, with
equality only for constant $k$.

For the last statement, under Eq.~\eqref{eq:compact_support} each $x_1^{(i)}$ is Lipschitz in
$t$ with constant at most $A_{\max}\Lip(f)B_{\max}$, and by induction each
$x_\ell^{(i)}$ and $x$ are Lipschitz with a deterministic constant $c_x$
that depends on $N$ and $D$. The mean $\bar x(t)=\Ebb[x(t)]$ is then Lipschitz
with the same constant, so the centered field $\tilde x=x-\bar x$ is Lipschitz
with constant $2c_x$. Stationarity of the covariance gives
$k(0)-k(h)=\tfrac12\Ebb[(\tilde x(t+h)-\tilde x(t))^2]\le2c_x^2h^2$.
Hence $k'(0^+)=0$, and $k$ is constant.
\end{proof}

\subsection{Single-layer networks with periodic activations}
\label{app:periodic}

\subsubsection{Why periodic activations: stationary covariance on the whole time axis}
\label{app:proof_wiener}

Which activations can give a nonconstant stationary covariance on the whole
time axis? Consider the network at $D=1$ with independent, identically distributed units,
$\Ebb[A_1f(B_1t+C_1)]=0$ at every $t$ and $\Ebb[A_1^2]<\infty$. The three
parameters of a unit may be dependent. The two-point function is then
\[
    \GNN(t,s)=\int f(Bt+C)f(Bs+C)\,\mathrm{d}\mu_{\mathrm{eff}}(B,C),
\]
where the amplitude-weighted measure $\mu_{\mathrm{eff}}$ introduced after
Eq.~\eqref{eq:2pt_D1_exact} has total mass $\Ebb[A_1^2]$. What matters is the
time average of the activation, its Wiener autocorrelation~\cite{Wiener:1930gha}
\begin{equation}
    A_f(r)=\lim_{T\to\infty}\frac{1}{2T}
                 \int_{-T}^T f(z)f(z+r)\,\mathrm{d}z ,
    \label{eq:wiener_autocorr}
\end{equation}
where the limit exists.

\begin{proposition}[Stationary covariance at depth one]
\label{prop:stationarity_mechanisms}
In this setting, suppose that $\GNN(t,s)=g(t-s)$ is finite for all
$t,s\in\mathbb R$.
\begin{enumerate}
\item If $f$ is bounded and $A_f(r)$ exists for every $r$, then
\[
    g(\tau)=\int_{B=0}f(C)^2\,\mathrm{d}\mu_{\mathrm{eff}}
            +\int_{B\ne0} A_f(B\tau)\,\mathrm{d}\mu_{\mathrm{eff}} .
\]
\item If $f$ is bounded and has finite limits at both ends of the real line,
$g$ is constant.
\item If $|f(z)|\to\infty$ as $z\to+\infty$ or as $z\to-\infty$, then
$A_1B_1=0$ almost surely, and $g$ is constant.
\end{enumerate}
\end{proposition}

\begin{proof}
(1) Stationarity lets us average over $t$ without changing the covariance,
\[
   g(\tau)=\int\left[\frac{1}{2T}\int_{-T}^T
     f(Bt+C)f(Bt+C+B\tau)\,\mathrm{d}t\right]\mathrm{d}\mu_{\mathrm{eff}}.
\]
At $B=0$ the bracket equals $f(C)^2$. Otherwise $z=Bt+C$ turns it into an
average over $[C-|B|T,C+|B|T]$. Shifting this interval back to the origin
changes the average by a quantity that tends to zero, since $f$ is bounded, so
the bracket tends to $A_f(B\tau)$. Dominated convergence theorem is applied because
$\mu_{\mathrm{eff}}$ has finite mass.
(2) If $f(z)\to f_\pm$ as $z\to\pm\infty$, the two halves of the time average
give $A_f(r)=(f_+^2+f_-^2)/2$ for every $r$, and (1) applies.
(3) At equal times, $\Ebb[A_1^2f(B_1t+C_1)^2]=g(0)$ for every $t$. Adding the
values at $t=n$ and $t=-n$ gives
\[
    \Ebb\bigl[A_1^2f(B_1n+C_1)^2+A_1^2f(-B_1n+C_1)^2\bigr]=2g(0)
    \qquad(n=1,2,\ldots).
\]
Where $A_1B_1\ne0$, one of the two arguments tends to the end at which $|f|$
diverges, so the sum tends to infinity as $n\to\infty$. By Fatou's lemma this
event has probability zero. Hence $A_1f(B_1t+C_1)$ does not depend on $t$, and
$g$ is constant.
\end{proof}

Item (2) covers the step and sigmoid functions and the three wave packets of
\secref{sec:numerical}, and item (3) covers ReLU and GeLU. For the periodic
activations of \secref{sec:numerical}, by contrast, $A_f$ is the autocorrelation over one period,
which is not constant. If the phases are uniform and independent of $(A_1,B_1)$, the formula in (1) is, up to
normalization, the integral over frequencies in Eq.~\eqref{eq:harmonic_sum_g}; such phases also
make the covariance stationary (Proposition~\ref{prop:uniform_phases}). The
proposition concerns the whole time axis; by itself it does not restrict a fit
on a finite window.

\subsubsection{Exact parameter laws for the oscillator}
\label{app:proof_uniqueness}

We solve Eq.~\eqref{eq:harmonic_sum_g} with $g(\tau)=e^{-m|\tau|}$, for a
general mass $m>0$, for the cosine, triangle and square waves. Let
$\gamma_\lambda(b)=\lambda/[\pi(b^2+\lambda^2)]$ be the centered Cauchy
density, whose cosine transform is $e^{-2\pi\lambda|\tau|}$.

\begin{theorem}[Single-layer solutions for periodic activations]
\label{thm:uniqueness_and_moebius}
In the setting of Eq.~\eqref{eq:harmonic_sum_g}, let the target be
$g(\tau)=e^{-m|\tau|}$ with $m>0$.
\begin{enumerate}
\item (Uniqueness.) If $h_1>1/2$, exactly one finite signed symmetric measure solves
    Eq.~\eqref{eq:harmonic_sum_g} on $\mathbb R$, namely
    $Q_{\mathrm{sym}}=\sum_{n\ge1}\beta_n\,\gamma_{nm/(2\pi)}(b)\,\mathrm db$,
    where $\beta$ is the Dirichlet inverse of $h$
    ($\sum_{nk=j}\beta_nh_k=\delta_{j,1}$) and $\sum_n|\beta_n|<\infty$.
    An exact parameter law exists if and only if this measure is
    nonnegative.
\item (Explicit solutions.)
    \begin{enumerate}
    \item (Cosine and triangle wave.) For the cosine, $\beta_n=\delta_{n,1}$ and
    $Q_{\mathrm{sym}}=\gamma_{m/(2\pi)}$ agrees at $m=1$ with the frequency law in
    Eq.~\eqref{eq:review_cosine_densities}, with standard Cauchy angular frequency
    $2\pi B_1$~\cite[Eqs.~(31)--(32)]{Halverson:2021aot}. For the triangle wave,
    $h_k=96/(\pi^4k^4)$ for odd $k$, and the solution is the M\"obius series
    \begin{equation}
        q_{\mathrm{tri}}(b) = \frac{\pi^4}{96} \sum_{\text{\rm odd } n \ge 1} \frac{\mu(n)}{n^4}\, \gamma_{n m/(2\pi)}(b),
        \label{eq:moebius_triangle}
    \end{equation}
    with the number-theoretic M\"obius function $\mu$. It is positive:
    \begin{equation}
        q_{\mathrm{tri}}(b) \ge \frac{\pi^4}{96}\!\left(2 - \frac{7}{8}\zeta(3)\right) \gamma_{m/(2\pi)}(b) \approx 0.9621\, \gamma_{m/(2\pi)}(b) .
        \label{eq:moebius_triangle_pos}
    \end{equation}
    \item (Square wave.) For the square wave, $h_k=8/(\pi^2k^2)$ for odd $k$, and the
    solution is
    \begin{equation}
        q_{\mathrm{sq}}(b) = \frac{\pi^2}{8} \sum_{\text{\rm odd } n \ge 1} \frac{\mu(n)}{n^2}\, \gamma_{n m/(2\pi)}(b) .
        \label{eq:moebius_square}
    \end{equation}
    By Proposition~\ref{sec43:prop_negative} and scaling, $q_{\mathrm{sq}}$ takes negative values at arbitrarily large $|b|$. At
    $m=1$, by the numerical evaluation and the asymptotic estimate described in
    \secref{sec:comparison} and Appendix~\ref{sec43:app_square_tail}, $q_{\mathrm{sq}}$ remains positive for
    $|b|\lesssim10^{18}$, and its sign oscillates at larger $|b|$; for general
    $m$ the same holds in the variable $b/m$.
    \item (Finite windows.) On a finite window the solution is not unique.
    For $f=\cos(2\pi x)$ and every $T<\infty$, there are infinitely many
    smooth probability densities $q\neq\gamma_{m/(2\pi)}$ with
    $\psi_q(\tau)=e^{-m|\tau|}$ for all $|\tau|\le T$.
    \end{enumerate}
\end{enumerate}
\end{theorem}

Throughout, $a\equiv m/(2\pi)$, and $\gamma_{na}$ has cosine transform
$e^{-nm|\tau|}$.

\begin{proof}[Proof of Theorem~\ref{thm:uniqueness_and_moebius}]
(1) \emph{Existence.} Absolutely summable sequences on $\{1,2,\dots\}$ form a
commutative Banach algebra under Dirichlet convolution
$(u*v)_j=\sum_{nk=j}u_nv_k$, with unit $\delta_{\cdot,1}$, since
$\|u*v\|_1\le\|u\|_1\|v\|_1$. Write $h=h_1(\delta_{\cdot,1}-r)$ with $r_1=0$
and $r_k=-h_k/h_1$ for $k\ge2$. Then $\|r\|_1=(1-h_1)/h_1<1$, so
$\beta=h_1^{-1}\sum_{j\ge0}r^{*j}$ converges absolutely and $\beta*h=\delta_{\cdot,1}$.
The measure $Q=\sum_n\beta_n\gamma_{na}\,\mathrm db$ is finite, and
$\psi_Q(\tau)=\sum_n\beta_ne^{-nm|\tau|}$. By absolute convergence,
\[
    \sum_kh_k\psi_Q(k\tau)=\sum_{j\ge1}(h*\beta)_j\,e^{-jm|\tau|}=e^{-m|\tau|}.
\]

\emph{Uniqueness.} Let $\Delta$ be a finite signed symmetric measure with
$\sum_kh_k\psi_\Delta(k\tau)=0$ for all $\tau$. Let $S_k\Delta$ be the image of
$\Delta$ under $b\mapsto kb$, so that $\psi_\Delta(k\tau)=\psi_{S_k\Delta}(\tau)$.
The finite symmetric measure $\sum_kh_kS_k\Delta$ has vanishing cosine
transform and is therefore zero. At $b=0$ this gives $\Delta(\{0\})=0$. Let
$\nu$ be the image of $\Delta$ restricted to $(0,\infty)$ under $b\mapsto\log b$.
Then $\sum_kh_k\nu(\,\cdot-\log k)=0$, and its Fourier transform is
$\hat\nu(\xi)H(\xi)=0$ with $H(\xi)=\sum_kh_ke^{-\ri\xi\log k}$. Since
$|H(\xi)|\ge h_1-\sum_{k\ge2}h_k=2h_1-1>0$, $\hat\nu\equiv0$. Hence $\nu=0$,
and $\Delta=0$ by symmetry.

If a parameter law reproduces the target, its $Q_{\mathrm{sym}}$ is a
probability measure that solves Eq.~\eqref{eq:harmonic_sum_g}, so it equals
$Q$, and $Q\ge0$. Conversely, if $Q\ge0$, it is a probability measure (set
$\tau=0$), and $B_1\sim Q$, $A_1=\pm1$ and a uniform phase reproduce the
target.

(2a) For the cosine, $h=\delta_{\cdot,1}=\beta$. For the triangle wave, both
$h$ and $\beta_n=\tfrac{\pi^4}{96}\mu(n)n^{-4}$ live on odd integers, and
$(h*\beta)_j=j^{-4}\sum_{n\mid j}\mu(n)=\delta_{j,1}$ for odd $j$. For the
lower bound, note that for every $n\ge1$
\[
    0<\frac{\gamma_{na}(b)}{\gamma_a(b)}=\frac{n(b^2+a^2)}{b^2+n^2a^2}\le n .
\]
Hence
\[
    q_{\mathrm{tri}}(b)\ge\frac{\pi^4}{96}\Bigl(1-\sum_{\text{\rm odd }n\ge3}\frac{n}{n^4}\Bigr)\gamma_a(b)
    =\frac{\pi^4}{96}\Bigl(2-\frac78\zeta(3)\Bigr)\gamma_a(b),
\]
using $\sum_{\text{\rm odd }n\ge1}n^{-3}=\tfrac78\zeta(3)$.

(2b) For the square wave, $h$ and $\beta_n=\tfrac{\pi^2}{8}\mu(n)n^{-2}$ live on
odd integers, and $(h*\beta)_j=j^{-2}\sum_{n\mid j}\mu(n)=\delta_{j,1}$ for
odd $j$ by the M\"obius identity $\sum_{n\mid j}\mu(n)=\delta_{j,1}$; moreover
$\sum_n|\beta_n|\le\tfrac{\pi^2}{8}\sum_{\text{\rm odd }n}n^{-2}=\pi^4/64$. Since
$h_1=8/\pi^2>1/2$, item (1) identifies $q_{\mathrm{sq}}$ of Eq.~\eqref{eq:moebius_square} as the
unique solution. The statement on the sign of $q_{\mathrm{sq}}$ in item
(2b) follows from Proposition~\ref{sec43:prop_negative} and $q_{\mathrm{sq}}^{(m)}(b)=m^{-1}q_{\mathrm{sq}}^{(1)}(b/m)$.

(2c) Fix $T<\infty$ and a nonzero, real, even $\chi\in C_c^\infty(\mathbb R)$
supported in $|\tau|>T$. Its Fourier transform
$\hat\chi(b)=\int e^{-2\pi\ri b\tau}\chi(\tau)\,\mathrm d\tau$ is a real, even
Schwartz function with $\int\hat\chi=\chi(0)=0$, so
$M=\sup_b|\hat\chi(b)|/\gamma_a(b)<\infty$. For $0<|\epsilon|<1/M$,
$q_\epsilon=\gamma_a+\epsilon\hat\chi$ is a smooth probability density with
$\psi_{q_\epsilon}(\tau)=e^{-m|\tau|}+\epsilon\chi(\tau)$, which equals
$e^{-m|\tau|}$ for $|\tau|\le T$.
\end{proof}

\subsubsection{Short distances and the truncated Cauchy law}
\label{app:proof_short_distance}

\begin{proof}[Proof of Proposition~\ref{prop:short_distance}]
By Eq.~\eqref{eq:harmonic_sum_g}, $1-g(\tau)=\int[1-\hat R(b\tau)]\,Q_{\mathrm{sym}}(\mathrm db)$
with $\hat R=R_f/R_f(0)$, and
$1-\hat R(u)=\|f(\cdot+u)-f\|^2/(2R_f(0))$, the norm being that of
$L^2$ over one period.
(1) For Lipschitz $f$ this is at most $\Lip(f)^2u^2/(2R_f(0))$.
(2) Let $|f'|\le M$ between the jumps and let $d$ be the smallest distance
between jumps. For $0<u<d$, the interval $(x,x+u]$ contains at most one jump;
if it contains the jump $J_r$, then $f(x+u)-f(x)=J_r+O(Mu)$, and otherwise
$|f(x+u)-f(x)|\le Mu$. Hence $\|f(\cdot+u)-f\|^2=u\sum_rJ_r^2+O(u^2)$, that
is, $1-\hat R(u)=c_f|u|+O(u^2)$. The same bound holds for $|u|\ge d$, where
both $1-\hat R$ and $c_f|u|$ are $O(u^2)$. Integrating against
$Q_{\mathrm{sym}}$ gives the claim. The square wave has two jumps of size $2$
and $R_f(0)=1$; the sawtooth wave has one jump of size $2$ and
$R_f(0)=1/3$. For the square wave $\hat R(u)=1-4|u|$ exactly for
$|u|\le1/2$; if $|B_1|\le B_{\max}$ and $|\tau|\le1/(2B_{\max})$, every
$|b\tau|\le1/2$ on the support of $Q_{\mathrm{sym}}$, and the relation is exact.
\end{proof}

\paragraph{Truncated Cauchy law.}
Under Eq.~\eqref{eq:compact_support} the exact law for the cosine,
item~(2a) of Theorem~\ref{thm:uniqueness_and_moebius}, has to be truncated.
Truncating it to $|B_1|\le B_{\max}$ and renormalizing,
\begin{equation}
    P_{B_1}(B)=\frac{\pi}{\arctan\Lambda}\,\frac{1}{(2\pi B)^2+1}\quad(|B|\le B_{\max}),
    \qquad \Lambda\equiv2\pi B_{\max},
    \label{eq:Halv_PB}
\end{equation}
with $\VEV{A_1^2}_P=\tfrac2\pi\arctan\Lambda$ ($=0.99493$ for $B_{\max}=20$),
gives at $m=1$, for $\tau>0$,
\begin{equation}
    \begin{aligned}
    \GNN(\tau)-\tfrac12e^{-\tau}
    &=\frac{\sin\Lambda\tau}{\pi(\Lambda^2+1)\,\tau}
    -\frac{2\Lambda\cos\Lambda\tau}{\pi(\Lambda^2+1)^2\,\tau^2}
    +O\bigl(\Lambda^{-4}\tau^{-3}\bigr),\\
    \GNN(0)-\tfrac12&=-\frac1\pi\arctan\frac1\Lambda .
    \end{aligned}
    \label{eq:Halv_gibbs}
\end{equation}
The error oscillates at the cutoff frequency and decays only like
$1/\tau$, and at $\tau\lesssim1/\Lambda$ the cusp is rounded off:
$\GNN$ is smooth and even in $\tau$, so $g'(0^+)=0$ for
$g=\GNN/\GNN(0)$, as Proposition~\ref{prop:short_distance}(1) requires.

To derive Eq.~\eqref{eq:Halv_gibbs}, note that
$\GNN(\tau)=\tfrac1\pi\int_0^\Lambda\cos(\omega\tau)(1+\omega^2)^{-1}\mathrm d\omega
=\tfrac12e^{-\tau}-\tfrac1\pi\int_\Lambda^\infty\cos(\omega\tau)(1+\omega^2)^{-1}\mathrm d\omega$.
Integrating the last integral by parts three times, with
$w(\omega)=(1+\omega^2)^{-1}$, gives
$-w(\Lambda)\sin(\Lambda\tau)/\tau-w'(\Lambda)\cos(\Lambda\tau)/\tau^2+O(w''(\Lambda)/\tau^3)$,
and $w'(\Lambda)=-2\Lambda/(1+\Lambda^2)^2$, $w''(\Lambda)=O(\Lambda^{-4})$.
At $\tau=0$ the omitted tail is $\tfrac1\pi\int_\Lambda^\infty w=\tfrac1\pi\arctan(1/\Lambda)$.

\subsection{Sign and tail of the square-wave solution}
\label{sec43:app_square_tail}

The weights $\frac{\pi^2}{8}\mu(n)/n^2$ in the density $q_{\mathrm{sq}}$ of the square-wave solution, Eq.~\eqref{sec43:eq_qsq}, have both signs.
The sign of $q_{\mathrm{sq}}$ and its decay at large $|b|$ are therefore decided by cancellations and cannot be read off term by term.
Here we set $m=1$, as in \secref{sec:comparison}, and prove that $q_{\mathrm{sq}}$ takes negative values at arbitrarily large $|b|$.
We then derive the tail in Eq.~\eqref{sec43:eq_tail}, estimate where the first negative values occur (a numerical estimate, not a theorem), and bound the decay beyond that point (the upper bound assumes the Riemann hypothesis).

All results follow from the Mellin transform of $q_{\mathrm{sq}}$, i.e.\ its absolute moments,
\begin{equation}
    \mathcal{M}(z) \equiv \int_{\mathbb{R}} |b|^{z}\, q_{\mathrm{sq}}(b)\,\mathrm{d}b
    = \frac{\pi^2}{8}\,\frac{(2\pi)^{-z}}{\cos(\pi z/2)\,\bigl(1-2^{z-2}\bigr)\,\zeta(2-z)}
    \qquad (-1 < \re z < 1),
    \label{sec43:eq_mellin}
\end{equation}
where $\zeta$ is the Riemann zeta function.
The second equality follows by integrating Eq.~\eqref{sec43:eq_qsq} term by term with $\int_{\mathbb{R}} |b|^{z}\gamma_\lambda(b)\,\mathrm{d}b = \lambda^{z}/\cos(\pi z/2)$, which is allowed because $\sum_{\text{\rm odd } n\ge 1} n^{\re z-2} < \infty$ for $\re z<1$, and by using $\sum_{\text{\rm odd } n\ge 1}\mu(n)\,n^{-w} = \bigl[(1-2^{-w})\zeta(w)\bigr]^{-1}$ ($\re w>1$) at $w=2-z$.
The right-hand side is meromorphic on $\mathbb{C}$ and is also denoted by $\mathcal{M}(z)$.
We write $w_1=\frac12+\ri\,y_1$, $y_1\approx14.13$, for the nontrivial zero of $\zeta$ with the smallest positive imaginary part, and $z_1\equiv2-w_1=\frac32-\ri\,y_1$.

\begin{proposition}[Negative values of the square-wave solution]
\label{sec43:prop_negative}
Let $q_{\mathrm{sq}}$ be the density in Eq.~\eqref{sec43:eq_qsq}.
For every $b_0>0$ there exists $b$ with $|b|>b_0$ and $q_{\mathrm{sq}}(b)<0$.
\end{proposition}

\begin{proof}
The $n$-th term of Eq.~\eqref{sec43:eq_qsq} is continuous and bounded by $\frac{\pi^2}{4}n^{-3}$, so $q_{\mathrm{sq}}$ is continuous and bounded.
Suppose that $q_{\mathrm{sq}}(b)\ge 0$ for all $|b|\ge b_0$.
We split the integral in Eq.~\eqref{sec43:eq_mellin} at $|b|=b_0$,
\begin{equation}
    \mathcal{M}(z) = \int_{|b|<b_0} |b|^{z}\, q_{\mathrm{sq}}(b)\,\mathrm{d}b + \int_{|b|\ge b_0} |b|^{z}\, q_{\mathrm{sq}}(b)\,\mathrm{d}b
    \qquad (-1 < \re z < 1).
    \label{sec43:eq_mellin_split}
\end{equation}
The first term is analytic for $\re z>-1$, because $q_{\mathrm{sq}}$ is bounded.
Let $\sigma_c$ be the supremum of the real $z$ at which the second term converges; $\sigma_c\ge1$, because the integral in Eq.~\eqref{sec43:eq_mellin} converges for $\re z<1$.
Since $q_{\mathrm{sq}}$ is bounded, continuous and nonnegative on $|b|\ge b_0$, Landau's theorem (Lemma~15.1 of Ref.~\cite{Montgomery:2007}) applies to the second term.
It states that the second term is analytic for $\re z<\sigma_c$ and that, if $\sigma_c$ is finite, it cannot be continued analytically to a neighborhood of $z=\sigma_c$.
By the identity theorem, Eq.~\eqref{sec43:eq_mellin_split} holds in the whole region $-1<\re z<\sigma_c$.
Moreover, $\mathcal{M}$ is analytic at every real point of $0\le z<2$: at $z=1$ the simple zero of $\cos(\pi z/2)$ is cancelled by the simple pole of $\zeta(2-z)$, $1-2^{z-2}>0$ for $z<2$, and $\zeta(w)\neq 0$ for real $w>0$, $w\ne1$.
If $\sigma_c<2$, then $\mathcal{M}$ minus the first term would continue the second term analytically to a neighborhood of $z=\sigma_c$, which Landau's theorem excludes.
Hence $\sigma_c\ge 2$, and $\mathcal{M}$, being the sum of the two terms, is analytic in $-1<\re z<2$.
This contradicts the pole of $\mathcal{M}$ at $z_1$, where the denominator of Eq.~\eqref{sec43:eq_mellin} vanishes, the numerator does not, and $\re z_1=\frac32<2$.
\end{proof}

\medskip

\noindent\emph{Residue expansion and the $|b|^{-3}$ tail.}
Let $0<\kappa<1$. Since $q_{\mathrm{sq}}$ is continuous and $\mathcal{M}(\kappa+\ri t)=O\bigl(e^{-\pi|t|/2}\bigr)$ as $|t|\to\infty$, the Mellin transform in Eq.~\eqref{sec43:eq_mellin} can be inverted: for $b\ne0$,
\begin{equation}
    q_{\mathrm{sq}}(b) = \frac{1}{4\pi\ri}\int_{\kappa-\ri\infty}^{\kappa+\ri\infty} \mathcal{M}(z)\,|b|^{-z-1}\,\mathrm{d}z .
    \label{sec43:eq_inverse_mellin}
\end{equation}
We move the contour to $\re z=\frac52$.
The poles of $\mathcal{M}$ that are crossed are of two kinds.
The zeros of $1-2^{z-2}$, $z=2+2\pi\ri j/\log 2$ ($j\in\mathbb{Z}$), give a term proportional to $|b|^{-3}$ for $j=0$ and, for $j\ne0$, terms of the form $|b|^{-3}$ times a factor oscillating in $\log|b|$.
The points $z=2-w$, where $w$ runs over the nontrivial zeros of $\zeta$, give terms of size $|b|^{-3+\re w}$ oscillating in $\log|b|$ (times powers of $\log|b|$ if $w$ is a multiple zero).
There is no pole at $z=1$ and hence no $|b|^{-2}$ term; this is the counterpart of the identity $\sum_{\text{\rm odd } n\ge 1}\mu(n)/n=0$ (obtained from Theorem~2 of Ref.~\cite{Bordelles:2015} by setting $k=2$ and $m=1$ in the notation of that reference and letting $x\to\infty$).
The shift is justified as follows.
The contour is closed at heights $\pm T_k\to\infty$ with two properties: $|\sin(T_k\log 2)|\ge\frac12$, which keeps $|1-2^{z-2}|>\frac18$ on the horizontal segments, and $|\zeta(\sigma\pm\ri T_k)|>T_k^{-c}$ for $-1\le\sigma\le2$ with a fixed $c>0$.
Such heights exist: the set $|\sin(t\log 2)|\ge\frac12$ contains intervals longer than $1$, and Theorem~9.7 of Ref.~\cite{Titchmarsh:1986} gives a $t$ with the second property in every interval of length $1$.
Since $1/\cos(\pi z/2)=O\bigl(e^{-\pi|\im z|/2}\bigr)$, the horizontal contributions vanish as $k\to\infty$.
On $\re z=\frac52$, the functional equation $\zeta(w)=\chi(w)\,\zeta(1-w)$ with $|\chi(\sigma+\ri t)|\sim(|t|/2\pi)^{1/2-\sigma}$ (Eq.~(4.12.3) of Ref.~\cite{Titchmarsh:1986}) and $|1/\zeta(\frac32+\ri t)|\le\zeta(\frac32)$ give $\mathcal{M}(\frac52+\ri t)=O\bigl(e^{-\pi|t|/2}\bigr)$, so this line contributes $O\bigl(|b|^{-7/2}\bigr)$.
Therefore,
\begin{equation}
    q_{\mathrm{sq}}(b) = -\frac12\lim_{k\to\infty}\sum_{|\im z_*|<T_k}\operatorname*{Res}_{z=z_*}\Bigl[\mathcal{M}(z)\,|b|^{-z-1}\Bigr] + O\bigl(|b|^{-7/2}\bigr)
    \qquad (|b|\to\infty),
    \label{sec43:eq_residue_expansion}
\end{equation}
where $z_*$ runs over the poles with $\kappa<\re z_*<\frac52$.

The only non-oscillating term comes from $z=2$: with $\cos\pi=-1$, $\zeta(0)=-\frac12$ and $1-2^{z-2}\simeq-(z-2)\log 2$, Eq.~\eqref{sec43:eq_mellin} gives $\mathcal{M}(z)\simeq-\frac{1}{16\log 2}\,\frac{1}{z-2}$, which contributes $\frac{1}{32\log 2}|b|^{-3}$.
Among the zeros we keep $w_1$ and $\bar w_1$, since the coefficient of a zero with imaginary part $y$ carries the factor $1/|\cos(\pi z/2)|\approx 2e^{-\pi|y|/2}$.
The zero $w_1$ is known to lie on the critical line $\re w=\frac12$ and to be simple, with $|\zeta'(w_1)|\approx0.79$.
Hence $\mathcal{M}(z)\simeq-R_1/(z-z_1)$ near $z_1$ with
\begin{equation}
    R_1 \equiv \frac{\pi^2}{8}\,\frac{(2\pi)^{-z_1}}{\cos(\pi z_1/2)\,\bigl(1-2^{-w_1}\bigr)\,\zeta'(w_1)} ,
    \qquad |R_1|\approx 2.7\times10^{-11}, \qquad \theta_1\equiv\arg R_1\approx-1.51 ,
    \label{sec43:eq_R1}
\end{equation}
and the poles $z_1$, $\bar z_1$ together contribute $\re\bigl[R_1|b|^{-z_1-1}\bigr]=|R_1|\,|b|^{-5/2}\cos(y_1\log|b|+\theta_1)$.
Keeping these two contributions,
\begin{align}
    q_{\mathrm{sq}}(b) &\simeq \frac{1}{32\log 2}\,|b|^{-3}\left[1+\left(\frac{|b|}{b_*}\right)^{1/2}\cos\bigl(y_1\log|b|+\theta_1\bigr)\right]
    \qquad (|b|\gg1),
    \label{sec43:eq_tail_osc}\\
    b_* &\equiv \bigl(32\log 2\,|R_1|\bigr)^{-2}\approx2.8\times10^{18} ,
    \notag
\end{align}
where $b_*$ is the value of $|b|$ at which the two amplitudes coincide.
For $1\ll|b|\ll10^{18}$ the oscillating term is negligible, which gives Eq.~\eqref{sec43:eq_tail}.
This is not the asymptotic form for $|b|\to\infty$, since the oscillating term in Eq.~\eqref{sec43:eq_tail_osc} dominates for $|b|>b_*$.
Equation~\eqref{sec43:eq_tail_osc} is a truncation of Eq.~\eqref{sec43:eq_residue_expansion}, not a bound.
At $|b|=3\times10^{18}$ we evaluated the neglected terms of the second to twelfth zeros (all numerically simple) and of the poles with $j\ne0$.
The largest amplitudes are $1.7\times10^{-5}$ (second zero) and $8.1\times10^{-7}$ ($j=\pm1$) relative to the $z=2$ term; the zeros beyond the twelfth are not controlled analytically.

\medskip

\noindent\emph{Estimated location of the first negative values.}
The right-hand side of Eq.~\eqref{sec43:eq_tail_osc} is negative if and only if $\cos(y_1\log|b|+\theta_1)<-(b_*/|b|)^{1/2}$.
This requires $|b|>b_*$ and first happens within one period of the cosine, $b_*<|b|<e^{2\pi/y_1}b_*\approx1.56\,b_*$.
Solving the inequality numerically, the first interval on which the right-hand side of Eq.~\eqref{sec43:eq_tail_osc} is negative is $2.99\times10^{18}<|b|<3.11\times10^{18}$.
A numerical evaluation of the integral~\eqref{sec43:eq_inverse_mellin} at $\kappa=\frac12$, which includes the contributions of all poles, confirms $q_{\mathrm{sq}}<0$ at $|b|=3.05\times10^{18}$ and $q_{\mathrm{sq}}>0$ at $|b|=2.98\times10^{18}$ and $3.12\times10^{18}$.
Nevertheless, $b_*$ and this interval are estimates, because the positivity of $q_{\mathrm{sq}}$ at all smaller $|b|$, in particular at all $|b|\lesssim10^{18}$, is not proven.
For $|b|>10^{3}$ it rests on the approximation in Eq.~\eqref{sec43:eq_tail_osc}, and for $|b|\le10^{3}$ on the evaluation at grid points described in \secref{sec:comparison}; neither is a proof.

\medskip

\noindent\emph{Decay beyond $b_*$.}
Because $w_1$ is a simple zero with $\re w_1=\frac12$, the amplitude of the oscillation is bounded from below:
\begin{equation}
    \limsup_{|b|\to\infty}|b|^{5/2}q_{\mathrm{sq}}(b)\ge\frac{|R_1|}{2},
    \qquad
    \liminf_{|b|\to\infty}|b|^{5/2}q_{\mathrm{sq}}(b)\le-\frac{|R_1|}{2} .
    \label{sec43:eq_tail_omega}
\end{equation}
Indeed, if the second inequality failed, there would be $0\le\varrho<\frac12|R_1|$ and $b_0>0$ with $q_{\mathrm{sq}}(b)+\varrho|b|^{-5/2}\ge0$ for $|b|\ge b_0$.
We then set
\begin{align}
    \mathcal{M}_{\varrho}(z)
    &\equiv \int_{|b|\ge b_0} |b|^{z}\,\bigl[q_{\mathrm{sq}}(b)+\varrho|b|^{-5/2}\bigr]\,\mathrm{d}b \notag\\
    &= \mathcal{M}(z) - \int_{|b|<b_0} |b|^{z}\, q_{\mathrm{sq}}(b)\,\mathrm{d}b + \frac{2\varrho\,b_0^{z-3/2}}{\frac32-z}
    \qquad (-1 < \re z < 1).
    \label{sec43:eq_mellin_varrho}
\end{align}
The second line is analytic at every real point of $0\le z<\frac32$.
By Landau's theorem, used as in the proof of Proposition~\ref{sec43:prop_negative}, the integral in the first line therefore converges for $-1<\re z<\frac32$ and equals the second line there.
Its integrand being nonnegative, $\bigl|\mathcal{M}_{\varrho}(z_1-\varepsilon)\bigr|\le\mathcal{M}_{\varrho}(\frac32-\varepsilon)$ for $\varepsilon>0$.
As $\varepsilon\to0^+$, the left-hand side is $|R_1|/\varepsilon+O(1)$ and the right-hand side is $2\varrho/\varepsilon+O(1)$, a contradiction.
The first inequality follows in the same way from $-q_{\mathrm{sq}}$.
By Eq.~\eqref{sec43:eq_tail_omega}, $q_{\mathrm{sq}}$ changes sign at arbitrarily large $|b|$ and is not asymptotic to a multiple of $|b|^{-5/2}$.

For the upper bound we assume the Riemann hypothesis.
Then $\mathcal{M}$ has no pole with $\kappa<\re z<\frac32$, and $1/\zeta(\sigma+\ri t)$ is bounded by any positive power of $|t|$ as $|t|\to\infty$ for every fixed $\sigma>\frac12$ (Theorem~14.2 and Eq.~(14.2.6) of Ref.~\cite{Titchmarsh:1986}).
The contour of Eq.~\eqref{sec43:eq_inverse_mellin} can therefore be moved to $\re z=\frac32-\delta$, which gives $q_{\mathrm{sq}}(b)=O\bigl(|b|^{-5/2+\delta}\bigr)$ as $|b|\to\infty$ for every $0<\delta<\frac12$.
Together with Eq.~\eqref{sec43:eq_tail_omega}, this gives $\limsup_{|b|\to\infty}\log|q_{\mathrm{sq}}(b)|/\log|b|=-\frac52$.
It is in this sense that the envelope of the oscillation decays as $|b|^{-5/2}$.
The bound with $\delta=0$ does not follow from the Riemann hypothesis alone: a zero of multiplicity $r\ge2$ would produce a term of order $(\log|b|)^{r-1}|b|^{-5/2}$.
It does follow if, in addition, all nontrivial zeros $w$ are simple and $1/|\zeta'(w)|=O\bigl(e^{a|\im w|}\bigr)$ for some $a<\frac\pi2$.

\subsection{Monotone activations and deeper networks}
\label{app:mono_deep}

\subsubsection{Monotone activations}
\label{app:proof_mono}

\begin{proof}[Proof of Theorem~\ref{thm:mono_nogo}]
(1) Write $y(t)=A_1f(B_1t+C_1)$ for one unit. Since the units are
independent and identically distributed,
$\Delta_\square\GNN=\Ebb[(y(t_2)-y(t_1))(y(s_2)-y(s_1))]+(N-1)\,\Delta_t\Delta_s$,
where $\Delta_t=\Ebb[y(t_2)-y(t_1)]$ and $\Delta_s=\Ebb[y(s_2)-y(s_1)]$.
Each $y$ is monotone in $t$, so its two increments have the same sign and the
first term is nonnegative; the second vanishes by assumption. For $G^*$,
Theorem~\ref{thm:gaussian_rp_cusp}(1) gives $k(\tau)=G^*(\tau)=\int e^{-E\tau}\rho(\mathrm dE)$
on $(0,T)$, so $k''(\tau)=\int E^2e^{-E\tau}\rho(\mathrm dE)>0$ unless $\rho$ is
concentrated at $E=0$, that is, unless $k$ is constant. Hence $k$ is strictly
convex on $[0,T]$. With $\delta=s_1-t_2$, $h=t_2-t_1$ and $h'=s_2-s_1$, strict
convexity gives $-\Delta_\square G^*=k(\delta)+k(\delta+h+h')-k(\delta+h)-k(\delta+h')>0$.
If $|\GNN-G^*|\le\varepsilon$ at the four corners, then
$0\le\Delta_\square\GNN\le\Delta_\square G^*+4\varepsilon$. For the oscillator,
$(t_1,t_2,s_1,s_2)=(-T/2,0,0,T/2)$ gives
$-\Delta_\square G=\tfrac12(1-e^{-T/2})^2$.
(2) If $|\GNN-G|\le\varepsilon G$ at $(t,s)=(-T/2,T/2)$, $(-T/2,0)$, $(0,T/2)$
and $(0,0)$, Eq.~\eqref{eq:four_corner_mono} with $t_2=s_1=0$ gives
$0\le(1+\varepsilon)e^{-T/2}-\tfrac12(1-\varepsilon)(1+e^{-T})$, that is,
$\varepsilon\ge(1-e^{-T/2})^2/(1+e^{-T/2})^2=\tanh^2(T/4)$.
\end{proof}

The assumption on the mean cannot be dropped. If each unit is $\Theta(t)$ or
$-\Theta(t-1)$ with probability $1/2$ ($f=\Theta$ the step function, $\VEV{A_1}_P=0$, but $A_1$
determined by $C_1$), then $(t_1,t_2,s_1,s_2)=(-1,\tfrac12,\tfrac12,2)$ gives
$\Delta_\square\GNN=-(N-1)/4$, which is negative for every $N\ge2$.

\subsubsection{Deeper networks: proof of Theorem~\ref{thm:deep_unified}(3)}
\label{app:proof_deep_nogo}

\noindent\emph{Part (a) (NNGP convergence).} Fix times $t_1, \dots, t_r \in I$ and write $X_{\ell i} = (x_{\ell,N}^{(i)}(t_a))_{a=1}^{r}$, $Q_{\ell,N} = N^{-1}\sum_{i=1}^N X_{\ell i}X_{\ell i}^\top$, and $S_{\ell,N} = N^{-1/2}\sum_{i=1}^N X_{\ell i}$. At $\ell=1$, $Q_{1,N} \xrightarrow{P} \mathcal K_1$ by the law of large numbers (LLN). Inductively, conditional on layer $\ell-1$, the pre-bias sums $N^{-1/2}\sum_{j=1}^N B_\ell^{(ij)} X_{\ell-1,j}$ are i.i.d.\ across $i$ with covariance $b_\ell Q_{\ell-1,N}$ and conditional fourth moments $\lesssim M_{\ell-1,N}$ by expansion, where $M_{\ell,N}=N^{-1}\sum_i\|X_{\ell i}\|^4$. Since $|f(z)|\le C_0(1+|z|)$ and the parameters have compact support, $\sup_N\Ebb M_{\ell,N}<\infty$ by induction. The sum of the conditional fourth moments of the summands is $O(M_{\ell-1,N}/N)=o_{L^1}(1)$, so the conditional Lindeberg condition holds in probability and the Lindeberg--Feller central limit theorem applies. Because $\Pbb((U_\ell(t_a)+C_\ell)\in\mathcal{D}_f) = 0$, the continuous mapping theorem, truncation using the fourth-moment bound and the conditional LLN across $i$ yield $Q_{\ell,N} \xrightarrow{P} \mathcal K_\ell$, and conditioning on $\phi_D^{(i)}$ at the readout gives $S_{D,N} \Rightarrow \mathcal{N}(0, \mathcal K_D)$.

\medskip

\noindent\emph{Part (b) (No-go at short distances under the compact supports of Eq.~\eqref{eq:compact_support}).} Restrict to a compact subinterval of positive length. Exclude trivial zero-variance layers ($a_\ell > 0$, $b_\ell > 0$). The theorem assumes Eq.~\eqref{eq:zero_mean_cond} ($\Ebb[A_D]=0$, $\Ebb[B_\ell]=0$ for $\ell \ge 2$) and, in (b), a Lipschitz $f$.
Since $|B_1| \le B_{\max}$, the bound $|f(B_1 t+C_1)-f(B_1 s+C_1)| \le \Lip(f)|B_1||t-s|$ implies $\Delta_1(t,s) = O(|t-s|^2)$. For $\ell\ge2$, $\Delta_\ell(t,s) = a_\ell\Ebb[(f(U_\ell(t)+C_\ell)-f(U_\ell(s)+C_\ell))^2] \le a_\ell b_\ell\Lip(f)^2 \Delta_{\ell-1}(t,s)$ preserves this order, so $\Delta_D(t,s) = O(|t-s|^2)$ as $|t-s| \to 0$. For the oscillator, $\Delta_{\mathrm{HO}}(t,s) = 1 - e^{-|t-s|} \sim |t-s|$, a contradiction.
\hfill $\square$

\subsection{Bounded frequencies at finite width}
\label{app:proof_bounded_freq}

\begin{proof}[Proof of Theorem~\ref{thm:bounded_freq_nogo}]
Let $I$ have positive length, and suppose that
$\GNN(t,s)=\tfrac12e^{-|t-s|}$ for all $t\in I$ and $|t-s|\le\varepsilon$.

(a) Under Eq.~\eqref{eq:compact_support}, each trajectory is Lipschitz in $t$
with a deterministic constant $c_x$ that depends on $N$, $D$, $\Lip(f)$ and
the bounds, as in the proof of Theorem~\ref{thm:gaussian_rp_cusp}(2).
Take $t,t+h\in I$ with $0<h\le\varepsilon$. Then
\[
    c_x^2h^2\ge\Ebb\bigl[(x(t+h)-x(t))^2\bigr]
    =\GNN(t+h,t+h)+\GNN(t,t)-2\GNN(t,t+h)=1-e^{-h},
\]
which fails for small $h$. Neither stationarity nor a zero mean was used.

(b) Fix $t$ and $0\le\tau\le\tau_*\equiv d/B_{\max}$. Let $\theta'$ denote all
parameters except the first-layer phases. For unit $i$ of the first layer,
$X_i=B_1^{(i)}t+C_1^{(i)}$ is uniform modulo one and independent of $\theta'$
and of the other phases, and $u_i=B_1^{(i)}\tau$ obeys $|u_i|\le d$.

Let $\mathcal V$ be the finite set of values of $f$. For $a,b\in\mathcal V$
let $\lambda_a$ be the length of $\{f=a\}$ in one period, and let $n_{ab}$ be
the number of jumps from $a$ to $b$ in one period. For $0\le u\le d$, the interval $(X,X+u]$ contains at most
one jump, except for a null set of $X$. Hence, for $X$ uniform modulo one,
\begin{equation}
    p_{ab}(u)\equiv\Pbb\bigl(f(X)=a,\ f(X+u)=b\bigr)
    =\begin{cases}
        n_{ab}\,u, & a\neq b,\\
        \lambda_a-u\sum_{b'\neq a}n_{ab'}, & a=b.
    \end{cases}
    \label{eq:pair_law_affine}
\end{equation}
For $-d\le u<0$ the substitution $X\mapsto X-u$ gives $p_{ab}(u)=p_{ba}(-u)$.
In both cases $p_{ab}(u_i)$ is an affine function of $\tau$.

Given $\theta'$, the $N$ pairs $(f(X_i),f(X_i+u_i))$ are independent, and the
later layers depend on time only through the values of the first layer:
$x(t)=F_{\theta'}(f(X_1),\dots,f(X_N))$ and
$x(t+\tau)=F_{\theta'}(f(X_1+u_1),\dots,f(X_N+u_N))$ with the same function
$F_{\theta'}$. Therefore
\[
    \Ebb\bigl[x(t)x(t+\tau)\bigm|\theta'\bigr]
    =\sum_{\mathbf a,\mathbf b}F_{\theta'}(\mathbf a)F_{\theta'}(\mathbf b)
     \prod_{i=1}^Np_{a_ib_i}\bigl(B_1^{(i)}\tau\bigr)
    \equiv\sum_{k=0}^Nc_k(\theta')\,\tau^k ,
\]
where $\mathbf a$ and $\mathbf b$ run over $\mathcal V^N$. The
right-hand side does not depend on $t$, and each product is a polynomial of
degree at most $N$ in $\tau$. To average over $\theta'$, fix $N+1$ distinct
points $\tau_0,\dots,\tau_N$ in $[0,\tau_*]$. Lagrange interpolation writes
each $c_k(\theta')$ as a fixed linear combination of
$\Ebb[x(t)x(t+\tau_j)\mid\theta']$, $j=0,\dots,N$, which are integrable
because $\Ebb[x^2]<\infty$. Hence the $c_k$ are integrable, and
$\GNN(t,t+\tau)=\sum_{k=0}^N\Ebb[c_k]\,\tau^k$ on $[0,\tau_*]$, for every $t$.
If $\GNN(t,t+\tau)=\tfrac12e^{-\tau}$ for $0\le\tau\le\min(\varepsilon,\tau_*)$,
the two analytic functions $\tfrac12e^{-\tau}$ and $\sum_k\Ebb[c_k]\tau^k$
agree on an interval and hence everywhere, which is impossible.

(c) If $\GNN(0)=0$, the two-point function vanishes by phase averaging. Otherwise, by Eq.~\eqref{eq:harmonic_sum_g},
$\GNN(t,t+\tau)=\GNN(0)\int\hat R(b\tau)\,Q_{\mathrm{sym}}(\mathrm db)$ with
$\hat R=R_f/R_f(0)$, which is even. If $\hat R(u)=\sum_kr_ku^k$ for
$0\le u\le u_0$, then for $0\le\tau\le u_0/B_{\max}$
\[
    \GNN(t,t+\tau)=\GNN(0)\sum_kr_k\,\tau^k\int|b|^k\,Q_{\mathrm{sym}}(\mathrm db),
\]
a polynomial in $\tau$, and we conclude as in (b).
\end{proof}

\begin{proof}[Proof of Corollary~\ref{cor:bounded_freq_rp}]
In case (b), given $\theta'$ the law of $(f(X_1),\dots,f(X_N))$ does not
depend on $t$, so the mean $\bar x\equiv\Ebb[x(t)]$ does not depend on $t$
either; in case (c) it vanishes. By the proof of
Theorem~\ref{thm:bounded_freq_nogo}, the covariance is
$\Ebb[x(t)x(t+\tau)]-\bar x^2=k(\tau)$ for every $t$ and
$0\le\tau\le\tau_*$, where $k$ is a polynomial, not constant by assumption.
Suppose that the network satisfies two-point RP on $I_L$, and let
$L'=\min(L,\tau_*/2)$. Then it satisfies two-point RP on $I_{L'}$, where its
covariance is $k(t-s)$ with $k$ even and continuous on $[-2L',2L']$. By
Theorem~\ref{thm:gaussian_rp_cusp}(1),
$k(\tau)=\int e^{-E\tau}\rho(\mathrm dE)$ for $0<\tau<2L'$ with a
nonnegative measure $\rho$. The integral converges on this open interval, so
it may be differentiated under the integral sign,
$k^{(2n)}(\tau)=\int E^{2n}e^{-E\tau}\rho(\mathrm dE)$. When $2n$ exceeds the
degree of $k$, the left-hand side vanishes, so $\rho$ is concentrated at
$E=0$ and $k$ is constant on $(0,2L')$. A polynomial that is constant on an
interval is constant, which contradicts the assumption.
\end{proof}

\paragraph{The restriction on $f$.}
Some restriction on $f$ is necessary. Let $\alpha=20$, and let $r$ be the even
function of period one with $r(u)=e^{-\alpha|u|}$ for $|u|\le\tfrac12$. Its
Fourier coefficients
\[
    \hat r_k=\int_{-1/2}^{1/2}r(u)\cos(2\pi ku)\,\mathrm du
    =\frac{2\alpha\bigl[1-(-1)^ke^{-\alpha/2}\bigr]}{\alpha^2+4\pi^2k^2}
\]
are positive. Hence $f(x)=\hat r_0^{1/2}+\sum_{k\ge1}2\hat r_k^{1/2}\sin(2\pi kx)$
has autocorrelation $R_f=r$. Since
$2\hat r_k^{1/2}=\sqrt{2\alpha[1-(-1)^ke^{-\alpha/2}]}/(\pi k)+O(k^{-3})$, the leading sine series combines a sawtooth and its half-period translate. The remainder is $C^1$, so $f$ is bounded and
piecewise $C^1$, with jumps. With $A_1=\pm1/\sqrt2$ with equal
probabilities, $B_1=\pm1/\alpha$ and
$C_1$ uniform on $[0,1)$, all inside Eq.~\eqref{eq:compact_support}, Eq.~\eqref{eq:2pt_D1_exact}
gives $\GNN(t,s)=\tfrac12r((t-s)/\alpha)=\tfrac12e^{-|t-s|}$ for $|t-s|\le\alpha/2=10$,
at every $N$. On the window of \secref{sec:numerical} this network is exact.
It escapes the theorem because $f$ is neither Lipschitz nor piecewise
constant, and $R_f$ is not a polynomial near $u=0$.

\subsection{Four-point function of the single-layer network}
\label{app:proof_clustering}

Let $D=1$, let $A_1$ be independent of $(B_1,C_1)$ with $\VEV{A_1}_P=0$, and
write $\phi_1(t)=f(B_1t+C_1)$ and
$K_1(t,s)=\VEV{\phi_1(t)\phi_1(s)}_P$, so that
$\GNN=\VEV{A_1^2}_P K_1$. Assume $a_1>0$ and finite fourth moments of $A_1$ and $\phi_1(t)$.

\begin{proposition}[Connected four-point function at depth one]
\label{prop:four_point_D1}
\leavevmode
\begin{enumerate}
\item For every $N$, the connected four-point function is
    \begin{align}
        G_c^{(4)}(t_1,t_2,t_3,t_4) &\equiv G^{(4)}_{\mathrm{NN}}(t_1,t_2,t_3,t_4) - \GNN(t_1,t_2)\GNN(t_3,t_4) \nn \\
        &\quad - \GNN(t_1,t_3)\GNN(t_2,t_4) - \GNN(t_1,t_4)\GNN(t_2,t_3) \nn \\
        &= \frac{1}{N} \Bigl[ \VEV{A_1^4}_P \VEV{\phi_1(t_1)\phi_1(t_2)\phi_1(t_3)\phi_1(t_4)}_P \nn \\
        &\quad - \bigl(\VEV{A_1^2}_P\bigr)^2 \bigl( K_1(t_1,t_2)K_1(t_3,t_4) + K_1(t_1,t_3)K_1(t_2,t_4) \nn \\
        &\qquad + K_1(t_1,t_4)K_1(t_2,t_3) \bigr) \Bigr].
        \label{eq:4pt_connected_D1}
    \end{align}
\item For $\GNN(t,t)>0$, the equal-time excess kurtosis is
    \begin{equation}
        \kappa_4(N) \equiv \frac{G_c^{(4)}(t,t,t,t)}{\bigl(\GNN(t,t)\bigr)^2}
        = \frac{1}{N}\left( \frac{\VEV{A_1^4}_P}{\bigl(\VEV{A_1^2}_P\bigr)^2}\,
          \frac{\VEV{\phi_1(t)^4}_P}{\bigl(\VEV{\phi_1(t)^2}_P\bigr)^2} - 3 \right) \ge -\frac{2}{N},
        \label{eq:kurtosis_D1}
    \end{equation}
    with equality if and only if $|A_1\phi_1(t)|$ is constant almost surely.
\item Let $f(x)=\cos(2\pi x)$, let $C_1$ be uniform modulo $1$ and independent
    of $B_1$, and let $2\pi B_1$ follow the standard Cauchy law, so that
    $\Ebb[\cos(2\pi B_1\tau)]=e^{-|\tau|}$. Write $\Delta_{ij}=t_i-t_j$.
    Then
    \begin{align}
        \lim_{D_{\mathrm{sep}}\to\infty} N\, G_c^{(4)}(t_1,t_2,t_3+D_{\mathrm{sep}},t_4+D_{\mathrm{sep}})
        &= \frac{\VEV{A_1^4}_P}{8}\left(e^{-|\Delta_{12}+\Delta_{34}|} + e^{-|\Delta_{12}-\Delta_{34}|}\right) \nn \\
        &\quad - \frac{\bigl(\VEV{A_1^2}_P\bigr)^2}{4}\, e^{-|\Delta_{12}|-|\Delta_{34}|}.
        \label{eq:clustering_violation}
    \end{align}
    At $\Delta_{12}=\Delta_{34}=0$ the limit equals $\operatorname{Var}(A_1^2)/4$.
    For $|A_1|=1$ it equals
    $\tfrac18\bigl(e^{-||\Delta_{12}|-|\Delta_{34}||}-e^{-|\Delta_{12}|-|\Delta_{34}|}\bigr)$,
    which is positive unless $\Delta_{12}\Delta_{34}=0$. Since
    $\VEV{A_1^4}_P\ge\VEV{A_1^2}_P^2$, the limit is at least
    $\VEV{A_1^2}_P^2$ times this expression for every amplitude law, so
    cluster decomposition fails at order $1/N$ for every amplitude law.
\end{enumerate}
\end{proposition}

\begin{proof}
(1) Write $x=N^{-1/2}\sum_i y_i$ with $y_i(t)=A_1^{(i)}\phi_1^{(i)}(t)$.
The $y_i$ are independent and identically distributed with
$\Ebb[y_i(t)]=\VEV{A_1}_P\mu_1(t)=0$. In
$\Ebb[x(t_1)\cdots x(t_4)]=N^{-2}\sum_{i,j,k,l}\Ebb[y_i(t_1)y_j(t_2)y_k(t_3)y_l(t_4)]$
every term with an index that appears once vanishes. The $N$ terms with
$i=j=k=l$ give $N^{-1}\Ebb[y(t_1)\cdots y(t_4)]$. For each of the three
pairings of $t_1,\dots,t_4$, the $N(N-1)$ terms in which the indices agree
within each pair and differ between the two pairs give $(1-N^{-1})$ times the
product of the two values of $\GNN=\Ebb[y(t)y(s)]$ for that pairing.
Subtracting the three pairings gives
Eq.~\eqref{eq:4pt_connected_D1}, because $\Ebb[y\cdots y]=\VEV{A_1^4}_P\VEV{\phi_1\cdots\phi_1}_P$
and $\GNN=\VEV{A_1^2}_PK_1$.

(2) Setting all times equal in Eq.~\eqref{eq:4pt_connected_D1} gives the
formula. The Cauchy--Schwarz inequality
$\Ebb[Y^4]\ge(\Ebb[Y^2])^2$ for $Y=A_1\phi_1(t)$ gives the bound, with
equality if and only if $Y^2$ is constant.

(3) Write $\tilde B=2\pi B_1$. Averaging the product of four cosines over the
uniform phase keeps the three combinations of the times whose coefficients
sum to zero:
\[
    \VEV{\phi_1(t_1)\cdots\phi_1(t_4)}_P
    = \tfrac18\,\Ebb\bigl[\cos\tilde B(t_1+t_2-t_3-t_4)+\cos\tilde B(\Delta_{12}+\Delta_{34})
      +\cos\tilde B(\Delta_{12}-\Delta_{34})\bigr].
\]
After the shift $(t_3,t_4)\mapsto(t_3+D_{\mathrm{sep}},t_4+D_{\mathrm{sep}})$
the first term equals
$\tfrac18e^{-|t_1+t_2-t_3-t_4-2D_{\mathrm{sep}}|}\to0$, and the other two do
not depend on $D_{\mathrm{sep}}$. Likewise $K_1(t,s)=\tfrac12e^{-|t-s|}$.
Of the three pairings, the two that connect the far-apart pairs tend to zero,
while $K_1(t_1,t_2)K_1(t_3,t_4)=\tfrac14e^{-|\Delta_{12}|-|\Delta_{34}|}$.
This gives Eq.~\eqref{eq:clustering_violation}. For $|A_1|=1$, the two
numbers $|\Delta_{12}\pm\Delta_{34}|$ are $|\Delta_{12}|+|\Delta_{34}|$ and
$\bigl||\Delta_{12}|-|\Delta_{34}|\bigr|$, which gives the last statement.
\end{proof}

Item (1) is the four-point case of the general formula for independent
neurons in Ref.~\cite[Sec.~2.3.1]{Demirtas:2023fir}. Item (3) makes quantitative, for the cosine ensemble, two remarks of
Ref.~\cite{Ferko:2026luj}: such networks generically violate higher-point
reflection positivity and/or cluster decomposition, and the sampled
frequency is a translation-invariant hidden label. The finite-width
four-point functions of cosine networks in
Refs.~\cite{Demirtas:2023fir,Zhang:2026opt} already contain terms that do not
decay when two pairs of points are moved apart.

\section{Details of learning procedures}
\label{app:detail}

We provide the essential numerical details supplementing \secref{sec:setup}.

\subsection*{Parameterization of the probability distributions}

For each parameter $Y\in\{A_\ell,B_\ell,C_\ell\}$, we partition its support in Eq.~\eqref{eq:compact_support} into $H=1{,}280$ intervals with fixed boundaries $y_0<\cdots<y_H$. The trainable logits $\vartheta_m$ determine the probability masses and the piecewise-constant density as described in
\begin{align}
    p_m&=\frac{\exp(\vartheta_m)}{\sum_{j=1}^{H}\exp(\vartheta_j)},\qquad
    P_Y(y)=\frac{p_m}{\Delta y_m},
    \quad y_{m-1}<y<y_m,\qquad
    \Delta y_m=y_m-y_{m-1}.
    \label{eq:dist_density_setup}
\end{align}
The density is zero outside the support. For $u\in[-1,1]$, the inverse CDF has knots $u_0=-1$, $u_m=-1+2\sum_{j=1}^{m}p_j$ and slopes $d_m=\Delta y_m/(2p_m)$. It is represented exactly by the ReLU MLP in Eq.~\eqref{eq:dist_generator_setup}:
\begin{align}
    Y(u)=y_0+d_1\,\mathrm{ReLU}(u-u_0)
    +\sum_{m=2}^{H}(d_m-d_{m-1})\,\mathrm{ReLU}(u-u_{m-1}).
\end{align}
The density integrals and moments used in the optimization employ the original softmax probabilities. For inverse-CDF sampling and conversion to the explicit MLP, we impose a floor of $10^{-9}$ on $p_m$ and renormalize the masses.

\subsection*{Initialization}

For a given pair $(D,N)$, the interval boundaries and initialization are independent of the activation function. We initialize $B_1$ with a centered Gaussian distribution truncated to its support, having a pre-truncation standard deviation:
\begin{align}
    \sigma_{B_1}^{(0)}=
    \begin{cases}
        6.0 & (D=1),\\
        0.32/\sqrt{N} & (D=3,5).
    \end{cases}
    \label{eq:b1_init_setup}
\end{align}
The amplitude densities exhibit nearly symmetric double-well profiles with $\VEV{A_\ell^2}_P=1$. The coupling densities for $\ell\geq2$ are Gaussian-shaped, with standard deviations of 0.48 ($D=3$) or 0.54 ($D=5$) in the internal layers, and 1.28 in the final layer. The means, constrained by Eq.~\eqref{eq:zero_mean_cond}, are numerically projected toward zero. For $C_\ell$, we smooth a uniform density on $[-3,3]$ using a Gaussian kernel with a width of 0.022, add a density floor of $10^{-7}$, and normalize over the interval $[-\pi,\pi]$.

\subsection*{Numerical evaluation of the two-point function}

Although the target two-point function is stationary, the learned two-point function need not be.
We therefore use numerical grids parameterized by both the lag $\tau=|t-s|$ and the normalized midpoint $\xi=(t+s)/(10-\tau)\in[-1,1]$ for $\tau<10$ at all depths.
At $\tau=10$, the admissible midpoint is uniquely fixed at $(t+s)/2=0$.
For $D=1$, we evaluate the integral in Eq.~\eqref{eq:2pt_D1_exact} using deterministic quadrature, including the correction in Eq.~\eqref{eq:2pt_exact_general} to account for a numerically nonzero mean of $A_1$, with $M_1^{(N)}(t,s)=\mu_1(t)\mu_1(s)$. The integral over $C_1$ is computed using FFT-based shift-correlation tables on a grid with spacing $1/1024$, while the integral over $B_1$ is evaluated by composite Gauss–Legendre quadrature with 48 nodes per interval. During the Adam optimization, changes in the bias density are incorporated via a local expansion around a periodically updated table. We evaluate all 1,000 lattice lags and 21 midpoints, interpolating only in the midpoint coordinate.

\medskip

For $D=3,5$, we employ a finite-width pairwise Laplace–Markov approximation motivated by Theorem~\ref{thm:deep_unified}(2). Define $q_\ell(t)=\VEV{(x_\ell^{(i)}(t))^2}_P$, $\bar q_\ell(t,s)=[q_\ell(t)+q_\ell(s)]/2$, and $W_\ell=V_\ell/\bar q_\ell$, where $V_\ell$ is defined in Eq.~\eqref{eq:V_ell_def}. For $\bar q_1(t,s)>0$, the independence of the first-layer units yields the exact identity:
\begin{align}
    \VEV{e^{-\beta W_1}}_P
    =\left[\VEV{\exp\left(-\frac{\beta Z}{N\bar q_1(t,s)}\right)}_P\right]^N,
    \quad Z=A_1^2[f(B_1t+C_1)-f(B_1s+C_1)]^2.
    \label{eq:laplace_finite_width_setup}
\end{align}
The right-hand side is evaluated by quadrature using a moment-based two-point approximation for $A_1^2$ and Gauss–Legendre quadrature over $B_1$ (12 nodes per interval entirely within $|B_1|\leq1.95$ and four nodes elsewhere).

\medskip

In subsequent layers, we propagate one-point moments using Gaussian approximations for the pre-activations and approximate the pairwise pre-activation distribution by a bivariate Gaussian determined by the local second moments and the normalized increment from the preceding layer. Transition matrices for $W_\ell$ on a 256-point grid are calibrated at 15 pairs of time anchors, using six batches of 2,048 realizations per refresh and $N$ pairs per realization. We replace $A_\ell^2$ with $\VEV{A_\ell^2}_P$ in the calibrated increments. The last-layer kernel is propagated backward through these matrices and expanded into 48 functions of the form $e^{-\beta W_1}$, to which Eq.~\eqref{eq:laplace_finite_width_setup} is applied. For the distinct-unit contribution in Eq.~\eqref{eq:2pt_exact_general}, we approximate $M_D^{(N)}(t,s)$ by $\mu_D(t)\mu_D(s)$. We evaluate 512 lags (including the first 121 lattice lags) and five midpoints before interpolation. This procedure retains the width dependence but is not an exact Markov reduction for the learned laws, which need not satisfy the Gaussian-coupling and uniform-phase assumptions of the theorem.

\subsection*{Optimization and checkpoint selection}

For $D=1$, we first perform an L-BFGS warm-up, refining the log density of $B_1$ on grids with 17, 49, 161, and 481 nodes while optimizing $\VEV{A_1^2}_P$. Both the logarithmic-loss offset and the roughness penalty are reduced during this stage. We then restore the best warm-up checkpoint, train all three distributions using Adam, and restore the selected checkpoint before switching to L-BFGS with $C_1$ fixed after 14 epochs without sufficient improvement. Early stopping in L-BFGS employs a patience of 32 epochs and an absolute improvement threshold of $5\times10^{-7}$.

\medskip

For $D=3,5$, we train all distributions using Adam. At epoch 40, we restore the selected checkpoint and restrict subsequent optimization to $B_1$ and the last-layer distributions, excluding the mean projections. The estimator tables are synchronized every ten Adam epochs and three L-BFGS steps. The sufficient improvement threshold is defined as the greater of $3.5\times10^{-5}$ and $2.5\times10^{-3}$ times the reference validation loss. After at least 40 epochs, three consecutive synchronized checks without sufficient improvement trigger the switch to L-BFGS; the same criterion also terminates L-BFGS. No fixed upper limit on the number of epochs is imposed.

\medskip

Checkpoints that satisfy the numerical positivity criterion are preferred. Among checkpoints with the same positivity status, we select the one with the smallest validation loss $\mathcal{L}(\mathcal{S}_{\mathrm{val}})$. The selection threshold is set to $10^{-6}$ for $D=1$. For $D=3$ and $D=5$, the threshold is $3\times10^{-6}$, applied to the conservative estimate $\min(g_1,g_2)-1.5|g_1-g_2|$, where $g_1$ and $g_2$ are the numerical minima obtained from two independent calibrations. The final positivity requirement is given by Eq.~\eqref{eq:pointwise_positivity_setup}.

\medskip

For the tail-stability check, let $v_\star$ denote the validation loss recorded at the selected epoch and let $\mathcal{V}_{\mathrm{tail}}$ denote the final $\min(p,n_{\mathrm{hist}})$ entries of the validation loss history, where $n_{\mathrm{hist}}$ is the number of recorded entries.
We require
\begin{align}
    \min\mathcal{V}_{\mathrm{tail}}-v_\star
    &\leq
    \max\left\{
        25d_{\min},
        0.25\max(v_\star,10^{-12})
    \right\},\\
    \operatorname{median}(\mathcal{V}_{\mathrm{tail}})
    &<
    \max\left\{
        10v_\star,5\times10^{-3}
    \right\},
\end{align}
where $(p,d_{\min})=(32,5\times10^{-7})$ for $D=1$ and $(22,3.5\times10^{-5})$ for $D=3,5$.
This stability check is performed after training and does not itself determine the stopping epoch.

\section{Frequency distribution in the first layer}
\label{app:sec43ml}

    We construct an explicit probability distribution for the first-layer frequencies such that $p(\tau)=1-e^{-\tau/N}$ for $0\leq\tau\leq N$, as required by Eq.~\eqref{sec43ml:flip}.

    \medskip

    With a uniform initial phase, the two signs differ when the shorter arc between the two phases crosses a sign change.
    There are two such changes per period, so the probability at fixed frequency is twice the arc length $|u(B_1\tau)|$.
    To construct a frequency distribution whose form is independent of $N$ in the rescaled variables, we introduce $v=2N|B_1|$ and $z=\tau/N$.
        Averaging over $B_1$, we obtain
        \begin{align}
            p(\tau)&=2\VEV{|u(B_1\tau)|}_P
            =\VEV{\operatorname{dist}(vz,2\mathbb{Z})}_P.
            \label{sec43ml:distance}
        \end{align}
    Here $|u(B_1\tau)|$ is the distance from $B_1\tau$ to the nearest integer.
        Twice this distance is the distance from $vz=2|B_1|\tau$ to the nearest even integer.

        \medskip

    Consider $0<z\leq1$.
    If $vz\leq1$, the distance in Eq.~\eqref{sec43ml:distance} is simply $vz$.
    We impose $\VEV{v}_P=1$ to reproduce the linear term in Eq.~\eqref{sec43ml:flip} and denote the density on $v>1$ by $\rho(v)$.
    The correction to the linear term comes entirely from $v>1/z$.
    The required density must therefore satisfy
        \begin{align}
            z-p(\tau)
            &=\int_{1/z}^{\infty}
            \left[vz-\operatorname{dist}(vz,2\mathbb{Z})\right]\rho(v)\,\mathrm{d}v
            \nonumber\\
            &=z-1+e^{-z}
            =\sum_{n=2}^{\infty}\frac{(-1)^n z^n}{n!}.
            \label{sec43ml:correction}
        \end{align}

        \medskip

    Each inverse power $v^{-n-1}$ in the density contributes a single power $z^n$ to this integral.
    To compute its coefficient, set $y=vz$ and integrate by parts.
    The derivative of $y-\operatorname{dist}(y,2\mathbb{Z})$ is two between an odd integer and the next even integer, and zero between an even integer and the next odd integer.
    The numerator vanishes at $y=1$, and the upper boundary term vanishes for $n\geq2$.
    Thus
    \begin{align}
            \int_{1/z}^{\infty}
            \frac{vz-\operatorname{dist}(vz,2\mathbb{Z})}{v^{n+1}}\,\mathrm{d}v
            &=z^n\int_{1}^{\infty}
            \frac{y-\operatorname{dist}(y,2\mathbb{Z})}{y^{n+1}}\,\mathrm{d}y
            \nonumber\\
            &=\frac{2z^n}{n}\sum_{j=0}^{\infty}\int_{2j+1}^{2j+2}y^{-n}\,\mathrm{d}y
            \nonumber\\
            &=\frac{2z^n}{n(n-1)}\sum_{j=0}^{\infty}
            \left[(2j+1)^{1-n}-(2j+2)^{1-n}\right]
            \nonumber\\
            &=\frac{2z^n\eta(n-1)}{n(n-1)},
            \label{sec43ml:integral}
    \end{align}
    where $\eta(s)=\sum_{j=1}^{\infty}(-1)^{j-1}/j^s$ is the Dirichlet eta function.
    We seek a density of the form $\rho(v)=\sum_{n=2}^{\infty}a_n/v^{n+1}$ for $v>1$.
    Matching the coefficients of $z^n$ in Eqs.~\eqref{sec43ml:correction} and~\eqref{sec43ml:integral} and setting $k=n-2$, we obtain
        \begin{align}
            \rho(v)
            &=\sum_{n=2}^{\infty}\frac{(-1)^n n(n-1)}{2n!\,\eta(n-1)v^{n+1}}
            =\frac{1}{2v^3}\sum_{k=0}^{\infty}
            \frac{(-1)^k}{k!\,\eta(k+1)v^k},\qquad v>1.
            \label{sec43ml:density}
        \end{align}
    The exchange of summation and integration in Eq.~\eqref{sec43ml:correction} is justified because the integrals of the absolute values of the individual terms sum to $\sum_{n=2}^{\infty}z^n/n!$.

        \medskip

    To check positivity, consider the ratio $\eta(k+1)/[(k+1)v\eta(k+2)]$ of successive absolute terms in Eq.~\eqref{sec43ml:density}.
    Since $1-2^{-s}\leq\eta(s)\leq1$ by the alternating-series estimate and $\eta(1)=\log 2$, the ratio is at most $(\log 2)/(1-2^{-2})<1$ for $k=0$ and $1/[2(1-2^{-3})]=4/7$ for $k\geq1$.
    The series starts with a positive term and alternates with decreasing magnitude, so $\rho(v)>0$.

        \medskip

    It remains to assign the probability on $0\leq v\leq1$ so that the total mass and the first moment both equal one.
    For the example in \figref{sec43ml:fig_cdf}, we place the remaining mass at a single point $v_0$.
    Integrating Eq.~\eqref{sec43ml:density} term by term, we find
    \begin{align}
            \Pbb(v=v_0)
            &=1-\int_{1}^{\infty}\rho(v)\,\mathrm{d}v
            =1-\frac{1}{2}\sum_{k=0}^{\infty}
            \frac{(-1)^k}{k!\,\eta(k+1)(k+2)}
            \simeq0.78720,
            \nonumber\\
            v_0\,\Pbb(v=v_0)
            &=1-\int_{1}^{\infty}v\rho(v)\,\mathrm{d}v
            =1-\frac{1}{2}\sum_{k=0}^{\infty}
            \frac{(-1)^k}{k!\,\eta(k+1)(k+1)}
            \simeq0.50851,
            \nonumber\\
            v_0&\simeq0.64598.
            \label{sec43ml:atom}
    \end{align}
    Since $\eta(k+1)\geq1/2$, both series in Eq.~\eqref{sec43ml:atom} converge absolutely by comparison with $\sum_{k=0}^{\infty}1/k!$.
    We retained terms through \(k=12\) in both sums. In each case, the magnitude of the first omitted term bounds the absolute truncation error.
    Since $0<v_0<1$, this atom makes no contribution to the integral in Eq.~\eqref{sec43ml:correction}.
    We complete the frequency distribution by choosing $B_1=+v/(2N)$ or $-v/(2N)$ with equal probability.
    Equations~\eqref{sec43ml:distance} and~\eqref{sec43ml:correction} imply $p(\tau)=1-e^{-\tau/N}$ for $0<\tau\leq N$, and both sides vanish at $\tau=0$.

        \medskip

    We could equally well divide the atom between two points $v_0-\epsilon$ and $v_0+\epsilon$ in $[0,1]$, assigning half its mass to each.
    This redistribution preserves the total probability and the first moment, leaving $p(\tau)$ unchanged for $0\leq\tau\leq N$.

\bibliography{references}{}

\providecommand{\href}[2]{#2}\begingroup\raggedright\begin{thebibliography}{10}

\bibitem{Halverson:2020trp}
J.~Halverson, A.~Maiti and K.~Stoner, \emph{{Neural Networks and Quantum Field Theory}}, \href{https://doi.org/10.1088/2632-2153/abeca3}{\emph{Mach. Learn. Sci. Tech.} {\bfseries 2} (2021) 035002} [\href{https://arxiv.org/abs/2008.08601}{{\ttfamily 2008.08601}}].

\bibitem{Halverson:2021aot}
J.~Halverson, \emph{{Building Quantum Field Theories Out of Neurons}},  \href{https://arxiv.org/abs/2112.04527}{{\ttfamily 2112.04527}}.

\bibitem{Ferko:2026axm}
C.~Ferko, J.~Halverson and A.~Mutchler, \emph{{Universality of Neural Network Field Theory}},  \href{https://arxiv.org/abs/2601.14453}{{\ttfamily 2601.14453}}.

\bibitem{Maiti:2021fpy}
A.~Maiti, K.~Stoner and J.~Halverson, \emph{{Symmetry-via-Duality: Invariant Neural Network Densities from Parameter-Space Correlators}},  \href{https://arxiv.org/abs/2106.00694}{{\ttfamily 2106.00694}}.

\bibitem{Demirtas:2023fir}
M.~Demirtas, J.~Halverson, A.~Maiti, M.D.~Schwartz and K.~Stoner, \emph{{Neural network field theories: non-Gaussianity, actions, and locality}}, \href{https://doi.org/10.1088/2632-2153/ad17d3}{\emph{Mach. Learn. Sci. Tech.} {\bfseries 5} (2024) 015002} [\href{https://arxiv.org/abs/2307.03223}{{\ttfamily 2307.03223}}].

\bibitem{Erbin:2021nnrg}
H.~Erbin, V.~Lahoche and D.O.~Samary, \emph{{Non-perturbative renormalization for the neural network-QFT correspondence}}, \href{https://doi.org/10.1088/2632-2153/ac4f69}{\emph{Mach. Learn. Sci. Tech.} {\bfseries 3} (2022) 015027} [\href{https://arxiv.org/abs/2108.01403}{{\ttfamily 2108.01403}}].

\bibitem{Erbin:2022nnrg}
H.~Erbin, V.~Lahoche and D.O.~Samary, \emph{{Renormalization in the neural network-quantum field theory correspondence}},  \href{https://arxiv.org/abs/2212.11811}{{\ttfamily 2212.11811}}.

\bibitem{Howard:2024brg}
J.N.~Howard, M.S.~Klinger, A.~Maiti and A.G.~Stapleton, \emph{{Bayesian RG flow in neural network field theories}}, \href{https://doi.org/10.21468/SciPostPhysCore.8.1.027}{\emph{SciPost Phys. Core} {\bfseries 8} (2025) 027} [\href{https://arxiv.org/abs/2405.17538}{{\ttfamily 2405.17538}}].

\bibitem{Howard:2026critical}
E.~Howard, I.S.~Chowdhury, H.~Dasore and H.N.~Dhungana, \emph{{Criticality in Neural Network Function Space through Wilsonian Fixed Points and Finite-Width Corrections}},  \href{https://arxiv.org/abs/2608.20403}{{\ttfamily 2608.20403}}.

\bibitem{Schoenholz:2017sft}
S.S.~Schoenholz, J.~Pennington and J.~Sohl-Dickstein, \emph{{A Correspondence Between Random Neural Networks and Statistical Field Theory}},  \href{https://arxiv.org/abs/1710.06570}{{\ttfamily 1710.06570}}.

\bibitem{Grosvenor:2021eol}
K.T.~Grosvenor and R.~Jefferson, \emph{{The edge of chaos: quantum field theory and deep neural networks}}, \href{https://doi.org/10.21468/SciPostPhys.12.3.081}{\emph{SciPost Phys.} {\bfseries 12} (2022) 081} [\href{https://arxiv.org/abs/2109.13247}{{\ttfamily 2109.13247}}].

\bibitem{Banta:2023eft}
I.~Banta, T.~Cai, N.~Craig and Z.~Zhang, \emph{{Structures of neural network effective theories}}, \href{https://doi.org/10.1103/PhysRevD.109.105007}{\emph{Phys. Rev. D} {\bfseries 109} (2024) 105007} [\href{https://arxiv.org/abs/2305.02334}{{\ttfamily 2305.02334}}].

\bibitem{Howard:2024wilson}
J.N.~Howard, R.~Jefferson, A.~Maiti and Z.~Ringel, \emph{{Wilsonian renormalization of neural network Gaussian processes}}, \href{https://doi.org/10.1088/2632-2153/adc8fc}{\emph{Mach. Learn. Sci. Tech.} {\bfseries 6} (2025) 025038} [\href{https://arxiv.org/abs/2405.06008}{{\ttfamily 2405.06008}}].

\bibitem{Jefferson:2026lgt}
R.~Jefferson and S.~Ramakrishnan, \emph{{Deep neural networks as lattice gauge theories}},  \href{https://arxiv.org/abs/2608.19331}{{\ttfamily 2608.19331}}.

\bibitem{Halverson:2024axc}
J.~Halverson, J.~Naskar and J.~Tian, \emph{{Conformal fields from neural networks}}, \href{https://doi.org/10.1007/JHEP10(2025)039}{\emph{JHEP} {\bfseries 10} (2025) 039} [\href{https://arxiv.org/abs/2409.12222}{{\ttfamily 2409.12222}}].

\bibitem{Capuozzo:2025defect}
P.~Capuozzo, B.~Robinson and B.~Suzzoni, \emph{{Conformal defects in neural network field theories}}, \href{https://doi.org/10.1007/JHEP05(2026)124}{\emph{JHEP} {\bfseries 05} (2026) 124} [\href{https://arxiv.org/abs/2512.07946}{{\ttfamily 2512.07946}}].

\bibitem{Robinson:2025virasoro}
B.~Robinson, \emph{{Virasoro Symmetry in Neural Network Field Theories}},  \href{https://arxiv.org/abs/2512.24420}{{\ttfamily 2512.24420}}.

\bibitem{Dogra:2026spin}
M.~Dogra, J.~Halverson and J.~Naskar, \emph{{Spinning Conformal Correlators from Neural Networks}},  \href{https://arxiv.org/abs/2608.15001}{{\ttfamily 2608.15001}}.

\bibitem{Leutheusser:2026algebra}
S.~Leutheusser and J.~Naskar, \emph{{Notes on algebraic perspective on neural network conformal theories}},  \href{https://arxiv.org/abs/2609.37074}{{\ttfamily 2609.37074}}.

\bibitem{Capuozzo:2026duality}
P.~Capuozzo, B.~Robinson and B.~Suzzoni, \emph{{Learning from Duality in Neural Network Field Theories}},  \href{https://arxiv.org/abs/2611.21503}{{\ttfamily 2611.21503}}.

\bibitem{Huang:2025fw}
G.~Huang and K.~Zhou, \emph{{The neural networks with tensor weights and emergent fermionic Wick rules in the large-width limit}}, \href{https://doi.org/10.1016/j.physletb.2025.140146}{\emph{Phys. Lett. B} {\bfseries 873} (2026) 140146} [\href{https://arxiv.org/abs/2507.05303}{{\ttfamily 2507.05303}}].

\bibitem{Frank:2025zuk}
S.~Frank, J.~Halverson, A.~Maiti and F.~Ruehle, \emph{{Fermions and supersymmetry in neural network field theories}}, \href{https://doi.org/10.1088/2632-2153/ae98e2}{\emph{Mach. Learn. Sci. Tech.} {\bfseries 7} (2026) 045070} [\href{https://arxiv.org/abs/2511.16741}{{\ttfamily 2511.16741}}].

\bibitem{Frank:2026bui}
S.~Frank and J.~Halverson, \emph{{String Theory from Infinite Width Neural Networks}},  \href{https://arxiv.org/abs/2601.06249}{{\ttfamily 2601.06249}}.

\bibitem{Ageev:2026dbrane}
D.S.~Ageev and Y.A.~Ageeva, \emph{{Excited String States and D-branes from Infinite Width Neural Networks}},  \href{https://arxiv.org/abs/2602.10214}{{\ttfamily 2602.10214}}.

\bibitem{Ferko:2026mda}
C.~Ferko, D.C.~Hackett and J.~Halverson, \emph{{Gauge Fields in Neural Network Field Theory}},  \href{https://arxiv.org/abs/2611.36751}{{\ttfamily 2611.36751}}.

\bibitem{Ageev:2026ads}
D.S.~Ageev, Y.A.~Ageeva and A.S.~Bernakevich, \emph{{Neural Network Field Theory and the AdS/CFT Correspondence}},  \href{https://arxiv.org/abs/2611.33281}{{\ttfamily 2611.33281}}.

\bibitem{Ferko:2026topology}
C.~Ferko, J.~Halverson, V.~Jejjala and B.~Robinson, \emph{{Topological effects in neural network field theory}}, \href{https://doi.org/10.1007/JHEP09(2026)232}{\emph{JHEP} {\bfseries 09} (2026) 232} [\href{https://arxiv.org/abs/2604.02313}{{\ttfamily 2604.02313}}].

\bibitem{Ferko:2026compact}
C.~Ferko, V.~Jejjala and B.~Robinson, \emph{{A Tale of Two Compact Bosons}},  \href{https://arxiv.org/abs/2608.06376}{{\ttfamily 2608.06376}}.

\bibitem{Ferko:2026kkm}
C.~Ferko, S.~Frank, J.~Halverson and V.~Jejjala, \emph{{Anomalies in Neural Network Field Theory}}, \href{https://doi.org/10.1007/JHEP10(2026)143}{\emph{JHEP} {\bfseries 10} (2026) 143} [\href{https://arxiv.org/abs/2605.12488}{{\ttfamily 2605.12488}}].

\bibitem{Hashimoto:2024aga}
K.~Hashimoto, Y.~Hirono, J.~Maeda and J.~Totsuka-Yoshinaka, \emph{{Neural network representation of quantum systems}}, \href{https://doi.org/10.1088/2632-2153/ad81ac}{\emph{Mach. Learn. Sci. Tech.} {\bfseries 5} (2024) 045039} [\href{https://arxiv.org/abs/2403.11420}{{\ttfamily 2403.11420}}].

\bibitem{Ferko:2025ogz}
C.~Ferko and J.~Halverson, \emph{{Quantum mechanics and neural networks}}, \href{https://doi.org/10.1088/2632-2153/ae3105}{\emph{Mach. Learn. Sci. Tech.} {\bfseries 7} (2026) 015002} [\href{https://arxiv.org/abs/2504.05462}{{\ttfamily 2504.05462}}].

\bibitem{Sen:2025vva}
S.~Sen and V.~Vaidya, \emph{{Viability of perturbative expansion for quantum field theories on neurons}}, \href{https://doi.org/10.1088/2632-2153/ae6d7d}{\emph{Mach. Learn. Sci. Tech.} {\bfseries 7} (2026) 035044} [\href{https://arxiv.org/abs/2508.03810}{{\ttfamily 2508.03810}}].

\bibitem{Frank:2026phi4}
S.~Frank, \emph{{Constructive Neural Network Field Theory: $\phi^4_2$ in Finite Volume}},  \href{https://arxiv.org/abs/2610.00453}{{\ttfamily 2610.00453}}.

\bibitem{Jejjala:2026ejp}
V.~Jejjala and B.~Robinson, \emph{{Lattice $\phi^4$ theory from neural networks}},  \href{https://arxiv.org/abs/2612.07855}{{\ttfamily 2612.07855}}.

\bibitem{Ageev:2026transformer}
D.S.~Ageev and Y.A.~Ageeva, \emph{{Neural Network Quantum Field Theory from Transformer Architectures}},  \href{https://arxiv.org/abs/2602.10209}{{\ttfamily 2602.10209}}.

\bibitem{Gukov:2024rigor}
S.~Gukov, J.~Halverson and F.~Ruehle, \emph{{Rigor with machine learning from field theory to the Poincar{\'e} conjecture}}, \href{https://doi.org/10.1038/s42254-024-00709-0}{\emph{Nat. Rev. Phys.} {\bfseries 6} (2024) 310} [\href{https://arxiv.org/abs/2402.13321}{{\ttfamily 2402.13321}}].

\bibitem{Halverson:2024tasi}
J.~Halverson, \emph{{TASI Lectures on Physics for Machine Learning}},  \href{https://arxiv.org/abs/2408.00082}{{\ttfamily 2408.00082}}.

\bibitem{Halverson:2026pmb}
J.~Halverson, \emph{{Pre-Strings Lectures on Artificial Intelligence}},  \href{https://arxiv.org/abs/2607.02905}{{\ttfamily 2607.02905}}.

\bibitem{Rahimi:2007rff}
A.~Rahimi and B.~Recht, \emph{{Random Features for Large-Scale Kernel Machines}},  in \emph{Advances in Neural Information Processing Systems}, vol.~20, pp.~1177--1184, 2007.

\bibitem{LazaroGredilla:2010ssgp}
M.~L{\'a}zaro-Gredilla, J.~Qui{\~n}onero-Candela, C.E.~Rasmussen and A.R.~Figueiras-Vidal, \emph{{Sparse Spectrum Gaussian Process Regression}}, {\emph{J. Mach. Learn. Res.} {\bfseries 11} (2010) 1865}.

\bibitem{Cybenko:1989}
G.~Cybenko, \emph{{Approximation by superpositions of a sigmoidal function}}, \href{https://doi.org/10.1007/BF02551274}{\emph{Math. Control Signals Syst.} {\bfseries 2} (1989) 303}.

\bibitem{Hornik:1991}
K.~Hornik, \emph{{Approximation capabilities of multilayer feedforward networks}}, \href{https://doi.org/10.1016/0893-6080(91)90009-T}{\emph{Neural Netw.} {\bfseries 4} (1991) 251}.

\bibitem{Leshno:1993}
M.~Leshno, V.Y.~Lin, A.~Pinkus and S.~Schocken, \emph{{Multilayer feedforward networks with a nonpolynomial activation function can approximate any function}}, \href{https://doi.org/10.1016/S0893-6080(05)80131-5}{\emph{Neural Netw.} {\bfseries 6} (1993) 861}.

\bibitem{Doob:1942}
J.L.~Doob, \emph{{The Brownian movement and stochastic equations}}, \href{https://doi.org/10.2307/1968873}{\emph{Ann. of Math. (2)} {\bfseries 43} (1942) 351}.

\bibitem{FlamShepherd2017Mapping}
D.~Flam-Shepherd, J.~Requeima and D.~Duvenaud, \emph{Mapping {Gaussian} process priors to {Bayesian} neural networks},  in \emph{NIPS 2017 Workshop on Bayesian Deep Learning}, (Long Beach, CA, USA), 2017, \href{https://bayesiandeeplearning.org/2017/papers/65.pdf}{https://bayesiandeeplearning.org/2017/papers/65.pdf}.

\bibitem{tran2022all}
B.-H.~Tran, S.~Rossi, D.~Milios and M.~Filippone, \emph{All you need is a good functional prior for bayesian deep learning}, {\emph{Journal of Machine Learning Research} {\bfseries 23} (2022) 1}.

\bibitem{sendera2024revisiting}
M.~Sendera, A.~Sorkhei et~al., \emph{Revisiting the equivalence of bayesian neural networks and gaussian processes: on the importance of learning activations}, {\emph{arXiv preprint arXiv:2410.15777} (2024) }.

\bibitem{Meronen:2021per}
L.~Meronen, M.~Trapp and A.~Solin, \emph{{Periodic Activation Functions Induce Stationarity}}, {\emph{Adv. Neural Inf. Process. Syst.} {\bfseries 34} (2021) 1673} [\href{https://arxiv.org/abs/2110.13572}{{\ttfamily 2110.13572}}].

\bibitem{Zhang:2026opt}
Z.~Zhang, \emph{{Optimal Architecture and Fundamental Bounds in Neural Network Field Theory}}, \href{https://doi.org/10.1103/4fzf-tpsv}{\emph{Phys. Rev. D} {\bfseries 114} (2026) L061704} [\href{https://arxiv.org/abs/2604.27050}{{\ttfamily 2604.27050}}].

\bibitem{Osterwalder:1973dx}
K.~Osterwalder and R.~Schrader, \emph{{Axioms for Euclidean Green's Functions}}, \href{https://doi.org/10.1007/BF01645738}{\emph{Commun. Math. Phys.} {\bfseries 31} (1973) 83}.

\bibitem{Osterwalder:1975tc}
K.~Osterwalder and R.~Schrader, \emph{{Axioms for Euclidean Green's Functions. 2.}}, \href{https://doi.org/10.1007/BF01608978}{\emph{Commun. Math. Phys.} {\bfseries 42} (1975) 281}.

\bibitem{Harvey:2026iqd}
T.R.~Harvey, \emph{{What Neural Network Field Theory Can and Cannot Realise on a Computer}},  \href{https://arxiv.org/abs/2608.21523}{{\ttfamily 2608.21523}}.

\bibitem{Ferko:2026luj}
C.~Ferko and A.~Mutchler, \emph{{Neural Network Field Theory at Finite Width}},  \href{https://arxiv.org/abs/2608.21588}{{\ttfamily 2608.21588}}.

\bibitem{Kitagawa:2026fm}
H.~Kitagawa, S.~Nishimura and H.~Otsuka, \emph{{Uncovering Hidden Leptonic Correlations with Flow Matching and Autoencoders}},  \href{https://arxiv.org/abs/2608.15042}{{\ttfamily 2608.15042}}.

\bibitem{Duboeuf:2026sdi}
B.~Duboeuf and F.~Ruehle, \emph{{Numerical neural network field theory from Schwinger--Dyson identities}},  \href{https://arxiv.org/abs/2612.13464}{{\ttfamily 2612.13464}}.

\bibitem{Neal:1996}
R.M.~Neal, \emph{{Bayesian Learning for Neural Networks}}, vol.~118 of \emph{Lecture Notes in Statistics}, Springer-Verlag, New York (1996), \href{https://doi.org/10.1007/978-1-4612-0745-0}{10.1007/978-1-4612-0745-0}.

\bibitem{Williams:1996}
C.K.I.~Williams, \emph{{Computing with Infinite Networks}},  in \emph{Advances in Neural Information Processing Systems}, vol.~9, pp.~295--301, 1996.

\bibitem{Lee:2017nngp}
J.~Lee, Y.~Bahri, R.~Novak, S.S.~Schoenholz, J.~Pennington and J.~Sohl-Dickstein, \emph{{Deep Neural Networks as Gaussian Processes}},  \href{https://arxiv.org/abs/1711.00165}{{\ttfamily 1711.00165}}.

\bibitem{Matthews:2018nngp}
A.G.d.G.~Matthews, M.~Rowland, J.~Hron, R.E.~Turner and Z.~Ghahramani, \emph{{Gaussian Process Behaviour in Wide Deep Neural Networks}},  \href{https://arxiv.org/abs/1804.11271}{{\ttfamily 1804.11271}}.

\bibitem{Yang:2019tp}
G.~Yang, \emph{{Scaling Limits of Wide Neural Networks with Weight Sharing: Gaussian Process Behavior, Gradient Independence, and Neural Tangent Kernel Derivation}},  \href{https://arxiv.org/abs/1902.04760}{{\ttfamily 1902.04760}}.

\bibitem{Hanin:2023gp}
B.~Hanin, \emph{{Random Neural Networks in the Infinite Width Limit as Gaussian Processes}}, \href{https://doi.org/10.1214/23-AAP1933}{\emph{Ann. Appl. Probab.} {\bfseries 33} (2023) 4798} [\href{https://arxiv.org/abs/2107.01562}{{\ttfamily 2107.01562}}].

\bibitem{Dyer:2019feynman}
E.~Dyer and G.~Gur-Ari, \emph{{Asymptotics of Wide Networks from Feynman Diagrams}},  \href{https://arxiv.org/abs/1909.11304}{{\ttfamily 1909.11304}}.

\bibitem{Yaida:2019non}
S.~Yaida, \emph{{Non-Gaussian processes and neural networks at finite widths}}, {\emph{Proc. Mach. Learn. Res.} {\bfseries 107} (2020) 165} [\href{https://arxiv.org/abs/1910.00019}{{\ttfamily 1910.00019}}].

\bibitem{Zavatone-Veth:2021exact}
J.A.~Zavatone-Veth and C.~Pehlevan, \emph{{Exact marginal prior distributions of finite Bayesian neural networks}}, {\emph{Adv. Neural Inf. Process. Syst.} {\bfseries 34} (2021) 3364} [\href{https://arxiv.org/abs/2104.11734}{{\ttfamily 2104.11734}}].

\bibitem{Roberts:2021principles}
D.A.~Roberts, S.~Yaida and B.~Hanin, \emph{{The Principles of Deep Learning Theory}}, Cambridge University Press (2022), \href{https://doi.org/10.1017/9781009023405}{10.1017/9781009023405}, [\href{https://arxiv.org/abs/2106.10165}{{\ttfamily 2106.10165}}].

\bibitem{Hanin:2022finite}
B.~Hanin, \emph{{Random Fully Connected Neural Networks as Perturbatively Solvable Hierarchies}}, {\emph{J. Mach. Learn. Res.} {\bfseries 25} (2024) 1} [\href{https://arxiv.org/abs/2204.01058}{{\ttfamily 2204.01058}}].

\bibitem{Neeb:2018rp}
K.-H.~Neeb and G.~{\'O}lafsson, \emph{{Reflection Positivity: A Representation Theoretic Perspective}}, vol.~32 of \emph{SpringerBriefs in Mathematical Physics}, Springer (2018), \href{https://doi.org/10.1007/978-3-319-94755-6}{10.1007/978-3-319-94755-6}, [\href{https://arxiv.org/abs/1802.09037}{{\ttfamily 1802.09037}}].

\bibitem{Bailleul:2023wlq}
I.~Bailleul, N.V.~Dang, L.~Ferdinand, G.~Leclerc and J.~Lin, \emph{{Spectrally Cut-off GFF, Regularized $\Phi^4$ Measure, and Reflection Positivity}}, \href{https://doi.org/10.1007/s00023-025-01620-9}{\emph{Annales Henri Poincare} {\bfseries 27} (2026) 3469} [\href{https://arxiv.org/abs/2312.15511}{{\ttfamily 2312.15511}}].

\bibitem{Kingma:2014adam}
D.P.~Kingma and J.~Ba, \emph{{Adam: A Method for Stochastic Optimization}},  \href{https://arxiv.org/abs/1412.6980}{{\ttfamily 1412.6980}}.

\bibitem{Hashimoto:2018bnb}
K.~Hashimoto, S.~Sugishita, A.~Tanaka and A.~Tomiya, \emph{{Deep Learning and Holographic QCD}}, \href{https://doi.org/10.1103/PhysRevD.98.106014}{\emph{Phys. Rev. D} {\bfseries 98} (2018) 106014} [\href{https://arxiv.org/abs/1809.10536}{{\ttfamily 1809.10536}}].

\bibitem{Hashimoto:2018ftp}
K.~Hashimoto, S.~Sugishita, A.~Tanaka and A.~Tomiya, \emph{{Deep learning and the AdS/CFT correspondence}}, \href{https://doi.org/10.1103/PhysRevD.98.046019}{\emph{Phys. Rev. D} {\bfseries 98} (2018) 046019} [\href{https://arxiv.org/abs/1802.08313}{{\ttfamily 1802.08313}}].

\bibitem{Hashimoto:2019bih}
K.~Hashimoto, \emph{{AdS/CFT correspondence as a deep Boltzmann machine}}, \href{https://doi.org/10.1103/PhysRevD.99.106017}{\emph{Phys. Rev. D} {\bfseries 99} (2019) 106017} [\href{https://arxiv.org/abs/1903.04951}{{\ttfamily 1903.04951}}].

\bibitem{Hashimoto:2026hfz}
K.~Hashimoto, H.-S.~Jeong, K.-Y.~Kim, D.~Takeda and K.~Yun, \emph{{Deep learning emergent spacetime from fermionic spectral functions in holography}},  \href{https://arxiv.org/abs/2609.18566}{{\ttfamily 2609.18566}}.

\bibitem{Widder:1946}
D.V.~Widder, \emph{{The Laplace Transform}}, Princeton University Press, Princeton, NJ (1946).

\bibitem{Jorgensen:2016rp}
P.~Jorgensen, K.-H.~Neeb and G.~{\'O}lafsson, \emph{{Reflection positivity on real intervals}}, \href{https://doi.org/10.1007/s00233-017-9847-8}{\emph{Semigroup Forum} {\bfseries 96} (2018) 31} [\href{https://arxiv.org/abs/1608.04010}{{\ttfamily 1608.04010}}].

\bibitem{Jorgensen:2016sigma}
P.~Jorgensen, K.-H.~Neeb and G.~{\'O}lafsson, \emph{{Reflection Positive Stochastic Processes Indexed by Lie Groups}}, \href{https://doi.org/10.3842/SIGMA.2016.058}{\emph{SIGMA} {\bfseries 12} (2016) 058} [\href{https://arxiv.org/abs/1510.07445}{{\ttfamily 1510.07445}}].

\bibitem{Anwar:2010exp}
M.~Anwar, J.~Jak{\v{s}}eti{\'c}, J.~Pe{\v{c}}ari{\'c} and A.~ur~Rehman, \emph{{Exponential convexity, positive semi-definite matrices and fundamental inequalities}}, {\emph{J. Math. Inequal.} {\bfseries 4} (2010) 171}.

\bibitem{Cucchieri:2004pos}
A.~Cucchieri, T.~Mendes and A.R.~Taurines, \emph{{Positivity violation for the lattice Landau gluon propagator}}, \href{https://doi.org/10.1103/PhysRevD.71.051902}{\emph{Phys. Rev. D} {\bfseries 71} (2005) 051902} [\href{https://arxiv.org/abs/hep-lat/0406020}{{\ttfamily hep-lat/0406020}}].

\bibitem{Wiener:1930gha}
N.~Wiener, \emph{{Generalized harmonic analysis}}, \href{https://doi.org/10.1007/BF02546511}{\emph{Acta Math.} {\bfseries 55} (1930) 117}.

\bibitem{Montgomery:2007}
H.L.~Montgomery and R.C.~Vaughan, \emph{{Multiplicative Number Theory I: Classical Theory}}, vol.~97 of \emph{Cambridge Studies in Advanced Mathematics}, Cambridge University Press, Cambridge (2007), \href{https://doi.org/10.1017/CBO9780511618314}{10.1017/CBO9780511618314}.

\bibitem{Bordelles:2015}
O.~Bordell{\`e}s, \emph{{Some Explicit Estimates for the M{\"o}bius Function}}, {\emph{J. Integer Seq.} {\bfseries 18} (2015) Article 15.11.1}.

\bibitem{Titchmarsh:1986}
E.C.~Titchmarsh, \emph{{The Theory of the Riemann Zeta-Function}}, Clarendon Press, Oxford University Press, Oxford, 2nd~ed. (1986).

\end{thebibliography}\endgroup
\bibliographystyle{JHEP}

\end{document}